\documentclass[11pt]{article}

\makeatletter

\usepackage{graphicx} %
\usepackage{setspace}
\usepackage{amsmath, amssymb, amsthm, latexsym,color, xcolor, natbib}
\usepackage{graphicx}
\usepackage{fancyhdr}
\usepackage{algpseudocode}
\usepackage{multicol}
\usepackage{epsfig,amssymb,amsmath, euscript,color, mathrsfs, graphicx}
\usepackage{enumerate}
\usepackage{tikz}
\usepackage{multirow}
\usepackage{booktabs} %
\usepackage{caption}  %
\usepackage{mathtools}
\usepackage{array}
\usepackage{rotating}
\usepackage{natbib}
\usepackage{pdflscape}
\usepackage{tabularx}
\usepackage{mathtools}
\usepackage{siunitx}
\usepackage{float}
\usepackage{hyperref}
\usepackage[ruled,lined,boxed]{algorithm2e}

\usepackage[letterpaper, margin=1in]{geometry}

\usepackage[shortlabels]{enumitem}
\usepackage{hyperref}
\usepackage{titletoc}
\hypersetup{colorlinks=true, linkcolor=red, urlcolor=red, citecolor=blue}
\usepackage{cleveref}
\usepackage{subfigure}
\usepackage{subcaption}
\usepackage{setspace}

 \@addtoreset{equation}{section}

\newtheorem{definition}{Definition}[section]
\newtheorem{theorem}{Theorem}
 
\newtheorem{corollary}{Corollary}
\newtheorem{proposition}{Proposition}

\renewcommand{\hat}{\widehat}
\def\singlespace{\def\baselinestretch{1}\@normalsize}

\def\6bullets{\bullet\bullet\bullet\bullet\bullet\bullet}

\DeclareMathAlphabet\EuScriptBF{U}{eus}{b}{n}

\newtheorem{innercustomthm}{Scenario}
\newenvironment{scenario}[1]
  {\renewcommand\theinnercustomthm{#1}\innercustomthm}
  {\endinnercustomthm}

\newtheorem{assumption}{Assumption}[section]

\title{Pairs Trading: \emph{A Change Point Perspective}}

\author{
Baojun Dou\textsuperscript{1}\footnote{These authors contributed equally.}, 
Shakeel Gavioli-Akilagun\textsuperscript{1,3*}, 
Sudhir Tiwari\textsuperscript{2}, 
and Qiwei Yao\textsuperscript{3}
}

\begin{document}

\maketitle

\begin{center}
\textsuperscript{1} \it \small Department of Decision Analytics and Operations, City University of Hong Kong, Hong Kong SAR \\
\textsuperscript{2} \it \small Commodities and Global Markets Division, Macquarie, Hong Kong SAR\\
\textsuperscript{3} \it \small Department of Statistics, London School of Economics and Political Science, London, WC2A 2AE, U.K. \\
\end{center}

\begin{abstract}
The profitability of pairs trading relies fundamentally on the timely mean reversion of the spread between two historically cointegrated assets. However, financial crises, structural breaks, and regime shifts often cause these cointegrating relationships to  break down temporarily, exposing traders to prolonged drawdowns. Additionally, these linkages can just as suddenly re-emerge during recovery periods. This paper addresses two critical operational questions in pairs trading: when to pause the strategy to avoid losses, and when to safely resume it. We formalize these dilemmas as an online change point detection problem and propose a sequential monitoring procedure that flags the earliest transition between states of strong and weak mean reversion in the spread. Our framework accommodates practical settings where the hedge ratio is either known a priori or unknown. For the latter it  requires to be estimated from historical data. Theoretically, we derive strong guarantees on the expected detection delay of the procedure, and demonstrate that our procedure is unimprovable, up to logarithmic terms, from a minimax perspective. Empirically, we illustrate the practical value of the framework by incorporating our detector's signals into a live pairs trading strategy, and demonstrate substantial performance gains, evidenced by a marked improvement in the Sharpe ratio over the standard unmonitored implementation.
\end{abstract}


\section{Introduction}

Pairs trading, one of the canonical strategies in statistical arbitrage, is a widely used risk neutral trading strategy based on mean reversion \citep{liew2013pairs, sarmento2020enhancing, jacobs2015determinants, ernestchan13}. In its simplest formulation the pairs trading strategy is based on three steps: first, a trader identifies two assets from historical data whose prices tend to move together, second, the trader monitors the spread between them, and third, when the prices diverge significantly from the historical trend the trader buys the under priced asset and shorts the overpriced asset. When the spread eventually returns to its historical mean the positions are reversed, and the trader profits from the temporary deviation. Despite its simplicity, pairs trading has been observed to be surprisingly effective in practice \citep{gatev2006pairs, do2010does, perlin2009evaluation}. We refer interested readers to \cite{vidyamurthy2004pairs} and \cite{ehrman2006handbook} for comprehensive reviews.

The success of a pairs trading strategy relies on the spread returning, relatively quickly, to its historical mean. In the absence of strong mean reversion, pairs trading can be risky since the spread may revert to the mean very slowly, or even diverge permanently, exposing the portfolio to significant drawdowns and undermining the fundamental premise of mean-reversion upon which the strategy is built. The longer the spread deviates from equilibrium, the higher the risk of being stopped out at a loss. Alas, over longer time horizons strong mean reversion is not generally a reasonable assumption. For instance, the so-called bubbles \citep{guerron2023bubbles, sornette2015financial}, panics \citep{iyer2012understanding,jamilov2025two} and crashes \citep{huang2009liquidity, barlevy2003rational} are common events over long time horizons, and lead to large, persistent price moves that can break the stable statistical linkage between paired assets, causing their spread to diverge from its historical mean for extended periods. Moreover, in the presence of regime changes \citep{ang2012regime, stock1988variable, stock2002has} the spread implied by historical co-movements of the prices is no longer mean reverting. Conversely, cointegration, or strong mean reversion, can re-emerge following a recovery period after a crisis. For instance, \citet{castle2010forecasting} demonstrate that cointegrating relationships can be restored after equilibrium-mean shifts through model updating. More recently, \citet{brucetagoe2023emerging} show that the 2007-2009 financial crisis served as a structural break, after which previously non-cointegrated markets developed significant cointegrating relationships. This evidence motivates our examination of whether asset pairs that experience temporary breakdowns in relationships during crises can re-establish these relationships in the post-crisis recovery period. 

\begin{figure}[htbp]
    \centering
    \includegraphics[width=1\textwidth]{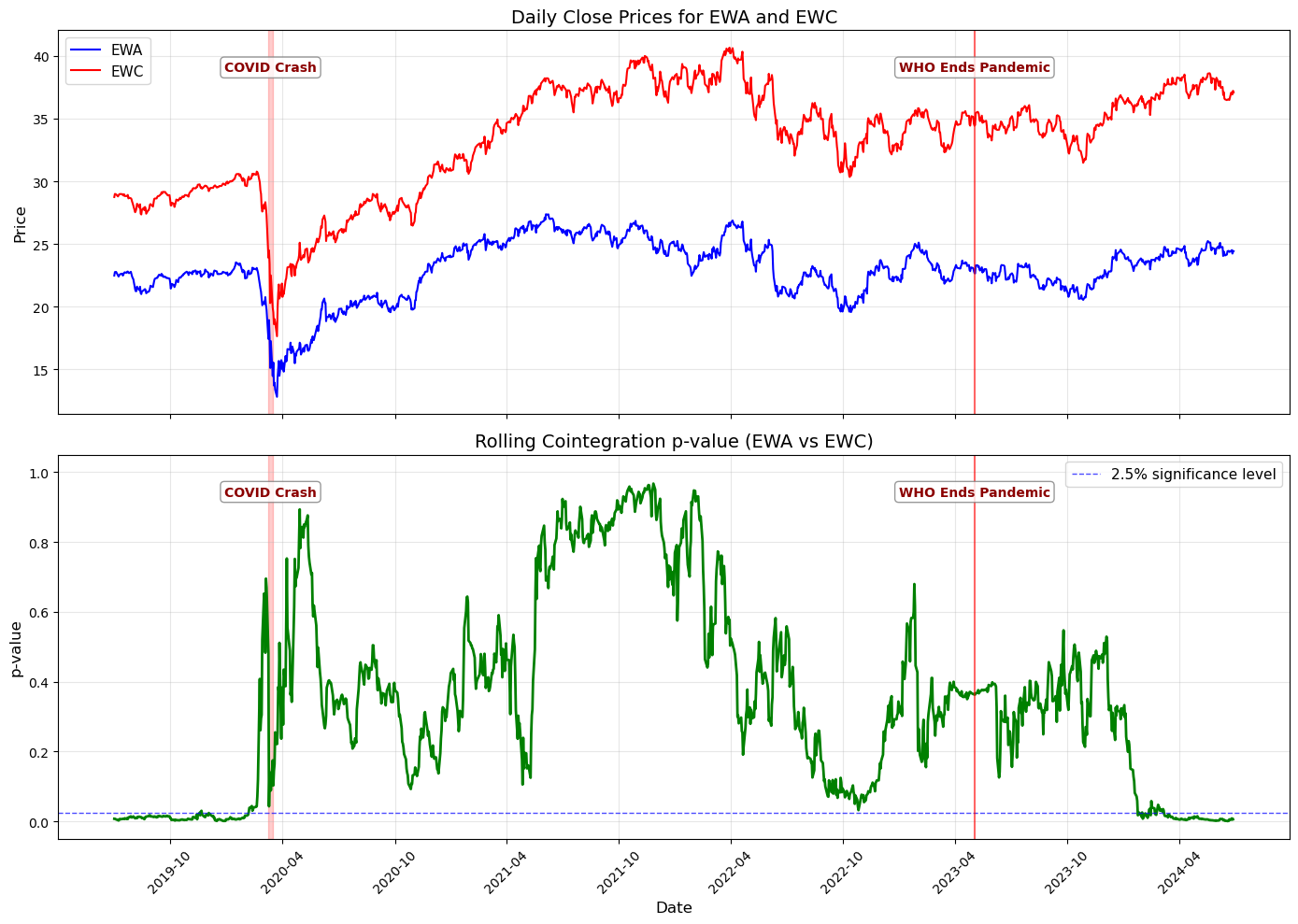}
    \caption{Rolling cointegration test results for EWA and EWC. The top panel shows daily closing prices from July 2018 to June 2024. The bottom panel displays rolling p-values from the Engle-Granger test \citep{engle1987cointegration}, with the dashed line indicating the 2.5\% significance level. Shaded regions and vertical lines mark the COVID-19 crash period and the WHO's pandemic emergency announcement, respectively.}
    \label{fig:rolling_CADF}
\end{figure}

As an illustrative example, we examine the EWA–EWC pair (iShares MSCI Australia and Canada ETFs), a classic geographical pairs trade between commodity‑exporting economies listed on NYSE Arca. To illustrate the evolving relationship between the two assets, we first visualize their raw price series and the corresponding rolling test statistics. Figure~\ref{fig:rolling_CADF} displays the daily closing prices for EWA and EWC from July 2018 to June 2024, alongside the rolling p-values obtained from the Engle-Granger residual-based test for cointegration \citep{engle1987cointegration} with rolling window size 12 months in the analysis, which measures the strength of their long-term association. The lower panel reveals that this relationship is far from stable, with p-values fluctuating considerably over time and occasionally crossing the 2.5\% significance threshold. Notably, during the severe global market shock in March 2020, the relationship exhibits a pronounced breakdown, as reflected by a sharp spike in the p-values well above the significance boundary. This disruption coincides with the onset of the COVID-19 pandemic and the subsequent market turmoil. Following the World Health Organization's announcement of the end of the pandemic emergency in May 2023, however, the p-values gradually decline, suggesting a recovery and re-establishment of the relationship between the two assets. These observed variations in the strength of association over time highlight the time-varying nature of the assets' interconnectedness.

The above discussion hints at two important practical questions for traders. First, when running a pairs trading strategy, a trader should be made aware when the spread is no longer strongly mean reverting. At this point the continuing trading %
is too risky, and a trader must either scale down the position or pause the trading to prevent significant losses. Second, when the spread of two historically cointegrated prices is not strongly mean reverting, the trader should be made aware as soon as the returning of the significant mean reversion. At this point the pairs trading strategy can be started or re-started. In this paper we approach these problems from an online change point detection perspective, a topic that has received considerable attention in recent years \citep{Xie2023Window,yu2023note, Wei2026Online, Zhao2026HighDimensional}. Using the popular cointegration model for pairs trading \citep{vidyamurthy2004pairs, rad2016profitability}, we introduce a sequential procedure which flags the earliest time at which the spread is either strongly or weakly mean reverting -- the notion of strong mean reversion is made explicit in Definition~\ref{definition: strong mean reversion}. We study both the setting in which the hedge ratio -- the quantity of one asset to hold against another to create a market-neutral, mean-reverting spread -- is known, and the setting in which it must be estimated from historical data. We prove strong theoretical guarantees on our procedure’s expected detection delay,
the expected difference between the time at which the strength of mean reversion changes and the time flagged by the procedure, and show that it is unimprovable from a minimax perspective. Finally, empirical analysis on real financial data demonstrates the practical value of our proposed methodology; when the detector's signal is integrated into a pairs trading strategy, it generates a marked improvement in profitability, evidenced by a higher Sharpe ratio and increased win rate compared to the standard pairs trading strategy executed without a change-point signal.

It is worth noting that online change point detection deals with problems in which a process is observed sequentially, and whose parameters change at unknown point in time. We give a brief review of the main ideas below, and refer interested readers to the monographs of \cite{siegmund2013sequential} and  \cite{tartakovsky2014sequential} for the further details. %
To set the scene, consider the setting where a process $X_1, X_2, \dots$ is observed sequentially. The $X$'s have marginal distribution $X_t \sim \mathbb{P}_t$, and at each time step the parameter of interest is given by $\theta_t \coloneq \theta (\mathbb{P}_t)$, for some transformation $\theta (\cdot)$. For example, if the parameter of interest is the mean one would have $\theta (\mathbb{P}) = \int x \mathrm{d} \mathbb{P}(x)$. If at some time point $\eta$ we have that $\theta_{\eta-1} \neq \theta_\eta$ then $\eta$ is referred to as a change point; the aim is to declare a change as close to $\eta$ as possible, but not before. A change point detection procedure is a stopping time, say $N$, constructed in such a way that it is guaranteed to be ``close'' to $\eta$. Since online change point problems can be interpreted as sequential testing problems, see \eqref{equation: testing problem - deterioration} and \eqref{equation: testing problem - emergence} below, it is natural to impose some restriction on the sequential testing analogue of statistical size. One common requirement \citep{lorden71} is that the so called Average Run Length (ARL) should be larger than a specified $\gamma > 0$, i.e. 
\begin{equation}
    \mathbb{E}_\infty[N] \geq \gamma,
    \label{equation: ARL}
\end{equation}
where $\mathbb{E}_\infty$ denotes expectation when $\eta = \infty$. A number of alternative measures have been introduced to quantify the expected distance of a given stopping time $N$ to $\eta$ \citep{lorden71, lai98, chen2022high}. In this paper we will work with the Expected Detection Delay, which is given by
\begin{equation}
    \sup_{\eta > 0} \mathbb{E}_{\eta} \left [ \left ( N - \eta \right )^+ \right ]. 
    \label{equation: expected detection delay}
\end{equation}
Besides our application to pairs trading, online change point detection has been employed in many different fields including industrial process monitoring \citep{pouliezos2013real}, epidemiology \citep{yang2015accurate, yang2015inference}, cardiology \citep{yang2006adaptive}, and cyber security \citep{levy2009detection}.

The remainder of the paper is organized as follows: Section~\ref{section: methodology} explains our methodology in detail; in particular Section~\ref{section: problem statement} formally presents our problem, Section~\ref{section: change detection procedure} sets out our online change point detection procedure, and Section~\ref{section: theoretical guarantees} presents theoretical guarantees. The remaining sections illustrate the practical value of the methodology by showing how detected change points can be used to improve the performance of a pairs trading strategy. Sections~\ref{section: real data example -- known hedge ratio} presents our findings from backtesting a change point informed pairs trading stratgy on Air China stock cross-listed on the Mainland China and Hong Kong exchanges. This setting naturally implies a known hedge ratio of $1$. Section~\ref{section: real data example -- unknown hedge ratio} presents similar backtesting for the canonical EWA-EWC asset pair, where in this setting the hedge ratio is unknown and must be estimated from historical data. Proofs and additional numerical illustrations are provided in the supplementary materials.  

\section{Methodology} \label{section: methodology}

\subsection{Problem statement} \label{section: problem statement}

Let $\left ( X_t, Y_t \right )_{t \in \mathbb{Z}}$ denote the (sequentially) observed prices of two assets to which %
a pairs trading strategy may apply. We consider the following model for their joint behavior: the two assets are, loosely speaking, time-varying cointegrated\footnote{A process is called integrated of order $1$, denoted  by $I(1)$, if its first difference is weakly stationary while it itself is not. Two processes $(X_t,Y_t)_{t\in \mathbb{Z}}$ are called cointegrated if both are $I(1)$ and for some $\beta\in \mathbb{R} \setminus \{0\}$ $Z_t = Y_t - \beta X_t$ is weakly stationary.} of order $1$, in the sense that there exists a possibly unknown constant $\beta_0 \ne0$ for which
\begin{equation}
Y_t =  \beta_0 X_t + Z_t, \quad t \in \mathbb{Z};
\label{equation: cointegration model}
\end{equation}
the process $(X_t)_{t \in \mathbb{Z}}$ is a random walk driven by a white noise process $(U_t)_{t \in \mathbb{Z}}$, i.e. $X_t = X_{t-1} + U_t$, while $\left ( Z_t \right )_{t \in \mathbb{Z}}$ is generated according to the time varying AR(1) process  
\begin{equation}
Z_t = \phi_t Z_{t-1} + \varepsilon_t, \quad t \in \mathbb{Z},
\label{equation: spread process}
\end{equation}
where $(\varepsilon_t)_{t \in \mathbb{Z}}$ is a white noise process, and the auto-regressive coefficient $\phi_\bullet$ is a function of time with $\|\phi \|_\infty \leq 1$. We henceforth refer to $\beta_0$ as the hedge ratio, and  process $\left ( Z_t \right )_{t \in \mathbb{Z}}$ as the spread. Model \eqref{equation: cointegration model} corresponds to the cointegration model for pairs trading, which is well established in the literature \citep{vidyamurthy2004pairs, rad2016profitability}, and equation \eqref{equation: spread process} models the trading spread as a time-varying autoregressive process. This provides a direct parametric framework where market shocks affecting the individual asset prices are captured in the spread's evolution, enabling straightforward modeling the risk of a pairs trading strategy. This discrete-time approach aligns with the Ornstein-Uhlenbeck spread processes used in \cite{alexa08, cuturi13, zla20}. 

When the auto-regressive coefficient $\phi_1$ is smaller $1$, $\left ( Z_t \right )_{t \in \mathbb{Z}}$ exhibits the so-called mean reverting property, as $Z_t - Z_{t-1} = -\left ( 1 - \phi_t \right ) Z_{t-1} + \varepsilon_t$, and, therefore,  the change $Z_t - Z_{t-1}$ tends to take the opposite sign of $Z_{t-1}$. Thus $Z_t$ is pushed towards the mean value 0. When $\phi_t$ is close to 0, the mean reverting property is viewed  as pronounced, and price deviations are quickly corrected; making a mean-reversion trading strategy viable. Conversely, when $\phi_t$ is close to 1, price deviations take longer to correct. Therefore a trader may  be forced to keep risky positions open for longer, and consequently a pairs trading strategy may not be desirable. We make use of the following definition for the strength of the mean reversion. 

\begin{definition}
For some $\kappa \in (0, 1]$ the spread process \eqref{equation: spread process} is said to exhibit $\kappa$-strong mean reversion on a timescale $I \subseteq \mathbb{Z}$ if $\phi_t \leq \kappa$ for $\forall t \in I$.
\label{definition: strong mean reversion}
\end{definition}

With the above in mind, we consider two complementary scenarios that address the termination and initiation of pairs trading strategies. Scenario \ref{scenario: deterioration} below corresponds to the setting in which a trader is engaged in pairs trading strategy, and wishes to end the strategy as soon as the spread's mean reversion \textbf{d}eteriorates (D) in the sense that it is no longer $\kappa$-strong: 
\begin{scenario}{D}
There exists an $\eta > 0$ (possibly $\eta = +\infty$) such that $\phi_t > \kappa$ for all $t \geq \eta$ and $\phi_t \leq \kappa$ for all $0 \leq t < \eta$.
\label{scenario: deterioration}
\end{scenario}
Scenario \ref{scenario: deterioration} gives rise to the following sequential testing problem: 
\begin{align}
& H_0: \phi_t \leq \kappa \hspace{1em} \text{for} \hspace{1em} t= 1, 2, \dots \nonumber \\  
&H_\eta: \phi_t \leq \kappa \hspace{1em} \text{for} \hspace{1em} t = 1,\dots, \eta -1 \hspace{1em} \text{and} \hspace{1em} \phi_t > \kappa \hspace{1em} \text{for} \hspace{1em} t = \eta, \eta + 1, \dots \text{ for some } \eta \in \mathbb{N}.
\label{equation: testing problem - deterioration}
\end{align}

Conversely, scenario \ref{scenario: emergence} corresponds to the setting in which a trader has identified two assets which historically co-move. However, the risk involved in a pairs trading strategy is too large as the spread's mean reversion is not $\kappa$-strong. Therefore, the trader wishes to increase exposure to the pairs trading strategy as soon as the spread's mean reversion emerges, in the sense that it is once again $\kappa$-strong:
\begin{scenario}{E}
There exists an $\eta > 0$ (possibly $\eta = +\infty$) such that $\phi_t \leq \kappa$ for all $t \geq \eta$ and $\phi_t > \kappa$ for all $0 \leq t < \eta$.
\label{scenario: emergence}
\end{scenario}

Scenario \ref{scenario: emergence} gives rise to the following sequential testing problem:
\begin{align}
& H_0: \phi_t > \kappa \hspace{1em} \text{for} \hspace{1em} t=1, 2, \dots \nonumber \\ 
&H_\eta: \phi_t > \kappa \hspace{1em} \text{for} \hspace{1em} t = 1,\dots, \eta -1 \hspace{1em} \text{and} \hspace{1em} \phi_t \leq \kappa \hspace{1em} \text{for} \hspace{1em} t = \eta, \eta + 1, \dots \text{ for some } \eta \in \mathbb{N}.
\label{equation: testing problem - emergence}
\end{align}

Note that Scenarios \ref{scenario: deterioration} and \ref{scenario: emergence} both allow for $\phi_t = 1$, which corresponds to the setting in which the cointegrating relation in (\ref{equation: cointegration model}) breaks down completely. In our AR(1) spread model, the parameter $\kappa$ directly controls the speed of mean reversion and is fundamentally related to the half-life of the spread, given by $H_\kappa = \frac{\ln(0.5)}{\ln(\kappa)}$. A shorter half-life indicates rapid mean reversion, leading to smaller capital commitment and lower exposure to structural breaks. In contrast, a longer half-life increases both capital risk and the likelihood of a structural break. A common practice among traders is to order potential pairs by the mean-reversion speed, as measured by the spread's half-life. For further discussion on the practical relevance of half-life in pairs trading strategies, we refer to \cite{ernestchan13}.

\subsection{Methodology} \label{section: change detection procedure}

In this section we introduce the online change point detection procedure under Scenarios~\ref{scenario: deterioration} and~\ref{scenario: emergence}. In Section~\ref{section: known hedge ratio}, we consider the simpler case where the hedge ratio \(\beta_0\) is known in advance. In Section~\ref{section: unknown hedge ratio} we extend our methodology to the setting where the hedge ratio is unknown, but can be estimated consistently from historical data. This mirrors the standard statistical arbitrage practice of offline model calibration prior to deployment \citep{vidyamurthy2004pairs, gatev2006pairs, avellaneda10, cuturi13}.

\subsubsection{Known hedge ratio} \label{section: known hedge ratio}

We begin with the setting in which the value of $\beta_0$ is known to the trader. A natural example is the AH basis, which measures the premium between A-shares (mainland China) and H-shares (Hong Kong) of the same firm. Unlike conventional pairs trading, where two different companies are paired based on statistical co-movement, A and H shares are claims on the same underlying asset with identical voting rights and dividends as discussed in \cite{chen2015threshold}. Price differences arise from market segmentation factors such as investor structure, liquidity, and short-selling constraints. Because the underlying claims are identical, the law of one price \citep{rashid2007law} suggests that any deviation from parity presents an arbitrage opportunity. Hence the natural hedge ratio for A-H shares is simply 1 when expressed in the same currency. Empirical studies have exploited this fact; for example, \cite{li2014pairs} implement pairs trading on A-H shares using the price difference directly, effectively assuming a 1:1 relationship. 

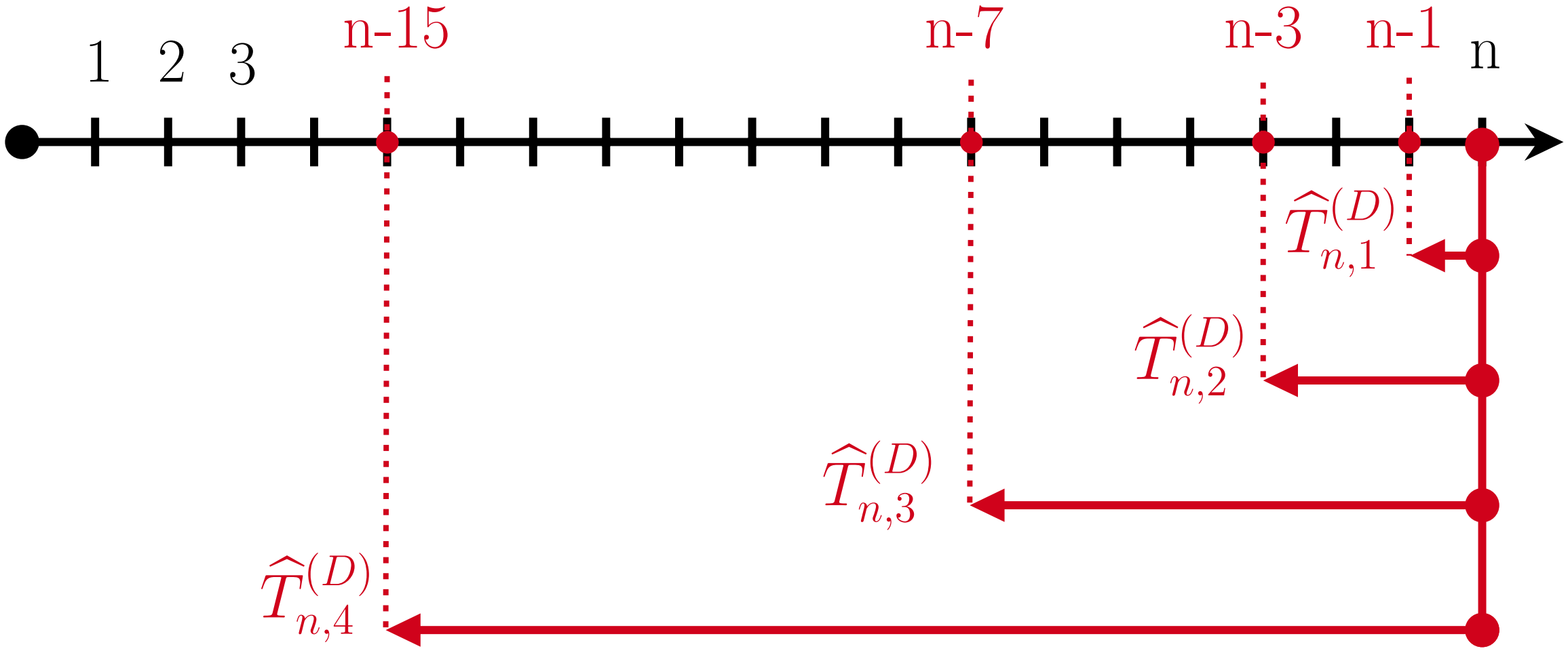
\begin{figure}[!htbp]
\centering
\tikzset{every picture/.style={line width=0.75pt}} %
\begin{tikzpicture}[x=0.75pt,y=0.75pt,yscale=-0.9,xscale=0.9]

\draw [line width=2.25]    (18,77) -- (646.43,77) (48,67) -- (48,87)(78,67) -- (78,87)(108,67) -- (108,87)(138,67) -- (138,87)(168,67) -- (168,87)(198,67) -- (198,87)(228,67) -- (228,87)(258,67) -- (258,87)(288,67) -- (288,87)(318,67) -- (318,87)(348,67) -- (348,87)(378,67) -- (378,87)(408,67) -- (408,87)(438,67) -- (438,87)(468,67) -- (468,87)(498,67) -- (498,87)(528,67) -- (528,87)(558,67) -- (558,87)(588,67) -- (588,87)(618,67) -- (618,87) ;
\draw [shift={(651.43,77)}, rotate = 180] [fill={rgb, 255:red, 0; green, 0; blue, 0 }  ][line width=0.08]  [draw opacity=0] (16.07,-7.72) -- (0,0) -- (16.07,7.72) -- (10.67,0) -- cycle    ;
\draw [shift={(18,77)}, rotate = 0] [color={rgb, 255:red, 0; green, 0; blue, 0 }  ][fill={rgb, 255:red, 0; green, 0; blue, 0 }  ][line width=2.25]      (0, 0) circle [x radius= 5.36, y radius= 5.36]   ;
\draw [color={rgb, 255:red, 208; green, 2; blue, 27 }  ,draw opacity=1 ][line width=1.5]  [dash pattern={on 1.69pt off 2.76pt}]  (588,50.55) -- (588,123.73) ;
\draw [color={rgb, 255:red, 208; green, 2; blue, 27 }  ,draw opacity=1 ][line width=1.5]  [dash pattern={on 1.69pt off 2.76pt}]  (528,52.55) -- (528,177.05) ;
\draw [color={rgb, 255:red, 208; green, 2; blue, 27 }  ,draw opacity=1 ][line width=1.5]  [dash pattern={on 1.69pt off 2.76pt}]  (408,51.36) -- (407.43,226.36) ;
\draw [color={rgb, 255:red, 208; green, 2; blue, 27 }  ,draw opacity=1 ][line width=1.5]  [dash pattern={on 1.69pt off 2.76pt}]  (168,49.91) -- (167.43,277.68) ;
\draw [color={rgb, 255:red, 208; green, 2; blue, 27 }  ,draw opacity=1 ][line width=2.25]    (618,78.16) -- (618,277.68) ;
\draw [shift={(618,277.68)}, rotate = 90] [color={rgb, 255:red, 208; green, 2; blue, 27 }  ,draw opacity=1 ][fill={rgb, 255:red, 208; green, 2; blue, 27 }  ,fill opacity=1 ][line width=2.25]      (0, 0) circle [x radius= 5.36, y radius= 5.36]   ;
\draw [shift={(618,78.16)}, rotate = 90] [color={rgb, 255:red, 208; green, 2; blue, 27 }  ,draw opacity=1 ][fill={rgb, 255:red, 208; green, 2; blue, 27 }  ,fill opacity=1 ][line width=2.25]      (0, 0) circle [x radius= 5.36, y radius= 5.36]   ;
\draw [color={rgb, 255:red, 208; green, 2; blue, 27 }  ,draw opacity=1 ][line width=2.25]    (593.43,123.73) -- (618,123.73) ;
\draw [shift={(618,123.73)}, rotate = 0] [color={rgb, 255:red, 208; green, 2; blue, 27 }  ,draw opacity=1 ][fill={rgb, 255:red, 208; green, 2; blue, 27 }  ,fill opacity=1 ][line width=2.25]      (0, 0) circle [x radius= 5.36, y radius= 5.36]   ;
\draw [shift={(588.43,123.73)}, rotate = 0] [fill={rgb, 255:red, 208; green, 2; blue, 27 }  ,fill opacity=1 ][line width=0.08]  [draw opacity=0] (14.29,-6.86) -- (0,0) -- (14.29,6.86) -- cycle    ;
\draw [color={rgb, 255:red, 208; green, 2; blue, 27 }  ,draw opacity=1 ][line width=2.25]    (533,175.05) -- (618,175.05) ;
\draw [shift={(618,175.05)}, rotate = 0] [color={rgb, 255:red, 208; green, 2; blue, 27 }  ,draw opacity=1 ][fill={rgb, 255:red, 208; green, 2; blue, 27 }  ,fill opacity=1 ][line width=2.25]      (0, 0) circle [x radius= 5.36, y radius= 5.36]   ;
\draw [shift={(528,175.05)}, rotate = 0] [fill={rgb, 255:red, 208; green, 2; blue, 27 }  ,fill opacity=1 ][line width=0.08]  [draw opacity=0] (14.29,-6.86) -- (0,0) -- (14.29,6.86) -- cycle    ;
\draw [color={rgb, 255:red, 208; green, 2; blue, 27 }  ,draw opacity=1 ][line width=2.25]    (412.43,226.36) -- (618,226.36) ;
\draw [shift={(618,226.36)}, rotate = 0] [color={rgb, 255:red, 208; green, 2; blue, 27 }  ,draw opacity=1 ][fill={rgb, 255:red, 208; green, 2; blue, 27 }  ,fill opacity=1 ][line width=2.25]      (0, 0) circle [x radius= 5.36, y radius= 5.36]   ;
\draw [shift={(407.43,226.36)}, rotate = 0] [fill={rgb, 255:red, 208; green, 2; blue, 27 }  ,fill opacity=1 ][line width=0.08]  [draw opacity=0] (14.29,-6.86) -- (0,0) -- (14.29,6.86) -- cycle    ;
\draw [color={rgb, 255:red, 208; green, 2; blue, 27 }  ,draw opacity=1 ][line width=2.25]    (172.43,277.68) -- (618,277.68) ;
\draw [shift={(618,277.68)}, rotate = 0] [color={rgb, 255:red, 208; green, 2; blue, 27 }  ,draw opacity=1 ][fill={rgb, 255:red, 208; green, 2; blue, 27 }  ,fill opacity=1 ][line width=2.25]      (0, 0) circle [x radius= 5.36, y radius= 5.36]   ;
\draw [shift={(167.43,277.68)}, rotate = 0] [fill={rgb, 255:red, 208; green, 2; blue, 27 }  ,fill opacity=1 ][line width=0.08]  [draw opacity=0] (14.29,-6.86) -- (0,0) -- (14.29,6.86) -- cycle    ;
\draw  [color={rgb, 255:red, 208; green, 2; blue, 27 }  ,draw opacity=1 ][fill={rgb, 255:red, 208; green, 2; blue, 27 }  ,fill opacity=1 ] (164,77.1) .. controls (164,74.84) and (165.84,73) .. (168.1,73) .. controls (170.36,73) and (172.2,74.84) .. (172.2,77.1) .. controls (172.2,79.36) and (170.36,81.2) .. (168.1,81.2) .. controls (165.84,81.2) and (164,79.36) .. (164,77.1) -- cycle ;
\draw  [color={rgb, 255:red, 208; green, 2; blue, 27 }  ,draw opacity=1 ][fill={rgb, 255:red, 208; green, 2; blue, 27 }  ,fill opacity=1 ] (404,77.1) .. controls (404,74.84) and (405.84,73) .. (408.1,73) .. controls (410.36,73) and (412.2,74.84) .. (412.2,77.1) .. controls (412.2,79.36) and (410.36,81.2) .. (408.1,81.2) .. controls (405.84,81.2) and (404,79.36) .. (404,77.1) -- cycle ;
\draw  [color={rgb, 255:red, 208; green, 2; blue, 27 }  ,draw opacity=1 ][fill={rgb, 255:red, 208; green, 2; blue, 27 }  ,fill opacity=1 ] (524,77.1) .. controls (524,74.84) and (525.84,73) .. (528.1,73) .. controls (530.36,73) and (532.2,74.84) .. (532.2,77.1) .. controls (532.2,79.36) and (530.36,81.2) .. (528.1,81.2) .. controls (525.84,81.2) and (524,79.36) .. (524,77.1) -- cycle ;
\draw  [color={rgb, 255:red, 208; green, 2; blue, 27 }  ,draw opacity=1 ][fill={rgb, 255:red, 208; green, 2; blue, 27 }  ,fill opacity=1 ] (584,77.1) .. controls (584,74.84) and (585.84,73) .. (588.1,73) .. controls (590.36,73) and (592.2,74.84) .. (592.2,77.1) .. controls (592.2,79.36) and (590.36,81.2) .. (588.1,81.2) .. controls (585.84,81.2) and (584,79.36) .. (584,77.1) -- cycle ;

\draw (535,94.05) node [anchor=north west][inner sep=0.75pt]  [font=\LARGE,color={rgb, 255:red, 208; green, 2; blue, 27 }  ,opacity=1 ]  {$\hat{T}_{n,1}^{( D)}$};
\draw (473,146.17) node [anchor=north west][inner sep=0.75pt]  [font=\LARGE,color={rgb, 255:red, 208; green, 2; blue, 27 }  ,opacity=1 ]  {$\hat{T}_{n,2}^{( D)}$};
\draw (345,198.1) node [anchor=north west][inner sep=0.75pt]  [font=\LARGE,color={rgb, 255:red, 208; green, 2; blue, 27 }  ,opacity=1 ]  {$\hat{T}_{n,3}^{( D)}$};
\draw (114,244.23) node [anchor=north west][inner sep=0.75pt]  [font=\LARGE,color={rgb, 255:red, 208; green, 2; blue, 27 }  ,opacity=1 ]  {$\hat{T}_{n,4}^{( D)}$};
\draw (42,34) node [anchor=north west][inner sep=0.75pt]  [font=\LARGE] [align=left] {1};
\draw (72,34) node [anchor=north west][inner sep=0.75pt]  [font=\LARGE] [align=left] {2};
\draw (101,35) node [anchor=north west][inner sep=0.75pt]  [font=\LARGE] [align=left] {3};
\draw (611,34) node [anchor=north west][inner sep=0.75pt]  [font=\LARGE] [align=left] {n};
\draw (568.14,20) node [anchor=north west][inner sep=0.75pt]  [font=\LARGE,color={rgb, 255:red, 208; green, 2; blue, 27 }  ,opacity=1 ] [align=left] {n-1};
\draw (510.14,20) node [anchor=north west][inner sep=0.75pt]  [font=\LARGE,color={rgb, 255:red, 208; green, 2; blue, 27 }  ,opacity=1 ] [align=left] {n-3};
\draw (387.14,20) node [anchor=north west][inner sep=0.75pt]  [font=\LARGE,color={rgb, 255:red, 208; green, 2; blue, 27 }  ,opacity=1 ] [align=left] {n-7};
\draw (148,20) node [anchor=north west][inner sep=0.75pt]  [font=\LARGE,color={rgb, 255:red, 208; green, 2; blue, 27 }  ,opacity=1 ] [align=left] {n-15};
\end{tikzpicture}
\caption{Visual illustration of the dyadic grid used in computing the stopping times $N_D$ and $N_E$.}
\label{figure: dyadic grid}
\end{figure}

We start by describing our approach to online change point detection in Scenario \ref{scenario: deterioration}, in this setting. Note that since $\beta_0$ is know, at each time step $n$ having observed price pairs $(X_1, Y_1,), \dots, (X_n, Y_n)$ the spread valued $Z_1, \dots, Z_n$ are likewise known. In light of the sequential testing problem \eqref{equation: testing problem - deterioration}, at every such $n$ we apply localized tests to data indexed on particular sub-intervals of $\{ 1, \dots, n \}$ for the local null that the auto-regressive coefficient is smaller than $\kappa$ against the local alternative that the coefficient is larger than $\kappa$. Consequently, we declare a change point at the first $n$ for which at least one such test rejects its null. Regarding the time scales on which local test are carried out, at each time step $n$ we opt for a dyadic grid of time scales of the form $\{n-2^j+1, \dots, n\}$ for $j = 1, \dots, \lfloor \log_2 (n) \rfloor $ -- see Figure~\ref{figure: dyadic grid} for a visual illustration. The rationale for testing over a dyadic grid is twofold. First, only a logarithmic number of tests must be performed with each new observation; therefore, provided each local test can be computed in $\mathcal{O}(1)$ use of the dyadic grid results in an algorithm with $\mathcal{O} (\log (n))$ time complexity at the $n$-th iteration, in the worst case. Second, the grid is sufficiently dense, so the obtained stopping time has essentially the same behavior as the computationally infeasible variant, which considers every possible candidate change point location at each time step.
The first use of an exponential grid in online change point detection appears to be due to \cite{lai95sequential}. Recently, similar techniques have been used by \cite{yu2023note} and \cite{kalinke2025optimal}. 

Turning to the local test, for each $n \in \mathbb{N}$ and $j \leq \log_2 (n)$, each local test for data indexed on $\{ n-2^j + 1. \dots, n \}$ is based on the statistic
\begin{equation}
T_{n,j}^{(D)} = \sqrt{\sum_{t = n - 2^j + 1}^n Z_{t-1}^2} \left ( \hat{\phi}_{n,j} - \kappa \right ), \hspace{2em} \text{with} \hspace{2em} \hat{\phi}_{n,j} = \frac{\sum_{t=n - 2^j + 1}^n Z_t Z_{t-1}}{\sum_{t=n - 2^j + 1}^n Z_{t-1}^2}. 
\label{equation: log_LR_stat}
\end{equation}
In equation \eqref{equation: log_LR_stat} the quantity $\hat{\phi}_{n,j}$ is a local estimator for the auto-regressive coefficient, and $T_{n,j}^{(D)}$ can be associated with the square root of a quasi-likelihood ratio statistic, derived from the likelihood ratio statistic for testing the null that a sequence of $2^j$ observations from an auto-regressive process driven by Gaussian noise have coefficient smaller than $\kappa$ -- see Proposition~\ref{clry: LR stat}. Notice however that Scenario \ref{scenario: deterioration} does not require $\phi_t$ to be constant, either before or after the change. Finally, our estimator for $\eta$ in Scenario~\ref{scenario: deterioration} is given by 
\begin{equation}
    N_D = \inf \left\{ n \geq 2 \mid \cup_{j=0}^{\log_2 (n)} T_{n,j}^{(D)} > \lambda \right\}. 
    \label{equation: N_D}
\end{equation}
This corresponds to the first time a local likelihood ratio statistic computed over the dyadic grid shown in Figure~\ref{figure: dyadic grid} is larger than a given threshold. Note that the threshold $\lambda > 0$ is a tuning parameter which should be chosen in such a way that $N_{D}$ attains a desired average run length, as defined in \eqref{equation: ARL}. Further details on this choice will be provided in Sections \ref{section: theoretical guarantees} and \ref{section: threshold calibration}. 

Next we explain our approach in Scenario~\ref{scenario: emergence}. Observe that Scenarios~\ref{scenario: deterioration} and \ref{scenario: emergence} are symmetric, and for admissible $(n,j)$ pairs evidence against the null in \eqref{equation: testing problem - emergence} is given by $(\kappa - \hat{\phi}_{n,j})$. Therefore, putting $T^{(E)}_{n,j} = - T^{D}_{n,j}$, our estimator for $\eta$ in Scenario~\ref{scenario: emergence} is given by
\begin{equation}
    N_E = \inf \left\{ n \geq 2 \mid \cup_{j=0}^{\log_2 (n)} T_{n,j}^{(E)} > \lambda \right\}. 
    \label{equation: N_E}
\end{equation}

\subsubsection{Unknown hedge ratio} \label{section: unknown hedge ratio}

Next we study the setting in which $\beta_0$ is unknown. Therefore, we only have indirect access to the spread via the sequentially observed price process $(X_t, Y_t)_{t \in \mathbb{Z}}$. This is the standard setup in practical pairs trading problems, where the hedge ratio is not directly observable and must be estimated from historical data. \cite{ernestchan13} discusses the practical necessity of this estimation, while \cite{cuturi13} address the estimation challenge directly by proposing a method to construct mean-reverting portfolios without prior knowledge of the hedge ratio, underscoring the central role of estimation in successful pairs trading strategies. In this setting we assume access to historical data with which one may consistently estimate the unknown hedge ratio.

\begin{assumption}
For some $\nu \in \mathbb{N}$ we have access to historical data $\{ (X_t, Y_t) \mid t=-\nu, \dots. -1 \}$ where $\phi_t \leq \kappa$ for $\forall t = -\nu, \dots, -1$. 
\label{assumption: historical data}
\end{assumption}
With this assumption in place the hedge ratio can be estimated using least squares via 
\begin{equation*}
    \hat{\beta}_\nu = \left ( \sum_{t=-\nu}^{-1} X_t^2 \right ) ^{-1}\sum_{t=-\nu}^{-1} X_t Y_t. 
\end{equation*}
The least squares estimator enjoys super consistency \cite[Chapter 19]{hamilton2020time} in the sense that $\hat{\beta}_\nu = \beta_0 + \mathcal{O}_\mathbb{P}(\nu^{-1})$, and the super consistent estimator provides a reliable basis for estimating the unobserved spread process via $\hat{Z}_t = Y_t - \hat{\beta}_\nu X_t$. Consequently, for each $(n,j)$ pair an analogue to $T^{(D)}_{n,j}$ can be formed by replacing $Z$'s in \eqref{equation: log_LR_stat} with the $\hat{Z}$'s defined earlier. We refer to this statistic as $\hat{T}^{(D)}_{n,j}$, and following the logic in Section~\ref{section: unknown hedge ratio} put $\hat{T}^{(E)}_{n,j} = -\hat{T}^{(D)}_{n,j}$. Finally, our estimator for $\eta$ in Scenarios \ref{scenario: deterioration} and \ref{scenario: emergence} respectively is given by 
\begin{equation}
\hat{N}_D = \inf \left\{ n \geq 2 \mid \cup_{j=0}^{\log_2 (n)} \hat{T}_{n,j}^{(D)} > \lambda \right\} \quad \text{and} \quad \hat{N}_E = \inf \left\{ n \geq 2 \mid \cup_{j=0}^{\log_2 (n)} \hat{T}_{n,j}^{(E)} > \lambda \right\}.
\label{equation: stopping times with unknown hedge ratio}
\end{equation}

Note that the threshold $\lambda$ should again be chosen so that the stopping times attain a desired average run length. However, since estimating the hedge ratio slightly increases the magnitude of the fluctuations of the local test statistics the choice will be slightly different than for the stopping times defined in the previous section. 

\subsection{Theoretical guarantees} \label{section: theoretical guarantees}

In this section we explore the theoretical properties of the stopping times introduced in Sections \ref{section: known hedge ratio} and \ref{section: unknown hedge ratio}. We show that with an appropriate choice of the threshold $\lambda$ the stopping times can be made to achieve a desired average run length. Moreover, with the same choice of $\lambda$ the stopping times exhibit an expected detection delay which is essentially unimprovable from a minimax perspective, up to logarithmic terms. 

\subsubsection{Theoretical guarantees when the hedge ratio is known}

We begin by studying the behavior of the stopping times designed in Section~\ref{section: known hedge ratio} in which the hedge ratio is known. The following assumption, which requires the noise driving the spread process to be sub-Gaussian, will be required. 

\begin{assumption}[Properties of $\varepsilon$]
$(\varepsilon_t)_{t \in \mathbb{N}}$ is an independent sequence of zero mean sub-Gaussian random variables, with common variance proxy\footnote{A scalar random variable $W$ 
is said to have variance proxy $s^2$ if $\mathbb{E}[e^{t(W - \mathbb{E}[W])}] \leq e^{\frac{s^2 t^2}{2}}$ for all $t \in \mathbb{R}$; see also Section 2.1.2 in \cite{wainwright2019high}.} $\varsigma_{\epsilon}^2 < \infty$ and variances bounded from below by an absolute constant $\sigma^2_\varepsilon > 0$. 
\label{assumption: epsilon sub gaussian}
\end{assumption}

Note that in the absence of any assumptions on $\{\phi_t\}$ the change point under either of Scenarios \ref{scenario: deterioration} and \ref{scenario: emergence} may be impossible to detect, since the auto-regressive coefficient can be arbitrarily close to $\kappa$ after the change. It is therefore necessary to impose the following additional assumption, which requires that the difference between $\kappa$ and the value of the coefficient is bounded from below. The smallest absolute distance between $\kappa$ and $\phi_t$ after the change will play an important role in determining the average detection delays of the stopping times defined previously. 

\begin{assumption}[Minimum change size under Scenarios \ref{scenario: deterioration} and \ref{scenario: emergence}]
\leavevmode
\begin{enumerate}[(i)]
    \item There is a $\phi_{D} > \kappa$ such that, under Scenario \ref{scenario: deterioration}, $\phi_t \geq \phi_{D}$ for all $t \geq \eta$. Consequently put $\Delta_{\text{D}} \coloneq (\phi_{D} - \kappa)$.
    \item There is a $\phi_E < \kappa$ such that, under Scenario \ref{scenario: emergence}, $\phi_t \leq \phi_E$ for all $t \geq \eta$. Consequently put $\Delta_{\text{E}} = (\kappa - \phi_E)$. 
\end{enumerate}
\label{assumption: min jump}
\end{assumption}

With the above assumptions in place, we have the following results on the finite sample behavior of the stopping times $N_D$ and $N_E$. 

\begin{theorem}[Finite sample guarantees with known hedge ratio]
Grant Assumptions \ref{assumption: epsilon sub gaussian} and \ref{assumption: min jump} hold. For any $\gamma > 1$, choosing $\lambda \geq C_1 \sqrt{\log (\gamma)}$ it holds that: 
\begin{enumerate}[(i)]
    \item Under Scenario \ref{scenario: deterioration} the average run length of $N_D$ satisfies $\mathbb{E}_\infty \left [ N_D \right ] \geq \gamma$, and the average detection delay of $N_D$ satisfies
    \begin{equation*}
        \sup_{\eta \geq 0} \mathbb{E}_{\eta} \left [ \left ( N_D - \eta \right )^+ \right ] \leq 2 \vee \{C_2 \Delta_D^{-2} \log (\gamma)\}. 
    \end{equation*}
    \item Under Scenario \ref{scenario: emergence} the average run length of $N_E$ satisfies $\mathbb{E}_\infty \left [ N_E \right ] \geq \gamma$, and the average detection delay of $N_E$ satisfies 
    \begin{equation*}
        \sup_{\eta \geq 0} \mathbb{E}_{\eta} \left [ \left ( N_E - \eta \right )^+ \right ] \leq 2 \vee \{C_2 \Delta_E^{-2} \log (\gamma)\}. 
    \end{equation*}
\end{enumerate}
Here $C_1$ and $C_2$ are absolute constants which do not depend on $\gamma$, $\Delta_D$, or $\Delta_E$.
\label{theorem: N_D guarantees - hedge known}
\end{theorem}

We now investigate the optimality of the average detection delay bounds established in Theorem \ref{theorem: N_D guarantees - hedge known}. The following Corollary is a direct result of Theorem 1 in \cite{lai98}: 

\begin{corollary}[Information theoretic lower bound]
Let $\mathcal{Q}_\eta$ denote set of all joint distributions over random variables $(X_t, Y_t)_{t = -\infty}^{+\infty}$ satisfying Scenario \ref{scenario: deterioration} with a change at some fixed $\eta \geq 0$, as well as Assumption \ref{assumption: epsilon sub gaussian} and part (i) of Assumption \ref{assumption: min jump}. It holds that 
\begin{equation*}
    \inf_{\hat{N}} \sup_{\eta \geq 0} \sup_{P \in \mathcal{Q}_\eta} \mathbb{E}_P [(\hat{N} - \eta)^+ ] \geq C ( \Delta_D^{-2} + o(1)) \log (\gamma)
\end{equation*}
as $\gamma \rightarrow \infty$, for some absolute $C>0$ depending on the variance of $\varepsilon_t$. Note that the infimum is taken over all stopping times with average run length bounded from below by $\gamma$. 
\label{corollary: minimax lower bound}
\end{corollary}

Corollary \ref{corollary: minimax lower bound} reveals that the detection delay of $N_D$ is essentially optimal from a minimax perspective, in the sense that (up to multiplicative constants) no stopping time with average run length bounded by $\gamma$ will attain a smaller detection delay. An analogue to Corollary \ref{corollary: minimax lower bound} for Scenario \ref{scenario: emergence} can be established using identical techniques, thereby establishing that $N_E$ is likewise optimal from a minimax perspective. 

\subsubsection{Theoretical guarantees when the hedge ratio is unknown}

Next we study the stopping times introduced in Section \ref{section: unknown hedge ratio}, for the setting in which the hedge ratio is unknown. In this setting, the following additional assumptions are necessary: 

\begin{assumption}[Properties of $U$]
\label{assumption: U weak convergence}
$U_{-\nu}, U_{-\nu+1}, \dots$ is a sequence of zero mean independent and identically distributed sub-Gaussian random variables with common variance proxy $\varsigma_U^2 < \infty$, and common distribution function $F_U$ admitting a density with respect to the Lebesgue measure which is bounded from above by an absolute constant.
\end{assumption}

\begin{assumption}[Finite history]
\label{assumption: U indep Z}
$X_{-\nu}$ is a sub-Gaussian random variable with variance proxy $\zeta_X^2 < \infty$.
\end{assumption}

Some remarks are in order. Assumption~\ref{assumption: U weak convergence} gives sufficient conditions for allowing scaled partial sums of the $U$'s to be approximated by increments of a Wiener process in finite samples, via the celebrated Koml{\'o}s Major Tusn{\'a}dy Theorem \citep{komlos1975approximation}. This result is necessary for finite sample control of the estimated hedge ratio; see Theorem~\ref{theorem: hedge ratio bound} in the appendix. Assumption~\ref{assumption: U indep Z} holds in the presence of Assumption \ref{assumption: U weak convergence} whenever the process $(X_t)_{t \in \mathbb{N}}$ starts at some finite time $-\tau \leq -\nu$, and is required in order to guarantee that $\hat{Z}$, the estimated spread, has finite variance. With the above assumptions in place we have the following result on the behavior of $\hat{N}_D$. 

\begin{theorem}[Finite sample guarantees on with unknown hedge ratio]
Grant Assumptions \ref{assumption: historical data}, \ref{assumption: epsilon sub gaussian}, \ref{assumption: min jump} \ref{assumption: U indep Z}, and \ref{assumption: U weak convergence} hold. Assume also that for some $\epsilon > 0$ it holds that $\sup_t |\phi_t| < 1 - \varepsilon$. For some  $C_1 > 0$ and any $\gamma \in (2, C_1 \nu )$, where $\nu$ represents the number of observations used to estimate the hedge ratio in Assumption~\ref{assumption: historical data}, choosing $\lambda \geq C_2 \sqrt{\log (\gamma)}$ it holds that:
\begin{enumerate}[(i)]
    \item Under Scenario \ref{scenario: deterioration} the average run length of $\hat{N}_D$ satisfies $\mathbb{E}_\infty  [ \hat{N}_D ] \geq \gamma$, and the average detection delay of $\hat{N}_D$ satisfies 
    \begin{equation*}
        \sup_{\eta \geq 0} \mathbb{E}_{\eta} [ ( \hat{N}_D \wedge \gamma - \eta  )^+ ] \leq 2 \vee \{ C_3 \Delta_D^{-2} \log^{5/2} (\gamma) \}. 
    \end{equation*}
    \item Under Scenario \ref{scenario: emergence} the average run length of $\hat{N}_E$ satisfies $\mathbb{E}_\infty  [ \hat{N}_E ] \geq \gamma$, and the average detection delay of $\hat{N}_E$ satisfies 
    \begin{equation*}
        \sup_{\eta \geq 0} \mathbb{E}_{\eta} [ ( \hat{N}_E \wedge \gamma - \eta  )^+ ] \leq 2 \vee \{ C_3 \Delta_E^{-2} \log^{5/2} (\gamma) \}. 
    \end{equation*}
\end{enumerate}
Here $C_1, C_2, C_3$ are absolute constants which do not depend on $\gamma$, $\Delta_D$, or $\Delta_E$.
\label{theorem: N_D guarantees - hedge unknown}
\end{theorem}

The results in Theorem~\ref{theorem: N_D guarantees - hedge unknown} differ slightly from those in Theorem~\ref{theorem: N_D guarantees - hedge known}, as we study the detection delay of $\hat{N}_D$ and $\hat{N}_E$ stopped at $\gamma$. This modification is necessary since, when the hedge ratio is unknown, the stopping times are constructed using an estimate of the unobserved spread $Z_t$ given by $\hat{Z}_t = Z_t + X_{t} (\beta_0 - \hat{\beta}_\nu)$. Since $\hat{\beta}_\nu = \beta_0 + \mathcal{O}_\mathbb{P} (\nu^{-1})$ with $\nu \asymp \gamma$, and $X_t$ is a random walk, on large time scales the fluctuations in $X_t$ dominate the behavior of $\hat{Z}_t$. In other words, on larger time scales $\hat{Z}_t$ no longer approximates the unobserved spread and instead behaves like a random walk. Note however that, even in the setting of Theorem~\ref{theorem: N_D guarantees - hedge known} on time scales larger than the desired average run length one no longer has control over the false alarm of the stopping time. Therefore, it is natural to only consider detections before $\gamma$ to be significant.

\subsection{Threshold calibration} \label{section: threshold calibration}

The thresholds $\lambda$ implied by Theorems \ref{theorem: N_D guarantees - hedge known} and \ref{theorem: N_D guarantees - hedge unknown} depend on constants that are not straightforward to estimate from data, although they can be tracked in practice. In this section we present two resampling based methods for choosing $\lambda$ when one has access to data know to be from the global null of either of Scenarios \ref{scenario: deterioration} or \ref{scenario: emergence}. In the sequel, for a desired average run length $\gamma$ we assume access to an external dataset with $m \gg \gamma$ price pairs $(X_1', Y_1'), \dots, (X_m', Y_m')$ generated under the appropriate null hypothesis. In he setting where the hedge ratio is unknown the external can be taken to be the historical data in Assumption~\ref{assumption: historical data} used to estimate the hedge ratio. 

\subsubsection{Known hedge ratio case} \label{section: threshold calibration - known hedge ratio}

We begin with the setting in which the hedge ratio is known. To calibrate $\lambda$, we fit a time-varying AR(1) model without intercept using a rolling window of 60 observations to the observed spread. Specifically, for each window we estimate the autoregressive coefficient $\phi_t$ by ordinary least squares, and approximate the $\varepsilon$'s, the noise driving the spread, by the residuals obtained from the fitted model. Denoting these residuals by $\tilde{\varepsilon}$, we generate $B$ bootstrap paths by resampling these residuals and constructing the spread at time $t$ on the $b$-th bootstrap replication via $Z_{t,b}^* = \kappa Z_{t-1,b}^* + \tilde{\varepsilon}_{t,b}^*$, where $\tilde{\varepsilon}^*$ is sampled without replacement from the $\tilde{\varepsilon}$'s. For each path, one of $N_{D,b}^*(\lambda)$ or $N_{E,b}^*(\lambda)$ is computed according to either of \eqref{equation: N_D} or \eqref{equation: N_E}; note that these are functions of $\lambda$, which this point has not yet been determined. We then compute an average function, given by either of $N_{D}^* (\lambda) = \frac{1}{B} \sum_{b=1}^B N_{D,b}^*(\lambda)$ or $N_{E}^* (\lambda) = \frac{1}{B} \sum_{b=1}^B N_{E,b}^*(\lambda)$, and choose $\lambda$ via grid search so that the corresponding quantity is approximately equal to $\gamma$. Note that since the stopping times \eqref{equation: N_D} and \eqref{equation: N_E} can be computed efficiently, the procedure described is not overly computationally intensive in practice. The procedure is summarized in Algorithm \ref{algorithm: lambda choice known hedge ratio}. 

\begin{algorithm}[!h]
\caption{bootstrap estimation of the threshold $\lambda$ when the hedge ratio is known, under Scenario \ref{scenario: deterioration}.}
\label{algorithm: lambda choice known hedge ratio}
\vspace{0.2cm}

\KwIn{desired average run length $\gamma$, data $Z_1', \dots, Z_m'$ from the null of Scenario~\ref{scenario: deterioration}, bound on the auto-regressive parameter $\kappa$. }
\KwOut{threshold $\lambda$.}

\BlankLine

$(\tilde{\varepsilon}_1 \dots, \tilde{\varepsilon}_m) \gets \operatorname{AR\_residuals} (Z_1', \dots, Z_m')$ \\
\For{$b = 1, \dots B$}{
$(\tilde{\varepsilon}^*_{1,b}, \dots, \tilde{\varepsilon}^*_{m,b}) \gets \operatorname{resample} (\tilde{\varepsilon}_1 \dots, \tilde{\varepsilon}_m) $ \\
$Z_{t,b}^* = \kappa Z_{t-1,b}^* + \tilde{\varepsilon}_{t,b}^*$; $t = 1 , \dots, m$ \\
$N_{b}^* (\lambda) \leftarrow$ stopping time via \eqref{equation: N_D} or \eqref{equation: N_E} on $Z_b^*$'s
}

$N^* (\lambda) \gets \frac{1}{B}\sum_{b=1}^B N_{b}^* (\lambda)$

$\lambda \gets \min \{ \lambda : N^*(\lambda) = \gamma \}$

\KwRet{$\lambda$}
\end{algorithm}

\subsubsection{Unknown hedge ratio case} \label{section: threshold calibration - unknown hedge ratio}

Next we describe how $\lambda$ can be calibrated when the hedge ratio is unknown. In this setting fluctuations of the local test statistics are driven both by the noise driving the spread and by least squares estimator of the hedge ratio which is itself a random variable. Therefore, the process of estimating the hedge ratio needs to be incorporated into the procedure for calibrating $\lambda$.
We propose to begin by estimating the hedge ratio from the reference data then, calling this quantity $\hat{\beta}$, estimating the spread in the usual manner via $\hat{Z}_t' = Y_t' - \hat{\beta} X_t'$. Similar to the procedure in Section~\ref{section: threshold calibration - known hedge ratio} we estimate the noise driving the spread by the residuals form a time varying AR(1) process fit on the $\hat{Z}'$s, and moreover obtain the noise driving the $X$'s via increments $U_t' = X_t' - X_{t-1}'$. We generate $B$ bootstrap paths, and on each path the quantities $\{ U_{t}^* \}$ and $\{ \tilde{\varepsilon}_t^* \}$ are sampled with replacement from the corresponding sequences introduced previously. Consequently, for a given $\kappa$ we construct sequences (i) $X_t^* = X_{t-1}^* + U_t^*$, (ii) $Z_t^* = \kappa Z_{t-1}^* + \varepsilon_t^*$ and (iii) $Y_t^* = \hat{\beta} X_t^* + Z_t^*$ then apply the appropriate stopping time from Section~\ref{section: unknown hedge ratio} to the $X_t^*$'s and $Y_t^*$'s. The threshold is finally chosen via grid search so that the average of the $B$ stopping times is equal to the desired average run length. This procedure is described in Algorithm~\ref{alg:threshold_unknown}.

\begin{algorithm}[!h]
\caption{bootstrap estimation of the threshold $\lambda$ when the hedge ratio is unknown.}
\label{alg:threshold_unknown}
\vspace{0.2cm}

\KwIn{desired average run length $\gamma$, data $(X_1', Y_1') \dots, (X_m', Y_m')$ from the null of Scenario~\ref{scenario: deterioration}, bound on the auto-regressive parameter $\kappa$. }
\KwOut{threshold $\lambda$.}

\BlankLine

$\hat{\beta} \gets \operatorname{least\_squares} (X_1',Y_1', \dots, X_m', Y_m')$ \\
$\hat{Z}_t = Y_t - \hat{\beta} X_t$; $t = 1 , \dots, m$ \\
$(\tilde{\varepsilon}_1, \dots, \tilde{\varepsilon}_m) \gets \operatorname{AR\_residuals} (\hat{Z}_1, \dots, \hat{Z}_m)$

\BlankLine

\For{$b = 1, \dots, B$}{
$(\tilde{\varepsilon}^*_{1,b}, \dots, \tilde{\varepsilon}^*_{m,b}) \gets \operatorname{resample} (\tilde{\varepsilon}_1 \dots, \tilde{\varepsilon}_m) $ \\
$(U_{1,b}^*, \dots, U_{m,b}^*) \gets \operatorname{resample} (U_1, \dots, U_m)$ \\
$X_{t,b}^* = X_{t-1,b}^* + U_{t,b}^*$; $t = 1, \dots, m$ \\
$Z_{t,b}^* = \kappa Z_{t-b, b}^* + \tilde{\varepsilon}_{t,b}^*$; $t = 1, \dots, m$ \\
$Y_{t,b}^* = \hat{\beta} X_{t,b}^* + U_{t,b}^*$; $t = 1, \dots, m$ \\
$\hat{N}_b^*(\lambda) \gets$ stopping time via one of \eqref{equation: stopping times with unknown hedge ratio} on $(X^*_b, Y^*_b)$'s
}

$\hat{N}^* (\lambda) \gets \frac{1}{B}\sum_{b=1}^B \hat{N}_{b}^* (\lambda)$

$\lambda \gets \min \{ \lambda : \hat{N}^*(\lambda) = \gamma \}$

\KwRet{$\lambda$}

\end{algorithm}

\subsubsection{Simulation study: threshold calibration and ARL performance} \label{section: ARL simulation}

In this section we assess assess accuracy of the bootstrap procedures for threshold calibration proposed in the previous sections via two small simulation studies. We simulate the price pairs and spread process according to equations \eqref{equation: cointegration model} and \eqref{equation: spread process} respectively, with the $X$'s and $Z$'s driven by mutually and serially independent standard Gaussian noise. The time varying AR(1) coefficient it set to $0.5$ for all time steps, and the hedge ratio is set to 1. Both Scenarios \ref{scenario: deterioration} and \ref{scenario: emergence} are considered, where in both cases $\kappa = 0.5$. We consider desired average run lengths $\gamma \in \{50, 100, 200, 500\}$ and use the first $m \in \{100, 200, 500, 1000\}$ to calibrate the thresholds via Monte Carlo simulations, following Algorithm \ref{algorithm: lambda choice known hedge ratio} for the known hedge ratio case and Algorithm \ref{alg:threshold_unknown} for the unknown hedge ratio case. Tables~\ref{tab:arl_de_known} and~\ref{tab:arl_de_unknown} show the average run lengths for the known and unknown hedge ratio cases, with each reported value representing the mean across 500 simulated sample paths. In both cases, the realized ARLs closely match the target values. 

\begin{table}[!h]
\centering
\tiny
\begin{tabular}{cccc}
\toprule
 & \multicolumn{3}{c}{Average Run Length} \\
\cmidrule(l){2-4}
\multirow{1}{*}{ARL ($\gamma$)} & 
\multirow{1}{*}{Reference Data ($m$)} & 
Scenario D & 
Scenario E \\
\midrule
\multirow{4}{*}{50}
 & 100 & 51.71 & 50.47 \\
 & 200 & 50.88 & 52.94 \\
 & 500 & 51.15 & 51.72 \\
 & 1000 & 51.56 & 52.66 \\
\midrule
\multirow{4}{*}{100}
 & 100 & 102.39 & 104.35 \\
 & 200 & 103.38 & 108.28 \\
 & 500 & 103.46 & 101.92 \\
 & 1000 & 100.35 & 101.06 \\
\midrule
\multirow{4}{*}{200}
 & 100 & 201.68 & 201.26 \\
 & 200 & 207.64 & 202.53 \\
 & 500 & 203.33 & 202.35 \\
 & 1000 & 200.73 & 202.68 \\
\midrule
\multirow{4}{*}{500}
 & 100 & 512.83 & 507.04 \\
 & 200 & 512.83 & 504.22 \\
 & 500 & 505.85 & 519.24 \\
 & 1000 & 500.46 & 515.09 \\
\bottomrule
\end{tabular}
\caption{Average Run Length results for Scenario D and E with known hedge ratio ($\phi_0 = \kappa = 0.5$).}
\label{tab:arl_de_known}
\end{table}

\begin{table}[!h]
\centering
\tiny
\begin{tabular}{cccc}
\toprule
 & \multicolumn{3}{c}{Average Run Length} \\
\cmidrule(l){2-4}
\multirow{1}{*}{ARL ($\gamma$)} & 
\multirow{1}{*}{Reference Data ($\nu$)} & 
Scenario D & 
Scenario E \\
\midrule
\multirow{4}{*}{50}
 & 100 & 50.82 & 50.56 \\
 & 200 & 53.27 & 51.08 \\
 & 500 & 50.10 & 51.46 \\
 & 1000 & 50.10 & 51.67 \\
\midrule
\multirow{4}{*}{100}
 & 100 & 103.14 & 103.90 \\
 & 200 & 109.93 & 103.14 \\
 & 500 & 100.42 & 104.62 \\
 & 1000 & 100.30 & 103.31 \\
\midrule
\multirow{4}{*}{200}
 & 100 & 219.54 & 201.43 \\
 & 200 & 204.49 & 208.30 \\
 & 500 & 207.11 & 205.37 \\
 & 1000 & 201.97 & 204.64 \\
\midrule
\multirow{4}{*}{500}
 & 100 & 504.68 & 500.67 \\
 & 200 & 518.33 & 505.72 \\
 & 500 & 502.81 & 501.82 \\
 & 1000 & 517.01 & 502.03 \\
\bottomrule
\end{tabular}
\caption{Average Run Length results for Scenario D and E with unknown hedge ratio ($\phi_0 = \kappa = 0.5$).}
\label{tab:arl_de_unknown}
\end{table}

\section{Change point informed pairs trading with known hedge ratio} \label{section: real data example -- known hedge ratio}

\subsection{Setup: Air China AH Premium} \label{section: AH setup}

We illustrate the practical value of the stopping times introduced in Section~\ref{section: known hedge ratio}, designed for settings in which the hedge ratio is known, by showing how they can be used to manage the risk of pairs trading strategies involving two assets whose prices are linked by economic fundamentals. Specifically, we study a pairs trading strategy on Air China stock cross-listed on the Mainland China and Hong Kong exchanges. Since shares listed on the two exchanges pay the same dividends and bear the same voting rights, the hedge ratio in naturally fixed at $1$. The pairs trading strategy studied in this section will be based on the behavior of the so-called AH premium \citep{zhang2025ah}, which measures the price difference between a company’s A-shares (Mainland China) and H-shares (Hong Kong). 

\begin{figure}[htbp]
    \centering
    \includegraphics[width=1.0\textwidth]{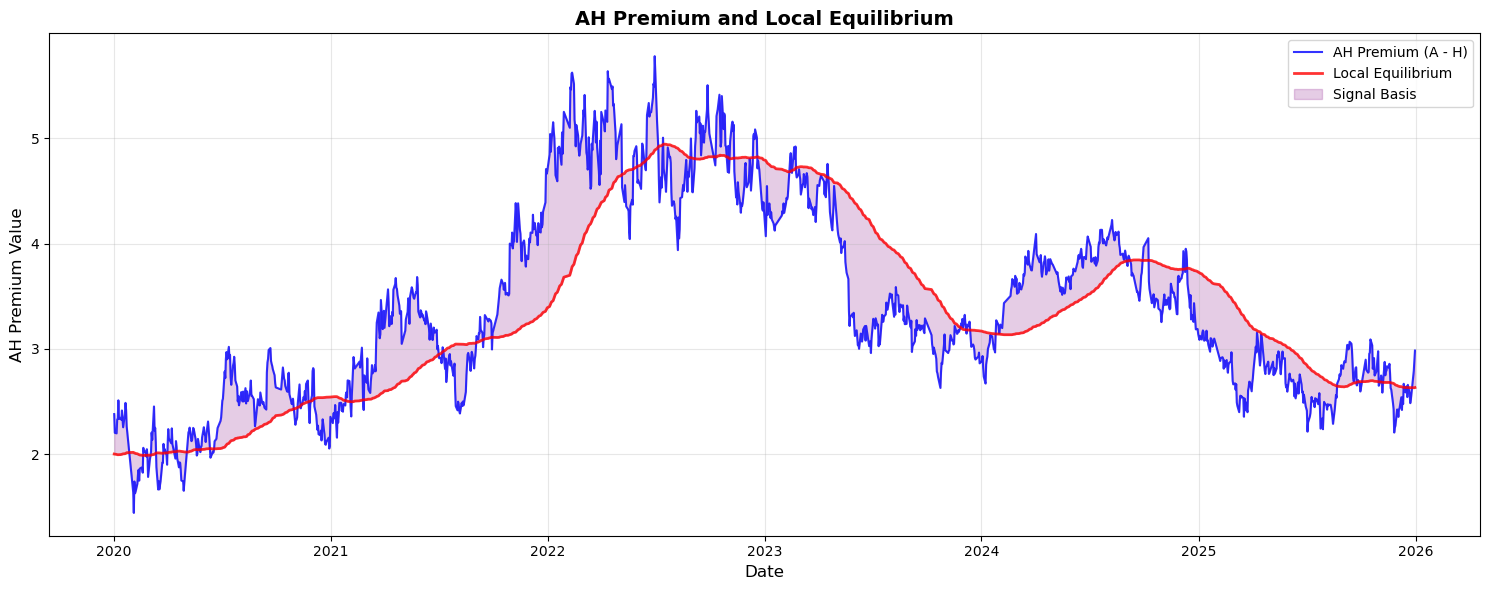}
    \caption{AH Premium ($\text{AH}_t$) and local equilibrium ($\tilde \mu_t$) over the backtesting window spanning January 2020 to December 2025. The shaded region is the difference between AH premium and the local equilibrium, which is the signal basis as shown in figure \ref{fig:signal_basis}.}
    \label{fig:ah_premium}
\end{figure}

\begin{figure}[htbp]
    \centering
    \includegraphics[width=1.0\textwidth]{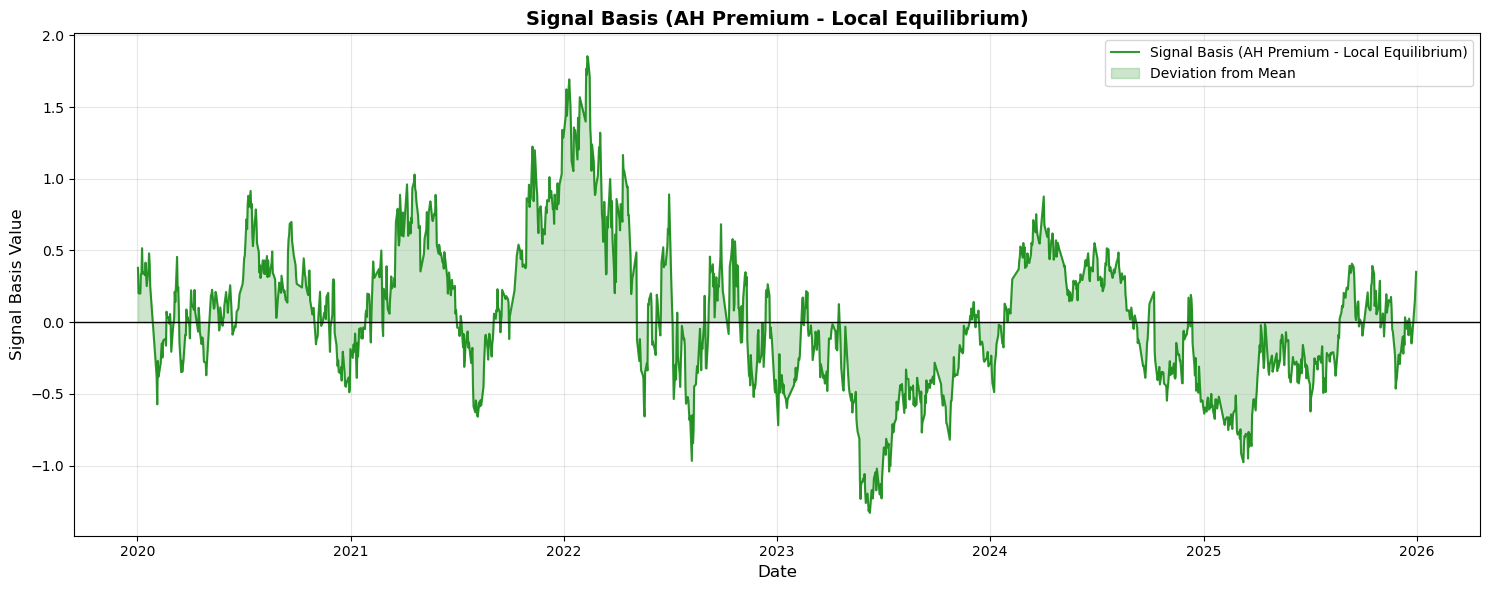}
    \caption{Signal basis ($\tilde Z_t$) over the backtest window spanning January 2020 to December 2025.}
    \label{fig:signal_basis}
\end{figure}

Let $A_t$ and $H_t$ denote, respectively, the A-share and H-share prices at time $t$. The AH premium at time $t$ is defined as the simple price difference $\text{AH}_t = A_t - H_t$. In practice, the AH premium fluctuates around a time-varying equilibrium, due to differences in market liquidity and arbitrage barriers in the two places; the Baidu Baike entry for the Hang Seng China AH Premium Index explicitly notes that ``the premium center changes over time"\footnote{See \cite{baike_ah_premium}; direct quote translated from simplified Chinese.}. In such settings traders will often estimate the time varying mean of the AH premium in an online fashion and build their trading strategy on the empirical residuals. We use a rolling average to model the time varying mean: at each time $t$ we estimate the mean using the past $W = 126$ trading days (half a year) via $\tilde{\mu}_t = \frac{1}{W} \sum_{i=t-W}^{t-1} \text{AH}_i$. The so-called signal basis is then defined as $\tilde{Z}_t = \text{AH}_t - \tilde{\mu}_t$. The empirical study in the sequel will be based on the Air China AH premium between the dates January 2020 to December 2025. Figure~\ref{fig:ah_premium} shows the evolution of the AH premium as well as the rolling mean, and he shaded purple area between them represents the signal basis. Figure~\ref{fig:signal_basis} presents the signal basis $\tilde{Z}_t$ alone. Positive values indicate the premium is above equilibrium, and negative values indicate it is below equilibrium.


When the AH premium deviates sufficiently from its time-varying mean, a mean-reverting force is expected to pull it back toward equilibrium. Consequently, a pairs trading strategy enters at extreme deviations and exits based on realized PnL (Profit and Loss). For an open position at time $t$, the unrealized PnL is the mark-to-market profit or loss computed from the current prices relative to the entry prices. For a long spread position (long A, short H) entered at time $\tau$, the unrealized PnL at time $t$ is given by:
$
\text{PnL}_{\tau,t} = Q_{\tau} \left[ (A_t - A_{\tau}) - (H_t - H_{\tau}) \right] = Q_{\tau}(\text{AH}_t - \text{AH}_{\tau}),
$
where $Q_{\tau}$ is the number of traded units of A (and H) share. For a short spread position, the sign is reversed. Upon exiting the position at time $t$, this unrealized PnL becomes realized $\text{PnL}_{\tau,t}$. 

A crucial distinction exists between the signal basis $\tilde{Z}_t$ and the AH premium $\text{AH}_t$: $\tilde{Z}_t$ serves exclusively as an entry trigger, identifying when the premium has deviated sufficiently from its equilibrium; however, once a position is entered, all exit decisions depend exclusively on $\text{AH}_t$, as it directly determines (un)realized PnL. 

\subsection{Change point informed pairs trading strategy}\label{section:cp_trading}

In this section we show how the stopping rules introduced in 
Section~\ref{section: known hedge ratio} can be used to manage the risk of a pairs trading strategy on the Air China AH premium. 

We begin by describing a baseline strategy, which does not monitor changes in the strength of mean reversion of the signal basis, and which will serve as a benchmark. For the baseline strategy, we monitor the signal basis $\tilde Z_t = \text{AH}_t - \tilde{\mu}_t$, where $\text{AH}_t$ is the AH premium (the difference between A-share and H-share prices) and $\tilde{\mu}_t$ is the estimated time-varying mean defined in the previous section. We compute the rolling variance 
of the AH premium over a window of length $W$: $\tilde{\sigma}_t^2 = 
\frac{1}{W-1} \sum_{i=t-W}^{t-1} (\text{AH}_i - \tilde{\mu}_t)^2$. 
Consequently, the strategy enters into a short position at time $\tau$ if the signal basis $\tilde Z_{\tau}$ is larger than $k_1 \tilde{\sigma}_{\tau}$, and enters into a long position if $\tilde Z_{\tau} < -k_1 \tilde{\sigma}_{\tau}$, for some positive constant $k_1$. We denote the position size of a trade entered at time $\tau$ by $Q_\tau$. The strategy exits the position and takes all realized profits at the first time point, say 
$t$, where realized PnL is larger than $k_2 \tilde{\sigma}_\tau Q_\tau$ for some positive constant $k_2$. Conversely, if at some time point $t$ the realized PnL is smaller than $-k_3 \tilde{\sigma}_\tau Q_\tau$ a stop loss condition is triggered. 

The strategy described is summarized in Table~\ref{table: baseline trading strategy - Air China}. The entry rules exploit mean reversion in the AH premium to its local equilibrium: the strategy enters when the premium deviates sufficiently from its local equilibrium. The exit rules are based on realized PnL relative to entry volatility, ensuring that profits are locked in when targets are met and losses are contained when risk limits are breached. By anchoring exit thresholds to $\tilde{\sigma}_{\tau}$, the strategy adapts to changing market 
conditions while maintaining consistent risk management across trades. The baseline strategy we applied is common in practice: entry signals are commonly defined as fixed multiples of the spread's standard deviation from the mean, while exits are triggered when realized PnL relative to the entry price reaches predetermined profit targets or stop-loss levels \citep{ernestchan13, conway2002daytrading, do2010does}. It is worth noting that optimizing this baseline is not our focus; we instead evaluate the added value of the change point detection mechanism when applied to a standard trading framework.

\begin{table}[h]
\centering
\begin{tabular}{>{\bfseries}l p{3.5cm} p{4cm} p{4cm}}
\toprule
\multicolumn{1}{c}{\textbf{Rule}} & \textbf{Condition} & \textbf{Interpretation} & \textbf{Action} \\
\midrule
Long entry & $\tilde Z_{\tau} < -k_1 \cdot \tilde{\sigma}_{\tau}$ & Premium is unusually low; expected to revert upward. & Buy the basis: long A-shares, short H-shares. \\
\midrule
Short entry & $\tilde Z_{\tau} > k_1 \cdot \tilde{\sigma}_{\tau}$ & Premium is unusually high; expected to revert downward. & Sell the basis: short A-shares, long H-shares. \\
\midrule
Take profit & $\text{PnL}_{\tau, t} > k_2 \cdot \tilde{\sigma}_{\tau} \cdot Q_{\tau}$ & Realized gain exceeds profit target based on entry risk. & Exit position to lock in profit. \\
\midrule
Stop loss & $\text{PnL}_{\tau, t} < -k_3 \cdot \tilde{\sigma}_{\tau} \cdot Q_{\tau}$ & Realized loss exceeds maximum acceptable risk exposure. & Exit position to limit further losses. \\
\bottomrule
\end{tabular}
\caption{Baseline pairs trading strategy for the Air China AH Premium.}
\label{table: baseline trading strategy - Air China}
\end{table}

We now augment the baseline strategy by incorporating the signals 
generated from the change point detection method introduced in 
Section~\ref{section: known hedge ratio}. The strategy trades only when the signal basis exhibits strong mean 
reversion; during weak mean-reverting periods, no trades are executed to avoid losses. However, one may also have an intermediate regime where the mean reversion is deemed to be moderate, and a trader is therefore willing to risk a portion of the available capital. For each $\kappa \in \{\kappa_1, \kappa_2\}$ with $\kappa_1 < \kappa_2$, 
we apply the sequential change point detection procedure from 
Section~\ref{section: known hedge ratio} to the signal basis 
$\tilde Z_t$. The detector monitors the $\phi_t$ and alternates between two regimes: fast ($\phi_t < \kappa_i$ with $i \in \{ 1, 2 \}$) and slow 
($\phi_t > \kappa_i$ with $i \in \{ 1, 2 \}$). Starting from an initial regime estimated from historical data, the detector declares a change when the test statistic exceeds a pre-calibrated threshold, at which point the regime switches to the opposite state. The detector continues to monitor for subsequent changes, allowing for multiple regime switches over time.

This procedure yields two separate regime classifications, one for each $\kappa$ value. The two classifications are then combined as follows: when both detectors classify the regime as fast ($\phi_t \le \kappa_1$), the combined regime is designated as fast; when both classify it as slow ($\phi_t > \kappa_2$), the combined regime is designated as slow; and when the two detectors disagree ($\kappa_1 < \phi_t \leq \kappa_2$), the combined regime is designated as moderate. Based on the combined regime, Table~\ref{table: change point strategy - Air China} summarizes 
the trading rules: full capital allocation in the fast regime, $x\%$ capital usage in the moderate regime, and no trading in the slow regime.

\begin{table}[h]
\centering
\begin{tabular}{>{\bfseries}l p{3cm} p{4cm} p{4cm}}
\toprule
\multicolumn{1}{c}{\textbf{Rule}} & \textbf{Condition} & \textbf{Interpretation} & \textbf{Action} \\
\midrule
No trading & $\phi_t > \kappa_2$ & Slow mean reversion. & Do not execute any trades; reserve all capital. \\
\midrule
Limited trading & $\kappa_1 < \phi_t \le \kappa_2$ & Moderate mean reversion. & Execute trades with $x\%$ of available capital. \\
\midrule
Full trading & $\phi_t \le \kappa_1$ & Fast mean reversion. & Execute trades with all available capital. \\
\bottomrule
\end{tabular}
\caption{Change point informed pairs trading strategy for the Air China AH Premium.}
\label{table: change point strategy - Air China}
\end{table}

Some remarks on the two trading strategies described are in order. Upon entry at time $\tau$, the position size is $Q_{\tau} = K_{\tau} / |\text{AH}_{\tau}|$, where $K_{\tau}$ denotes the available capital before entry. With cost rate $c = 0.10\%$ (10 basis points), the entry cost is $c Q_{\tau}(A_{\tau} + H_{\tau})$, where $A_{\tau}$ and $H_{\tau}$ are the A-share and H-share prices at entry time $\tau$. Immediately after paying this cost, the capital available for future deployment becomes $K_{\tau}^{\text{after}} = K_{\tau} - c Q_{\tau}(A_{\tau} + H_{\tau})$. During the holding period, $K_t$ remains fixed at $K_{\tau}^{\text{after}}$, since no capital is freed or deployed while the position is open. However, total portfolio equity $E_t$ fluctuates with the unrealized PnL of the open position: $E_t = K_{\tau}^{\text{after}} + \text{unrealized PnL}_{\tau, t}$. For a long spread trade, the unrealized PnL at time $t$ is $Q_{\tau}(\text{AH}_t - \text{AH}_{\tau})$; for a short spread trade, the sign is reversed. Upon exit at time $\tau'$, the realized PnL is $Q_{\tau}(\text{AH}_{\tau'} - \text{AH}_{\tau})$ for a long trade (and its negative for a short trade). The exit cost is $c Q_{\tau}(A_{\tau'} + H_{\tau'})$, where $A_{\tau'}$ and $H_{\tau'}$ are the prices at exit. The capital after exit is therefore:
$
K_{\tau'}^{\text{after}} = K_{\tau}^{\text{after}} + Q_{\tau}(\text{AH}_{\tau'} - \text{AH}_{\tau}) - c Q_{\tau}(A_{\tau'} + H_{\tau'}).
$
Since no position remains open at exit, total equity equals this capital balance: $E_{\tau'} = K_{\tau'}^{\text{after}}$.

For both strategies, we set the entry threshold to $k_1 = 1.0$, the take-profit threshold to $k_2 = 1.0$, and the stop-loss threshold to $k_3 = 1.0$. The choice of entry and exit thresholds is beyond our scope, as our focus is on evaluating whether the change point detection mechanism can improve the baseline strategy's performance. In practice, thresholds are selected via convention and empirical testing, though no universal optimum exists across assets and regimes; optimal values 
are data-dependent \citep{ernestchan13, conway2002daytrading, 
do2010does, garcia2025fattails}. We acknowledge that our chosen 
thresholds may not be optimal. The initial capital is $\$10,\!000$, and the rolling window size is $W = 126$ trading days. For the adaptive strategy, the capital usage parameters are: $100\%$ in the very fast regime, $90\%$ in the moderate regime, and $0\%$ in the very slow regime (no trading allowed). We calibrate the detection threshold for the extended stopping time under two $\kappa$ values: $\kappa_1 = 0.99$ and $\kappa_2 = 0.99$. The threshold is calibrated to achieve a target Average Run Length (ARL) of $\gamma = 126$ trading days, matching the rolling window length. Following Algorithm~\ref{algorithm: lambda choice known hedge ratio}, we perform Monte Carlo simulation with 200 replications using Air China AH data from July 2019 to December 2019.

We apply both the baseline strategy (Table~\ref{table: baseline trading strategy - Air China}) and the adaptive strategy (Table~\ref{table: change point strategy - Air China}) over the period from January 2020 to December 2025. Table~\ref{tab:strategy_comparison} summarizes the 
key performance metrics for both strategies.

Before discussing the results, we define the performance metrics used throughout this analysis. For each trading day $t$, let $E_t$ denote the total equity of the portfolio, defined as the sum of capital and any unrealized profit or loss from open positions. The daily return on day $t$ is then $r_t = (E_t - E_{t-1}) / E_{t-1}$. On days when the strategy holds no position, $E_t = E_{t-1}$ and thus $r_t = 0$, as we assume cash earns no interest. The annualized return is computed as $\bar{r} \times 252$, where $\bar{r}$ is the average of the daily returns $r_t$ over the whole trading period. The annualized volatility is $\sigma_r \times \sqrt{252}$, where $\sigma_r$ is the standard deviation of daily returns over the whole trading period. The Sharpe ratio is defined as the ratio of annualized return to annualized volatility, assuming a risk-free rate of zero. The maximum drawdown is computed as follows. For each day $t$, we define the running maximum up to time $t$ as $\text{Peak}_t = \max_{s \leq t} E_s$. The drawdown (DD) at time $t$ is then $\text{DD}_t = (E_t - \text{Peak}_t) / \text{Peak}_t \times 100\%$, which measures the percentage decline from the highest previously achieved equity level. The maximum drawdown ($\text{MaxDD}$) is the most negative value of $\text{DD}_t$ over the entire evaluation period: $\text{MaxDD} = \min_t \text{DD}_t$. This metric captures the largest peak-to-trough loss experienced by the strategy, providing a measure of downside risk. All of the metrics discussed above are quite common in practice and widely recognized in both academic literature and industry practice \citep{bacon2008practical, pardo2008evaluation}.

The adaptive strategy achieves an annualized return of 39.89\% with an annualized volatility of 44.38\%, resulting in a Sharpe ratio of 0.899. In contrast, the baseline strategy delivers an annualized return of 42.13\% with volatility of 51.33\%, yielding a Sharpe ratio of 0.821. This represents a 9.5\% improvement in the Sharpe ratio. Notably, the adaptive strategy exhibits a smaller maximum drawdown of -45.48\% compared to the baseline's -52.85\%, representing a 7.37 percentage point improvement in risk management through the regime-based capital allocation approach. Moreover, the adaptive strategy is active for only 708 trading days, compared to 959 days for the baseline. By avoiding trading during slow regime periods, the adaptive strategy demonstrates greater selectivity, deploying capital only when the mean-reversion properties of the spread are strong and favorable for trading.

\begin{table}[htbp]
\centering
\begin{tabular}{lcc}
\toprule
\textbf{Metric} & \textbf{Baseline Strategy} & \textbf{Adaptive Strategy} \\
\midrule
\textbf{Return Performance} & & \\
\quad Annualized Return (\%) & 42.13 & 39.89 \\
\addlinespace[0.2em]
\textbf{Risk Performance} & & \\
\quad Annualized Volatility (\%) & 51.33 & 44.38 \\
\quad Maximum Drawdown (\%) & -52.85 & -45.48 \\
\addlinespace[0.2em]
\textbf{Risk-Adjusted Performance} & & \\
\quad Sharpe Ratio & 0.821 & 0.899 \\
\addlinespace[0.2em]
\textbf{Activity} & & \\
\quad Active Trading Days & 959 & 708 \\
\bottomrule
\end{tabular}
\caption{Overall strategy performance comparison.}
\label{tab:strategy_comparison}
\end{table}

\subsection{Success of the change point informed strategy}

\begin{figure}[H]
\centering
\includegraphics[width=\textwidth]{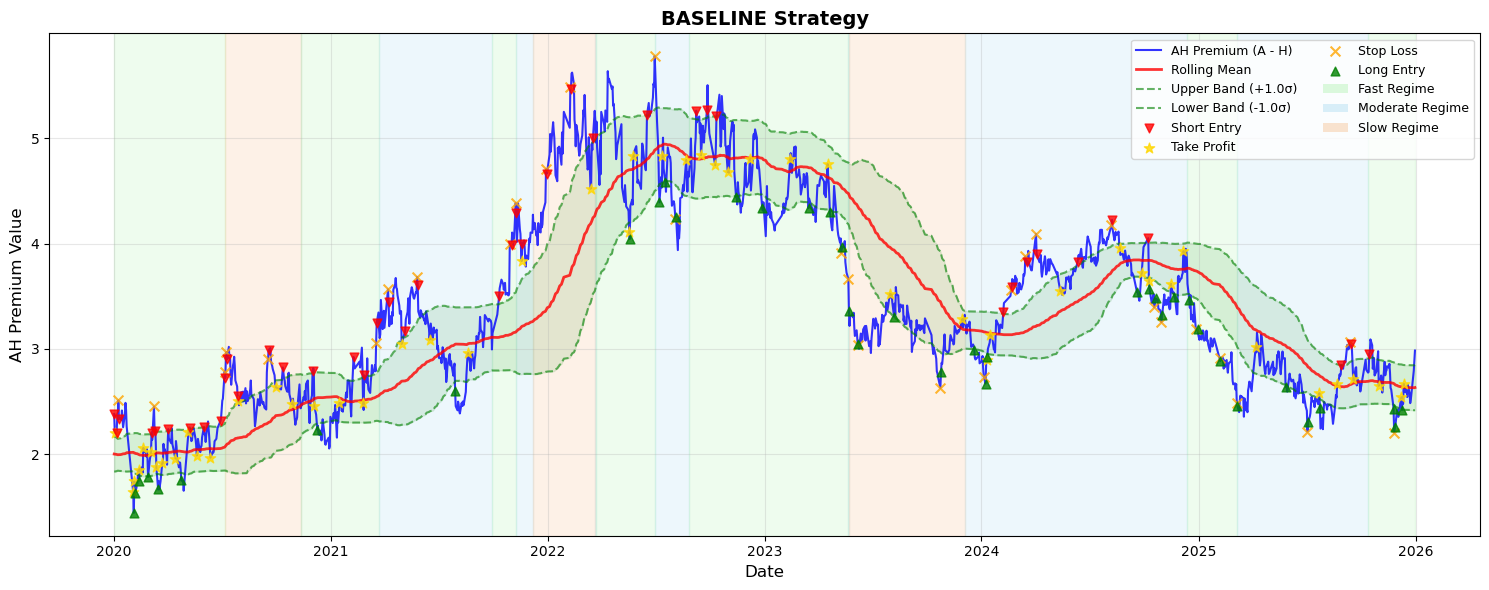}
\caption{Trading activities for the baseline strategy, with regime backgrounds. The shaded green band represents the trading bounds defined as $\tilde{\mu}_t \pm \tilde{\sigma}_t$, where $\tilde{\mu}_t$ is the rolling mean of the AH premium and $\tilde{\sigma}_t$ is its rolling standard deviation defined in section \ref{section:cp_trading}.}
\label{fig:baseline_bb}
\end{figure}

In this section we explain the success of the change point informed pairs trading strategy by analyzing the baseline strategy's behavior across different mean reversion regimes. Figure~\ref{fig:baseline_bb} presents the trading activity of the baseline strategy, overlaid with the three regime labels (fast in green, moderate in blue, and slow in orange) detected by our change point detection method.

The performance of the baseline strategy varies systematically with the mean-reversion speed of the signal basis. The Sharpe ratios for the fast, moderate, and slow regimes are 1.626, 0.494, and -0.416, respectively, while the average holding periods (defined as the mean number of trading days that positions remain open, measured from entry to exit) are 8.4, 12.2, and 22.0 days. These results confirm that pairs trading strategies perform best in fast mean-reversion environments, where positions can be opened and closed quickly. In contrast, slow mean-reversion regimes tie up capital and generate poor risk-adjusted returns. The monotonic increase in holding periods across regimes validates that our regime classification successfully captures the differential mean-reversion speeds that drive strategy performance.

\begin{figure}[htbp]
    \centering
    \includegraphics[width=\textwidth]{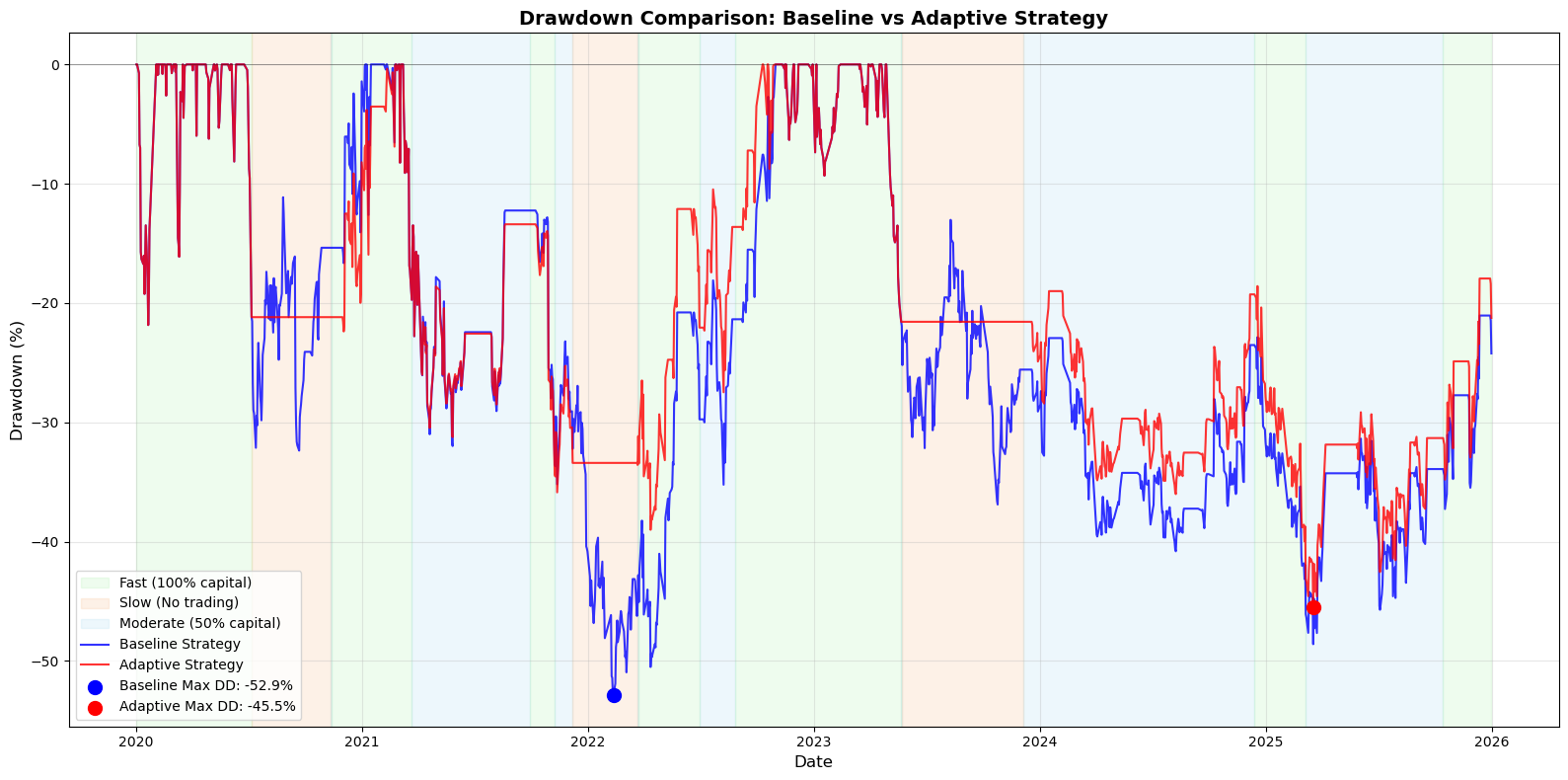}
    \caption{Drawdown comparison: baseline vs adaptive strategy.}
    \label{fig:drawdown_comparison}
\end{figure}

Figure~\ref{fig:drawdown_comparison} shows the drawdown dynamics $\text{DD}_t$ for both strategies, as defined in Section~\ref{section:cp_trading}. During fast and moderate regimes, both strategies exhibit similar drawdown recovery patterns. The critical difference emerges during slow regimes. The baseline strategy suffers prolonged and severe drawdowns during slow regimes, including a peak-to-trough decline exceeding -50\% in 2022-2023, as it continues trading in unfavorable conditions. In contrast, the adaptive strategy completely refrains from trading during slow regimes, effectively eliminating drawdown risk entirely during these periods. This explains why the adaptive strategy maintains a lower maximum drawdown of -45.48\% compared to the baseline's -52.85\%, despite similar drawdown behavior during tradable regimes. By avoiding losses during slow regimes while capturing gains during fast and moderate regimes, the adaptive strategy demonstrates that regime-based capital allocation successfully transforms regime-dependent weaknesses into a robust framework with superior risk-adjusted returns.

\section{Change point informed pairs trading with unknown hedge ratio} \label{section: real data example -- unknown hedge ratio}

\subsection{Setup: EWA -- EWC ETF exchange-traded funds}
\label{sec:ETF_setup}

We illustrate the practical value of the stopping times introduced in Section~\ref{section: unknown hedge ratio}, designed for settings in which the hedge ratio is unknown, by showing how they can be used to manage the risk of pairs trading strategies involving two assets with unknown hedge ratio. We work with the EWA--EWC ETF pair: EWA and EWC are the iShares MSCI Australia and Canada ETFs, a classic geographical pairs trade between commodity-exporting economies listed on NYSE Arca. We select EWA and EWC because they are a standard benchmark in empirical finance \citep{ernestchan13}. Both track economies built on natural resources, meaning their markets react similarly to global commodity cycles. This economic co-movement tends to support a stable long-term relationship, while short-term deviations can create potential opportunities for statistical arbitrage. We will consider trading strategies based on the empirical spread given by $\hat{Z}_t = \text{EWC}_t - \hat{\beta} \times \text{EWA}_t$, where $\hat{\beta}$ is the hedge ratio estimated via least squares using training data which will be made explicit in the sequel. 

Similar to the analysis in Section~\ref{section: real data example -- known hedge ratio}, we begin by introducing a baseline strategy which will be used to assess the performance of trading strategies informed by the stopping times introduced in Section~\ref{section: unknown hedge ratio}. Let $\hat{\mu}$ denote the mean of the empirical spread calculated over the same stretch of training data used to estimate the hedge ratio, representing the long-run equilibrium level of the spread. 
At each trading time $t$, let $\hat{\sigma}_t^2 = \frac{1}{W-1} 
\sum_{i=t-W}^{t-1} (\hat{Z}_i - \hat{\mu}_t)^2$ be a local estimator of the variance of the spread, where $\hat{\mu}_t = \frac{1}{W} \sum_{i=t-W}^{t-1} \hat{Z}_i$ is the rolling mean of the spread. In our empirical analysis we set $W = 126$, which corresponds to half a year of trading days. The baseline strategy enters a long position when $\hat{Z}_t < \hat{\mu} - k_1 \hat{\sigma}_t$, and a short position when $\hat{Z}_t > \hat{\mu} + k_1 \hat{\sigma}_t$. The strategy's exit decisions are based on realized PnL relative to entry volatility. Having entered into a position at time $\tau$, the strategy takes profit at the first $t$ for which $(\hat{Z}_t - \hat{Z}_\tau) > k_2 \hat{\sigma}_{\tau}$ and stop loss condition is triggered at 
the first $t$ for which the same quantity is smaller than $-k_3 
\hat{\sigma}_{\tau}$. In our analysis we set $k_1 = k_2 = k_3 = 1.0$. 

Careful calibration of the choice of entry and exit thresholds is beyond the scope of this paper, as our primary focus is on evaluating the effectiveness of the change point detection mechanism when applied to a baseline strategy. In practice, thresholds are typically selected using a combination of convention and empirical testing, though there is no universally 
optimal threshold across different assets and market conditions; 
optimal values tend to be data-dependent and vary across trading pairs and market environments \citep{ernestchan13,
conway2002daytrading, do2010does, garcia2025fattails}. Nevertheless, we adopt typical thresholds as a benchmark to evaluate the change point signal in a controlled and comparable setting, though we acknowledge these may not be optimal. The baseline strategy is summarized in Table~\ref{table: baseline trading strategy - EWA/EWC}, following standard pairs trading practice. It is worth noting that our conclusions are not limited to this specific set of trading rules; alternative standard approaches, such as static variance thresholds, would yield the same finding that the change point detection mechanism 
adds value across different trading frameworks.

\begin{table}[h]
\centering
\begin{tabular}{>{\bfseries}l p{3.5cm} p{3.7cm} p{4cm}}
\toprule
\multicolumn{1}{c}{\textbf{Rule}} & \textbf{Condition} & \textbf{Interpretation} & \textbf{Action} \\
\midrule
Long entry & $\hat{Z}_{\tau} < \hat{\mu} - k_1 \cdot \hat{\sigma}_{\tau}$ & Spread is unusually low; expected to revert upward. & Buy the spread: long EWC, short EWA. \\
\midrule
Short entry & $\hat{Z}_{\tau} > \hat{\mu} + k_1 \cdot \hat{\sigma}_{\tau}$ & Spread is unusually high; expected to revert downward. & Sell the spread: short EWC, long EWA. \\
\midrule
Take profit & $s \cdot (\hat{Z}_t - \hat{Z}_{\tau}) > k_2 \hat{\sigma}_{\tau}$ & Position has generated sufficient profit relative to entry volatility. & Exit position to realize profit. \\
\midrule
Stop loss & $s \cdot (\hat{Z}_t - \hat{Z}_{\tau}) < -k_3 \hat{\sigma}_{\tau}$ & Position has incurred losses exceeding acceptable risk threshold. & Exit position to limit loss. \\
\bottomrule
\end{tabular}
\caption{Baseline pairs trading strategy trading rules for the EWA--EWC pair: $s = +1$ for long, $s = -1$ for short; $\hat{Z}_{\tau}$ is the spread at entry.}
\label{table: baseline trading strategy - EWA/EWC}
\end{table}

We now introduce two risk managed strategies, designed for Scenarios~\ref{scenario: deterioration} and \ref{scenario: emergence} respectively, which incorporate information from the stopping timed introduced in Section~\ref{section: unknown hedge ratio}. Beginning with Scenario~\ref{scenario: deterioration}, when the spread exhibits fast mean reversion a trader may directly trade using the baseline strategy outlined in Table~\ref{table: baseline trading strategy - EWA/EWC}. Conversely, when the spread exhibits slow mean reversion a may whish to halt all trading and wait for more favorable market conditions. However, there may also be an intermediate where a trader is willing to risk a portion of the available capital. We therefore run the stopping time $\hat{N}_D$, defined in \eqref{equation: stopping times with unknown hedge ratio}, with constants $\kappa_1, \kappa_2$ satisfying $0 < \kappa_1 < \kappa_2 < 1$. On time scales where neither stopping time declares a change we trade using the baseline strategy, once the stopping time with $\kappa_1$ declares a change we execute trades using $x \%$ of available capital, and once the stopping time with $\kappa_2$ declares a change we halt all trading. Turning to Scenario~\ref{scenario: emergence}, we propose to simply reverse the order of the strategy defined for Scenario~\ref{scenario: deterioration}. That is, we run the stopping time $\hat{N}_E$ with thresholds $\kappa_1, \kappa_2$ as before. While neither stopping time declares a change no trades are executed, once the stopping time with $\kappa_2$ declares a change we execute trades with $x \%$ of available capital, and once the final stopping time declares a change we trade using all available capital. 

Finally, we discuss position sizing for both the baseline and adaptive strategies. Upon entry at time $\tau$, the position size is chosen as $Q_{\tau} = K_{\tau} / P_{\tau}^{\text{long}}$, where $K_{\tau}$ is available capital and $P_{\tau}^{\text{long}}$ is the price of the asset being bought at entry time $\tau$. The short leg scales by the estimated hedge ratio $\hat{\beta}$: for long spreads (betting $\hat{Z}_t$ rises), the strategy buys $Q_{\tau}$ shares of EWC and short $\hat{\beta} \times Q_{\tau}$ shares of EWA; for short spreads, the strategy buys $Q_{\tau}$ shares of EWA and short $(1/\hat{\beta}) \times Q_{\tau}$ shares of EWC. This asset-based approach ties position size directly to share prices, ensuring stable and feasible quantities in practice. For simplicity, we assume a single-position strategy. That is, a new position is only opened after the current one is closed.

\subsection{Backtesting under Scenario \ref{scenario: deterioration}}

We evaluate the risk managed strategy of Scenario~\ref{scenario: deterioration} via a backtest on the EWA-EWC pair from January 2019 to June 2020. The trading spread is constructed with a static hedge 
ratio of 1.283 estimated from July--December 2018. During this training window, the spread displays strong mean reversion ($\phi_t = 0.898$, Augmented Dickey-Fuller test p-value = 0.039\footnote{The ADF test is conducted with no intercept, no trend, and a lag order of 1.}), 
establishing a clear baseline against which to assess the strategy's response to a subsequent decline in mean-reversion strength.The detection threshold is calibrated using Algorithm~\ref{alg:threshold_unknown} on the training data to achieve a target Average Run Length (ARL) of 126 trading days.

\begin{figure}[htbp]
    \centering
    \includegraphics[width=1.0\textwidth]{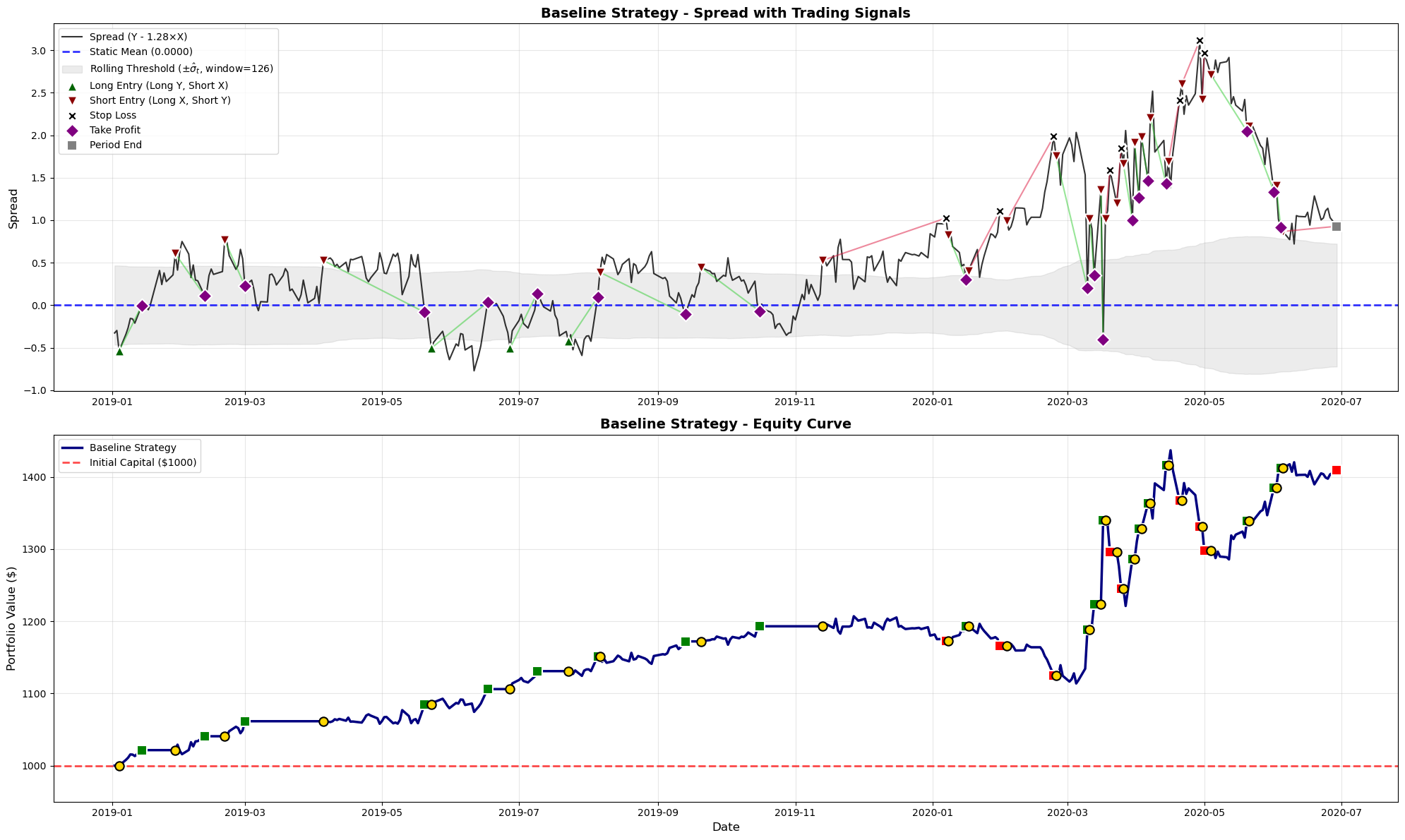}
    \caption{Backtesting of EWA-EWC pair (January 2019 - June 2020) -- baseline strategy.}
    \label{fig:BT_deterioration_original}
\end{figure}

Figure~\ref{fig:BT_deterioration_original} illustrates the performance of the baseline strategy. The top panel visualizes the trading execution, displaying entry points and subsequent exits (distinguished as stop-loss or profit-taking), with the profit and loss for each individual trade annotated at exit (green and red for profit and loss respectively). The horizontal blue dashed line represents the static mean $\hat{\mu}$ estimated from the training period (July--December 2018), which serves as the long-run equilibrium level of the spread. The shaded grey region indicates the time-varying entry boundaries $\hat{\mu} \pm \hat{\sigma}_t$, where $\hat{\sigma}_t$ is the rolling standard deviation of the spread computed over a 126-day window defined in section \ref{sec:ETF_setup}. The bottom panel charts the equity curve of the strategy, with an initial investment of \$1,000. 

\begin{figure}[htbp]
    \centering
    \includegraphics[width=1.0\textwidth]{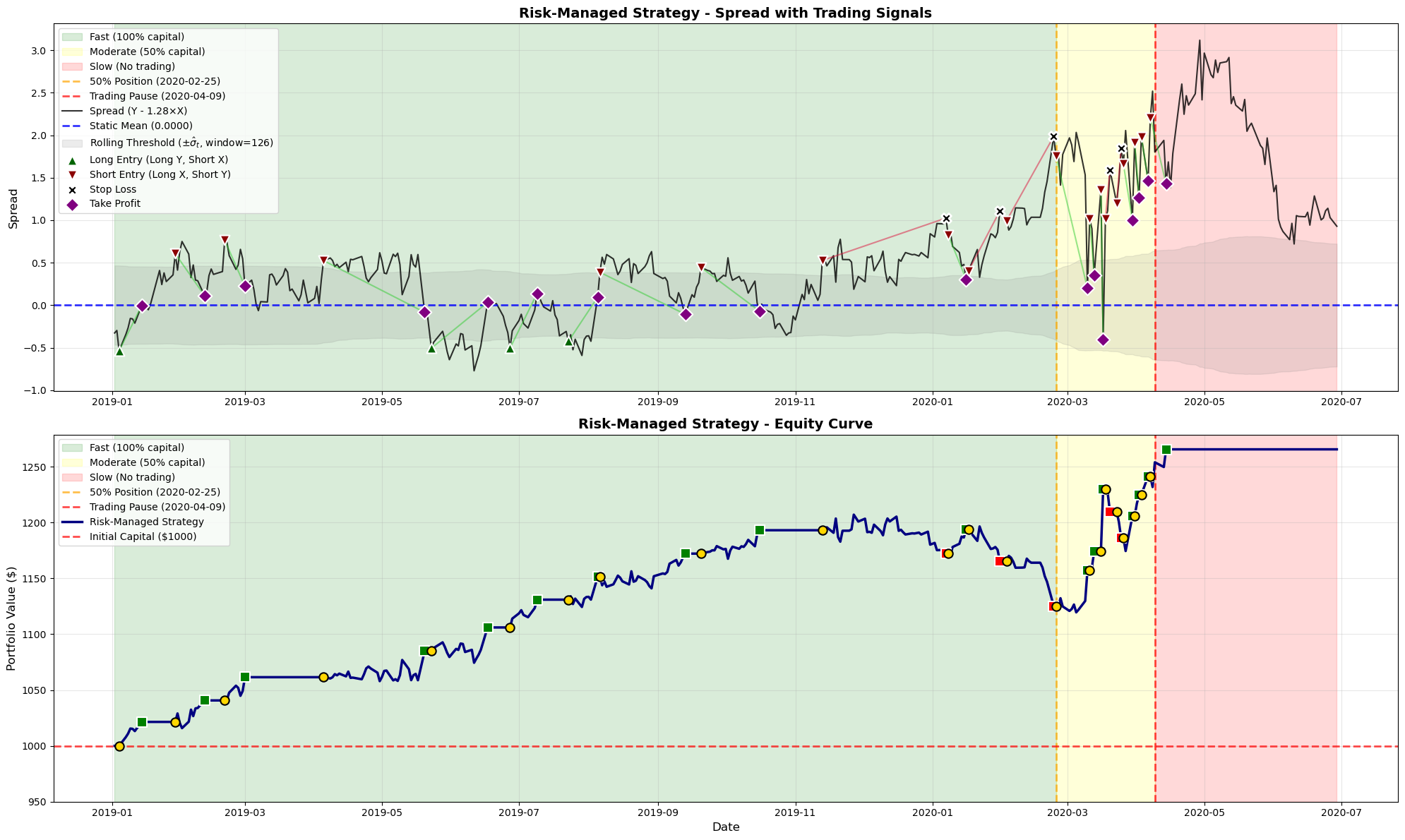}
    \caption{Backtesting of EWA-EWC pair (January 2019 - June 2020) -- risk-managed strategy.}
    \label{fig:BT_deterioration_signal}
\end{figure}

Figure~\ref{fig:BT_deterioration_signal} presents the risk-managed strategy's equity curve and spread evolution, with the two detection signals (February 25 and April 9, 2020) overlaid as vertical dotted lines. The first signal, on February 25, 2020 (detected using the less stringent $\kappa = 0.95$ threshold), triggered a halving of the position size, while the second, on April 9, 2020 (detected using the more stringent $\kappa = 0.99$ threshold), triggered a complete trading pause. These dates correspond to significant market dislocations during the early COVID-19 period. The February 25 signal captures the initial market shock; the Dow Jones, for instance, suffered its worst decline in over two years on February 24, 2020 \citep{reuters2020plunge}, alongside similar losses 
across global markets. The April 9 signal reflects the prolonged instability following the March 2020 crash, when the S\&P 500 triggered its first circuit breaker since 1997 \citep{skynews2020crash}; similar losses were seen across 
global markets. As seen in the top panel, these detections occur at times when the spread exhibits persistent deviations from its equilibrium, confirming that the change point detection framework successfully identifies structurally different regimes in real time.

Table~\ref{tab:performance} compares the performance of the two strategies, using the metrics previously introduced in Section~\ref{section:cp_trading}. While the baseline achieves a higher annualized return (24.10\% vs. 16.17\%), this comes at the cost of substantially higher risk. As the spread's mean-reverting characteristic deteriorates, subsequent profits become increasingly random rather than arising from the strategy's core mechanism. Hence, return alone is a poor indicator of long-term viability. The value of our change point detection signal lies in its systematic defense against such randomness, thereby improving risk control. This is reflected in a reduction in annualized volatility from 15.04\% to 8.79\%, and a maximum drawdown improvement from -10.52\% to -7.25\%. By prioritizing risk-adjusted performance, the risk-managed strategy achieves a superior Sharpe Ratio of 1.839 compared to 1.602 for the baseline -- a 14.8\% improvement.

\begin{table}[h!]
\centering
\begin{tabular}{l
                S[table-format=4.2]
                S[table-format=4.2]}
\toprule
\textbf{Performance Metric} & \textbf{Baseline} & \textbf{Risk-Managed} \\
\midrule
\textbf{Return Performance} & & \\
\quad Annualized Return (\%) & 24.10 & 16.17 \\
\addlinespace[0.2em]
\textbf{Risk Performance} & & \\
\quad Annualized Volatility (\%) & 15.04 & 8.79 \\
\quad Max Drawdown (\%) & -10.52 & -7.25 \\
\addlinespace[0.2em]
\textbf{Risk-Adjusted Performance} & & \\
\quad Sharpe Ratio & 1.602 & 1.839 \\
\bottomrule
\end{tabular}
\caption{Performance comparison in a period of spread deterioration: baseline vs. risk-managed strategy.}
\label{tab:performance}
\end{table}

\subsection{Backtesting under Scenario \ref{scenario: emergence}}

We assess the performance of the risk managed strategy designed for Scenario~\ref{scenario: emergence} via a backtest on the EWA-EWC pair covering July 1, 2022 to June 30, 2024. The trading spread is constructed using a static hedge ratio of 1.543 estimated from the 
training period of July--December 2022. During this training window, the Augmented Dickey-Fuller (ADF) test provides no significant evidence of mean reversion of the spread (p-value = 0.154), meaning we fail to reject the null hypothesis of a unit root. Importantly, failing to reject the null does not imply that mean reversion is absent; it may simply be too slow to detect with confidence given the available sample. This weak baseline allows 
us to evaluate whether the change point detection mechanism can identify a subsequent strengthening in the mean-reverting behavior, transforming a slow-to-revert spread into a tradable opportunity in practice. The detection threshold is calibrated to achieve a 
target Average Run Length (ARL) of 126 trading days following Algorithm~\ref{alg:threshold_unknown}.

The risk managed trading strategy flags two change point locations: the first on June~12,~2023 (triggered at $\kappa = 0.99$), and the second on July~12,~2023 (triggered at $\kappa = 0.95$). These detection dates are particularly meaningful as they follow the World Health Organization's announcement of the end of the COVID-19 pandemic emergency on May~5,~2023, signaling a return to more stable market conditions \citep{who2023emergencyend}. The first detection in June 2023 captures the initial re-establishment of the spread relationship, while the second detection in July 2023 confirms its strengthening mean-reverting behavior. Consequently, the trading strategy evolves through three distinct phases: no trading activity prior to June~12,~2023; $50\%$ capital allocation between June~12 and July~12,~2023; and full capital deployment after July~12,~2023.

\begin{figure}[htbp]
    \centering
    \includegraphics[width=1.0\textwidth]{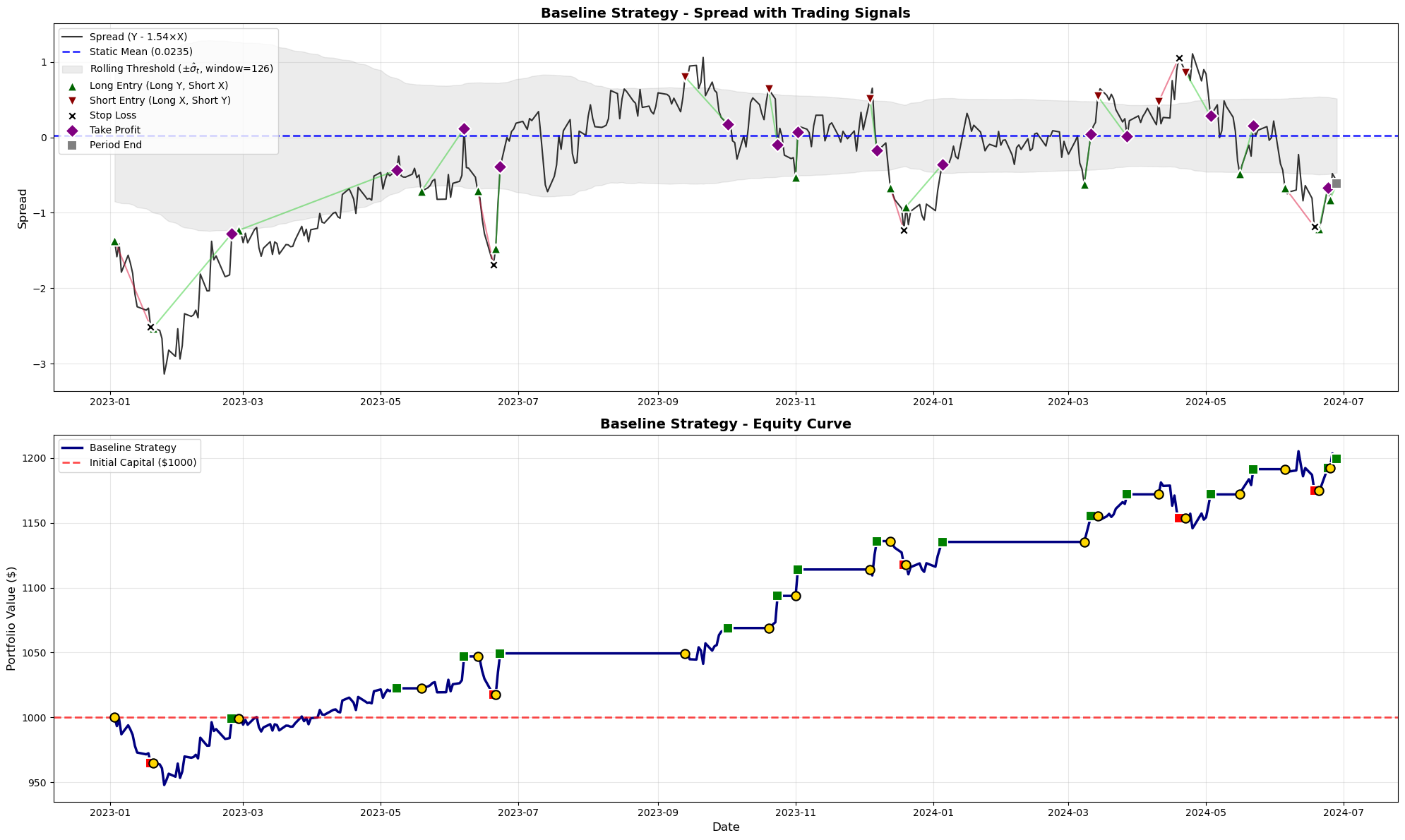}
    \caption{Backtesting of EWA-EWC pair (January 2023 - June 2024) -- baseline strategy.}
    \label{fig:BT_emergence_original}
\end{figure}

\begin{figure}[htbp]
    \centering
    \includegraphics[width=1.0\textwidth]{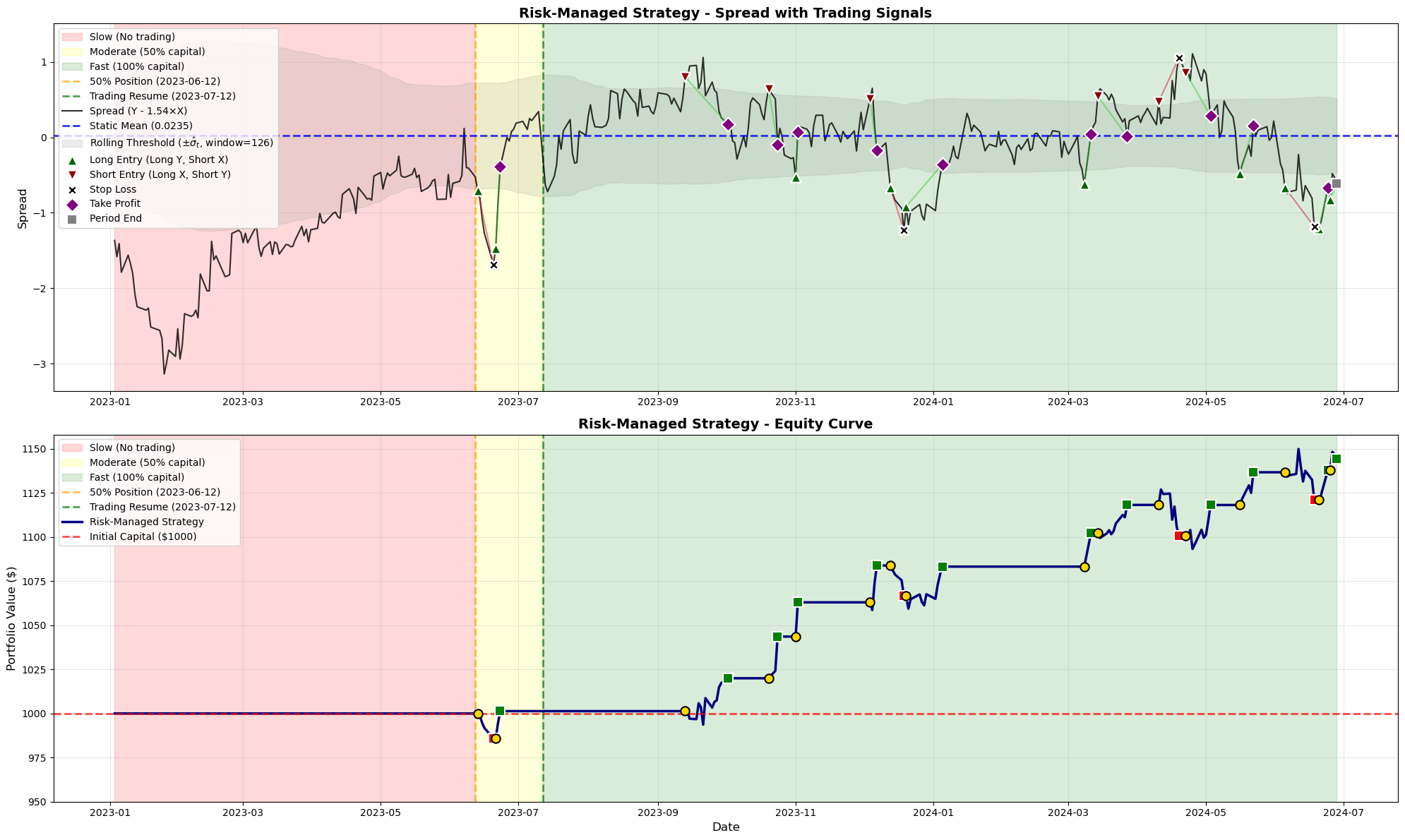}
    \caption{Backtesting of EWA-EWC pair (January 2023 - June 2024) -- risk-managed strategy.}
    \label{fig:BT_emergence_signal}
\end{figure}

Figure~\ref{fig:BT_emergence_original} illustrates the performance of the baseline strategy, including the equity curve and the evolution of the estimated spread overlaid with trading decisions. Figure~\ref{fig:BT_emergence_signal} shows the same quantities for the risk-managed strategy. In the baseline case, the equity curve remains negative and exhibits high volatility during the initial trading period, as the spread exhibits weak mean-reverting behavior and the strategy generates losses. By contrast, the risk-managed strategy only initiates trading when the change point signal detects a shift from weak to stronger mean-reversion, thereby avoiding the initial adverse period and delivering a more stable performance profile. Furthermore, Table~\ref{tab:performance_emergence} summarizes the performance of the two strategies. The risk-managed strategy achieves a lower annualized return (9.21\% vs. 12.51\%) but delivers improved risk metrics: lower volatility (5.22\% vs. 7.37\%), a reduced maximum drawdown (-2.99\% vs. -5.20\%), and a higher Sharpe ratio (1.764 vs. 1.698). This demonstrates that the risk-managed strategy effectively prioritizes risk-adjusted performance over absolute returns, providing a more favorable risk-return trade-off.

\begin{table}[h!]
\centering
\begin{tabular}{l
                S[table-format=4.2]
                S[table-format=4.2]}
\toprule
\textbf{Performance Metric} & \textbf{Baseline} & \textbf{Risk-Managed} \\
\midrule
\textbf{Return Performance} & & \\
\quad Annualized Return (\%) & 12.51 & 9.21 \\
\addlinespace[0.2em]
\textbf{Risk Performance} & & \\
\quad Annualized Volatility (\%) & 7.37 & 5.22 \\
\quad Max Drawdown (\%) & -5.20 & -2.99 \\
\addlinespace[0.2em]
\textbf{Risk-Adjusted Performance} & & \\
\quad Sharpe Ratio & 1.698 & 1.764 \\
\bottomrule
\end{tabular}
\caption{Performance comparison in a period of spread emergence: baseline vs. risk-managed strategy.}
\label{tab:performance_emergence}
\end{table}

\section{Concluding remarks}

This paper demonstrates that online change point detection improves pairs trading by enabling adaptive responses to changes in the spread's mean-reversion speed. We developed a sequential monitoring procedure which detects the earliest transition between strong and weak mean reversion, accommodating both known and unknown hedge ratios. Empirical validation, in which we integrated the signal from our online change point detection method, using the Air China AH premium and EWA-EWC ETF pair confirms the practical value of our methodology. In both cases, detected regimes corresponded to meaningful economic events, and the regime-aware strategy consistently outperformed a baseline that ignored regime changes, delivering higher Sharpe ratios and lower drawdowns.

In this work we considered a simple model for the pairs trading problem, consisting of univariate assets driven by homoscedastic noise. Nevertheless, extensions to more general models can be straightforwardly accommodated by the quasi-likelihood framework set out in Section~\ref{section: change detection procedure}. For instance, one may consider extending the methodology to the multi-asset settings, where cointegration relationships among more than two assets are modeled directly \citep{cuturi13}, rather than relying on pairwise combinations. Additionally, one may consider more flexible volatility specifications, such as prices driven by GARCH noise \citep{engle1982autoregressive}. Investigating the real world performance of these extensions, and formally proving their consistency and optimality, are interesting questions which we leave to future work. 

\bigskip

\noindent
{\bf \large Acknowledgements}. Baojun Dou's research was partially supported by RGC of Hong Kong (ECS Grant No. 21508524; GRF Grant No. 11507526) and Qiwei Yao's research was partially supported by U.K. EPSRC grants (EP/V007556/1 and EP/X002195/1).
\begin{singlespace}
\bibliographystyle{apalike}
\bibliography{reference}
\end{singlespace}

\appendix

\newpage

\begin{center}

{\Large\bf SUPPLEMENTARY MATERIALS}

\end{center}

\setcounter{equation}{0}

\startcontents[sections]
\printcontents[sections]{l}{1}{\setcounter{tocdepth}{2}}

\section{Further details on change point informed pairs trading with unknown hedge
ratio}

In this Section we provide additional details on the backtesting carried out on Air China stocks in Section~\ref{section: real data example -- known hedge ratio}. In particular \ref{section: time varying risk} provides an illustrative example on the risk in the time varying equilibrium discussed in Section~\ref{section: AH setup}, \ref{section: extra equity curves} provides additional details on the equity curves of the baseline and risk managed trading strategies, and \ref{section: intuition for change points} provides economic intuition for the change points detected by our stopping times. 

\subsection{The risk of time-varying equilibrium} \label{section: time varying risk}

The baseline strategy discussed in Section~\ref{section: real data example -- known hedge ratio} has a subtle but important risk: the equilibrium $\tilde \mu_t$ is time-varying. When the signal basis $\tilde Z_t$ defined in section ~\ref{section: real data example -- known hedge ratio} is fast mean-reverting (i.e., quickly returns to zero), $\text{AH}_t$ moves rapidly toward $\tilde \mu_t$, which limits the adverse impact of a drifting equilibrium. Conversely, when $\tilde Z_t$ is slow mean-reverting, $\text{AH}_t$ adjusts only gradually toward the equilibrium $\tilde \mu_t$. This gradual adjustment exposes the position to greater risk of no gain or even loss, as the drifting equilibrium moves against the position faster than $\text{AH}_t$ can follow.

Consider two scenarios with identical starting conditions but different mean reversion speeds — specifically, how quickly $\text{AH}_t$ adjusts to the moving equilibrium $\tilde \mu_t$ (equivalently, how quickly $\tilde Z_t$ reverts to zero). At time $\tau$, suppose $\text{AH}_\tau = 5.0$ and $\tilde \mu_\tau = 3.0$, so $\tilde Z_\tau = 2.0$. The strategy enters a short position, betting that $\text{AH}_t$ will fall toward $\tilde \mu_t$. The equilibrium $\tilde \mu_t$ drifts upward against the position at a constant rate of $+1.5$ per period.
\begin{itemize}
\item{Fast regime scenario:} In the fast regime, $\text{AH}_t$ reverts quickly to the moving equilibrium. Over one period, $\tilde \mu_t$ rises from $3.0$ to $4.5$ and $\text{AH}_t$ falls from $5.0$ to $4.5$, hence $\tilde Z_t$ reaches $0$. The short position profits by $0.5$, likely to exceed the take-profit threshold. The trade closes after one period with a positive gain.

\item{Slow regime scenario:} In the slow regime, $\text{AH}_t$ reverts slowly to the moving equilibrium. Suppose $\text{AH}_t$ moves only $5\%$ of the gap toward the current $\tilde \mu_t$ each period (if $\text{AH}_t$ is above $\tilde \mu_t$, it falls; if $\text{AH}_t$ is below $\tilde \mu_t$, it rises), while $\tilde \mu_t$ continues to drift at $+1.5$ per period (the same speed as in the fast regime):

\begin{center}
\begin{tabular}{lccccc}
\hline
\textbf{Period} & $\tilde \mu_t$ & $\text{AH}_t$ & $\text{Cumulative PnL}$ & $\tilde Z_t$ \\
\hline
0 & 3.0 & 5.00 & — & 2.00 \\
1 & 4.5 & 4.90 & $+0.10$ & 0.40 \\
2 & 6.0 & 4.88 & $+0.12$ & -1.12 \\
3 & 7.5 & 4.94 & $+0.06$ & -2.56 \\
4 & 9.0 & 5.06 & $-0.06$ & -3.94 \\
\hline
\end{tabular}
\end{center}

The cumulative PnL becomes negative ($-0.06$) by period 4. Why does this happen? Although the drift speed of $\tilde \mu_t$ ($+1.5$ per period) is the same in both regimes, the slow reversion of $\text{AH}_t$ to the moving equilibrium keeps the position open for multiple periods. Over time, $\tilde \mu_t$ accumulates a larger total drift ($+6.0$ after 4 periods) while $\text{AH}_t$ adjusts slowly. By period 4, $\text{AH}_t$ has actually risen above its original level, turning the short position into a loss. In contrast, the fast regime closes the trade after just one period, limiting the total $\tilde \mu_t$ drift to only $+1.5$ and securing a profit of $0.5$.

\end{itemize}

This example highlights the core insight: with the same per-period drift $\tilde{\mu}_t$, fast reversion of $\text{AH}_t$ to equilibrium enables rapid position closure, limiting cumulative drift exposure. Slow reversion, however, prolongs the holding period, allowing $\tilde{\mu}_t$ to drift further and potentially turn profits into losses. Since $\tilde{Z}_t = \text{AH}_t - \tilde{\mu}_t$, the mean-reversion speed of $\tilde{Z}_t$ to zero captures how quickly $\text{AH}_t$ catches up to the moving equilibrium $\tilde{\mu}_t$. This motivates the use of online change point detection to identify regimes of fast or slow mean reversion in $\tilde{Z}_t$, enabling more informed trading decisions.

\subsection{Equity curves} \label{section: extra equity curves}

\begin{figure}[htbp]
\centering
\includegraphics[width=\textwidth]{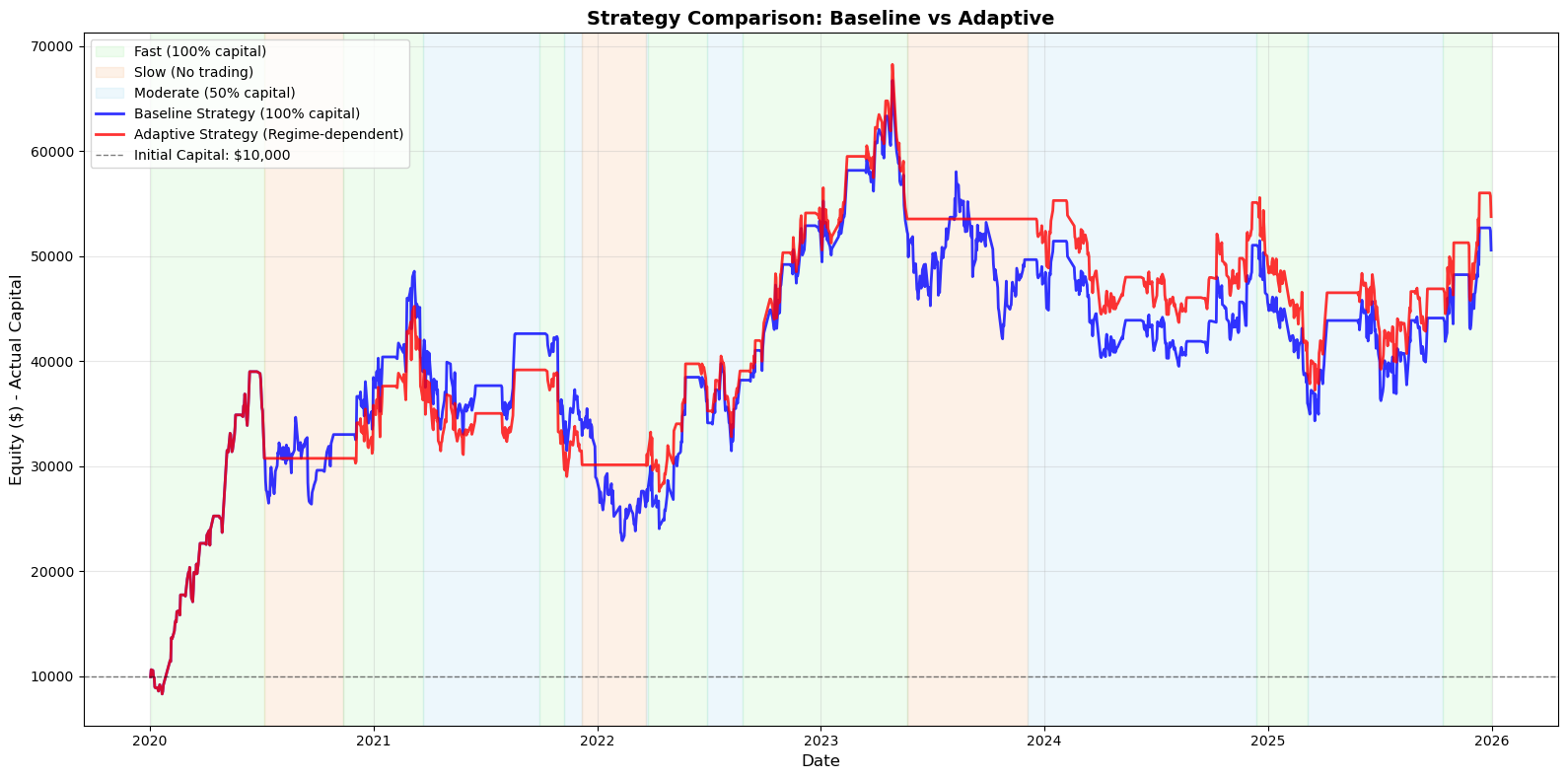}
\caption{Equity curves comparison: baseline vs adaptive strategy with regime backgrounds.}
\label{fig:equity_comparison}
\end{figure}

Figure \ref{fig:equity_comparison} illustrates the equity curves of both the baseline and adaptive strategies throughout the backtesting period in Section~\ref{section: real data example -- known hedge ratio}. The background shading indicates the prevailing market regimes: fast (green), moderate (blue), and slow (orange). During slow regimes, the adaptive strategy completely refrains from trading, thereby avoiding the uncertainty that frequently leads to losses in the baseline strategy.

\subsection{Intuition for detected change points} \label{section: intuition for change points}

\label{appendix:signal}
\begin{figure}[h]
\centering
\includegraphics[width=0.95\textwidth]{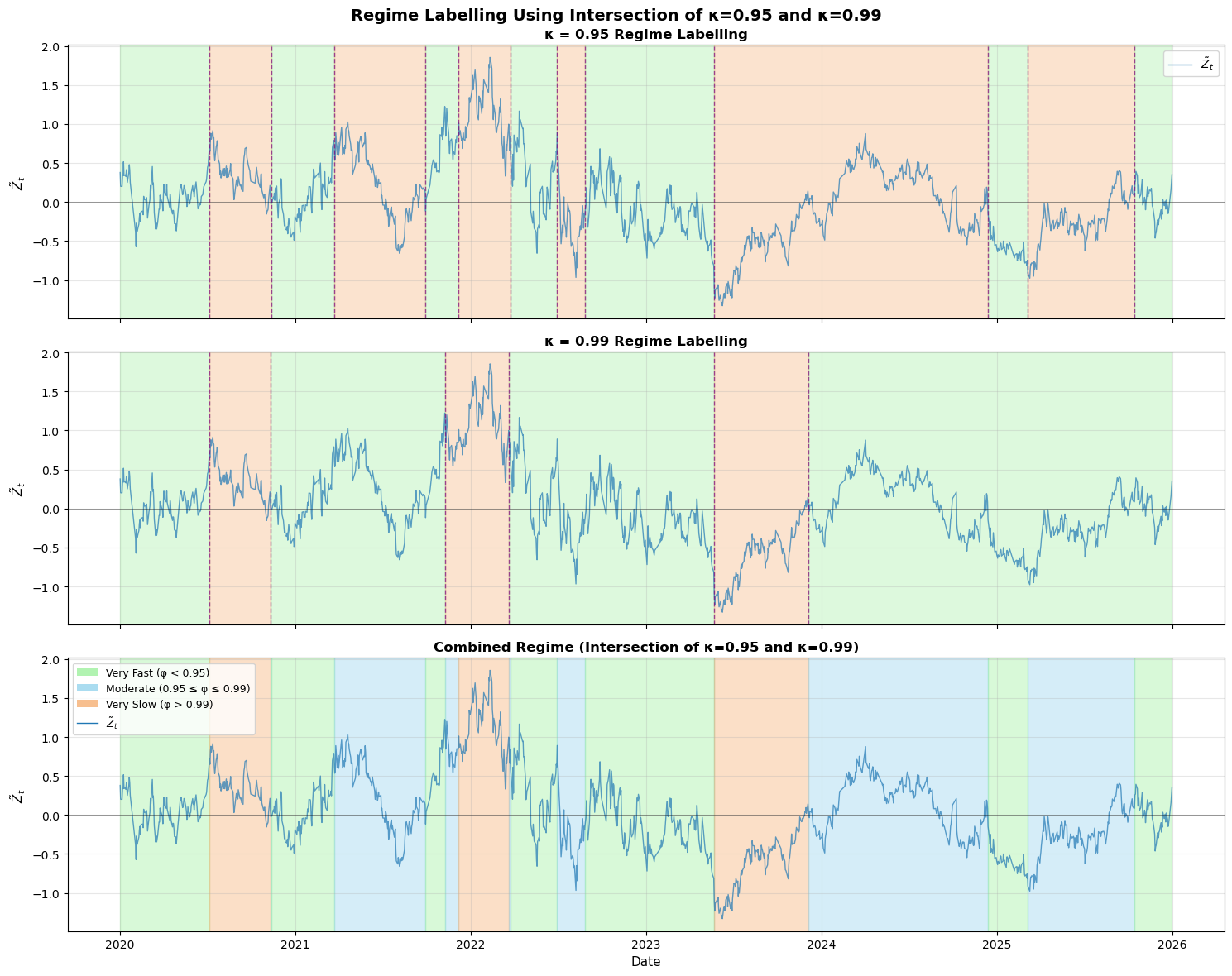}
\caption{Regime detection results from January 1, 2020 to December 31, 2025.}
\label{fig:regime}
\end{figure}

Figure \ref{fig:regime} presents the online regime detection results, which are available for trading decisions on a day-by-day basis. The top panel shows the labeling using \(\kappa = 0.95\), where green shaded regions indicate regime with \(\phi \leq 0.95\) and orange regions indicate regime with \(\phi > 0.95\). The middle panel shows the labeling using \(\kappa = 0.99\), with green regions defined as \(\phi \leq 0.99\) and orange regions as \(\phi > 0.99\). The bottom panel displays the final combined regime labeling: green for fast regime (\(\phi \leq 0.95\)), sky blue for moderate regime (\(0.95 < \phi \leq 0.99\)), and orange for slow regime (\(\phi > 0.99\)). The $\tilde Z_t$ series is plotted in blue. Table \ref{tab:regime_properties} presents summary statistics of the signal basis $\tilde Z_t$ conditional on the three detected regimes over the testing period from January 2020 to December 2025, resulting in 39.6\% fast regime, 40.6\% moderate regime, and 19.8\% slow regime.

\begin{table}[htbp]
\centering
\begin{tabular}{lccccc}
\hline
\textbf{Regime} & \textbf{Days (\%)} & $\mathbf{Std}(\tilde Z_t)$ & \textbf{Crossing Rate (\%)} & $\mathbf{Autocorr}(1)$ & $\mathbf{Max }|\tilde Z_t|$ \\
\hline
Fast & 558 (39.6\%) & 0.362 & 12.54 & 0.896 & 1.166 \\
Moderate & 572 (40.6\%) & 0.432 & 5.07 & 0.955 & 1.225 \\
Slow & 279 (19.8\%) & 0.788 & 1.43 & 0.976 & 1.855 \\
\hline
\end{tabular}
\caption{Statistical properties of $\tilde Z_t$ by mean reversion regime.}
\label{tab:regime_properties}
\end{table}

The statistics reveal clear differences in mean reversion characteristics across regimes. The fast regime exhibits the lowest standard deviation ($0.362$) and the highest zero crossing rate ($12.54\%$), indicating frequent oscillations around the mean and strong mean reversion. The slow regime shows the largest standard deviation ($0.788$) and the lowest zero crossing rate ($1.43\%$), indicating that deviations persist for longer periods with weak mean reversion. The lag-1 autocorrelation\footnote{This value is computed as a weighted average of the autocorrelation functions from individual segments within the same regime, where the weights correspond to the length of each segment.} increases across regimes from $0.896$ to $0.976$, confirming that higher persistence is associated with slower mean reversion. The maximum absolute deviation also grows from $1.166$ in the fast regime to $1.855$ in the slow regime, suggesting that extreme deviations are more common when mean reversion is weak.

Despite the advantages offered by change point signals, the signals' performance is not without imperfections upon closer examination. First, an isolated fast regime segment (green) appearing between two moderate regimes (blue) from late 2024 to early 2025 resulted in a loss, suggesting potential noise in the detection during that period. Second, there was a noticeable delay in detecting the transition to the slow regime in mid-2023. During this lag, the adaptive strategy continued trading and incurred a significant loss before the signal eventually triggered and unwound the positions. These limitations highlight that while our method provides valuable guidance, it should be treated as a probabilistic signal rather than a perfect regime detector. Nevertheless, we emphasize the importance of our signal, as without it we would have no ability to implement any adaptive strategy whatsoever. The overall performance improvement across the full backtest demonstrates that the benefits of regime-based adaptation substantially outweigh occasional misclassifications and detection delays, as can be seen from Section~\ref{section: real data example -- known hedge ratio}.

\section{Additional simulation results} \label{add_sim_ret}

In this section we extend the simulation study presented in Section~\ref{section: ARL simulation}. We provide additional numerical illustrations showing our stopping times equipped with thresholds calibrated according to either of Algorithms~\ref{alg:threshold_unknown} or \ref{algorithm: lambda choice known hedge ratio}, according to the setting, attain the desired average run length in practice. We also present simulation studies under the alternatives specified in Scenarios~\ref{scenario: deterioration} and \ref{scenario: emergence}, and demonstrate that our stopping times 

\subsection{Simulation with known hedge ratio}

\subsubsection{Studies under the null}
We generate the spread process \(Z_t\) as an AR(1) process with both constant and time-varying coefficients, where the innovations are drawn from a standard normal distribution. To examine the performance under Scenario~\ref{scenario: deterioration}, we set \(\kappa = 0.5\) and conduct sequential tests under the following three scenarios:

\begin{enumerate}[{(1)}]
    \item[D1.] Constant AR(1) coefficient: \(\phi_t = 0.5\) for all \(t\).
    \item[D2.] Constant AR(1) coefficient: \(\phi_t = 0.3\) for all \(t\).
    \item[D3.] Random AR(1) coefficient: \(\phi_t \sim \text{Uniform}(0.1, 0.5)\) i.i.d.
\end{enumerate}

For Scenario~\ref{scenario: emergence} we consider the analogous settings:

\begin{enumerate}[{(1)}]
    \item[E1.] Constant AR(1) coefficient: \(\phi_t = 0.5\) for all \(t\).
    \item[E2.] Constant AR(1) coefficient: \(\phi_t = 0.7\) for all \(t\).
    \item[E3.] Random AR(1) coefficient: \(\phi_t \sim \text{Uniform}(0.5, 0.9)\) i.i.d.
\end{enumerate}

We apply the proposed stopping rules for Scenarios~\ref{scenario: deterioration} and~\ref{scenario: emergence} to data generated under these configurations. Table~\ref{tab:arl_combined_known} reports the empirical average run lengths (ARLs) for each target \(\gamma\). When the AR(1) coefficient equals \(\kappa\) (as in D1 and E1), the empirical ARLs closely match the target level \(\gamma\). When the coefficient differs from \(\kappa\) — that is, smaller in D2 and D3 or larger in E2 and E3 — the procedure produces larger ARLs as intended. This is consistent with our calibration objective, which ensures that the ARL never drops below \(\gamma\).

\subsubsection{Studies under the alternative}

We simulate the spread process \(Z_t\) as an AR(1) process with a constant coefficient before the change point. After the change point, the coefficients become time-varying, drawn independently from a uniform distribution at each time step. Performance is measured by the average detection delay across various experimental settings.

Table~\ref{tab:D_delay_known} presents the results for Scenario~\ref{scenario: deterioration}. With threshold \(\kappa = 0.5\) and pre-change coefficient fixed at \(0.5\), the post-change coefficient \(\phi_1\) is drawn from uniform distributions over progressively larger intervals, from \(U(0.5, 0.6)\) to \(U(0.9, 1.0)\), creating stronger deviations from \(\kappa\) and thus stronger detection signals. For a fixed target ARL \(\gamma\), the detection delay decreases as \(\phi_1\) increases, consistent with our theory that larger deviations lead to faster detection. Detection delays are also largely robust to the amount of historical data used for hedge ratio estimation, particularly when the signal is strong.

Table~\ref{tab:E_delay_known} shows the analogous results for Scenario~\ref{scenario: emergence}. Here, \(\phi_1\) is drawn from uniform distributions over progressively smaller intervals, from \(U(0.4, 0.5)\) down to \(U(0.0, 0.1)\), again producing larger deviations from \(\kappa\) and stronger detection signals. The findings mirror those of the deterioration case, confirming the same theoretical relationships among detection delay, signal strength, and target ARL.

\begin{table}[h!]
\centering
\tiny
\begin{tabular}{cccccccc}
\toprule
 & \multicolumn{7}{c}{Average Run Length} \\
\cmidrule(l){2-8}
\multirow{2}{*}{ARL ($\gamma$)} & 
\multirow{2}{*}{Historical Data ($\nu$)} & 
\multicolumn{3}{c}{Scenario \ref{scenario: deterioration}} & \multicolumn{3}{c}{Scenario \ref{scenario: emergence}} \\
\cmidrule(lr){3-5} \cmidrule(lr){6-8}
 & & \multicolumn{3}{c}{\{$\phi_0$, $\kappa$\}} & \multicolumn{3}{c}{($\phi_0$, $\kappa$)} \\
\cmidrule(lr){3-5} \cmidrule(lr){6-8}
 & & (0.5, 0.5) & ((0.1, 0.5), 0.5) & (0.3, 0.5) & (0.5, 0.5) & ((0.5, 0.9), 0.5) & (0.7, 0.5) \\
\midrule
\multirow{4}{*}{50}
 & 100 & 51.71 & 89.42 & 94.91 & 50.47 & 89.51 & 88.20 \\
 & 200 & 50.88 & 78.57 & 81.19 & 52.94 & 89.90 & 90.81 \\
 & 500 & 51.15 & 103.29 & 115.03 & 51.72 & 93.86 & 104.50 \\
 & 1000& 51.56 & 120.94 & 131.04 & 52.66 & 86.72 & 84.76 \\
\midrule
\multirow{4}{*}{100}
 & 100 & 102.39 & 308.17 & 338.33 & 104.35 & 213.46 & 266.67 \\
 & 200 & 103.38 & 313.49 & 332.89 & 108.28 & 202.30 & 190.34 \\
 & 500 & 103.46 & 250.47 & 272.41 & 101.92 & 243.49 & 278.22 \\
 & 1000& 100.35 & 275.08 & 294.97 & 101.06 & 190.92 & 220.60 \\
\midrule
\multirow{4}{*}{200}
 & 100 & 201.68 & 636.52 & 741.12 & 201.26 & 387.61 & 424.82 \\
 & 200 & 207.64 & 696.52 & 824.68 & 202.53 & 441.71 & 476.54 \\
 & 500 & 203.33 & 579.13 & 733.01 & 202.35 & 430.27 & 479.57 \\
 & 1000& 200.73 & 602.57 & 717.89 & 202.68 & 536.29 & 593.59 \\
\midrule
\multirow{4}{*}{500}
 & 100 & 512.83 & 1788.40 & 2067.19 & 507.04 & 1213.43 & 1355.50 \\
 & 200 & 512.83 & 2069.21 & 2330.19 & 504.22 & 1270.75 & 1538.48 \\
 & 500 & 505.85 & 2230.75 & 2368.16 & 519.24 & 1177.96 & 1352.06 \\
 & 1000& 500.46 & 1946.27 & 2390.72 & 515.09 & 1296.01 & 1467.03 \\
\bottomrule
\end{tabular}
\caption{Average run length results for Scenario \ref{scenario: deterioration} and \ref{scenario: emergence} with known hedge ratio.}
\label{tab:arl_combined_known}
\end{table}

\begin{table}[h!]
\centering
\tiny
\begin{tabular}{crrrrrr}
\toprule
\multirow{2}{*}{$\gamma$} & 
\multirow{2}{*}{Historical Data ($\nu$)} & 
\multicolumn{5}{c}{($\phi_0$, $\kappa$, $\phi_1$)} \\
\cmidrule(lr){3-7}
& & (0.5, 0.5, (0.5, 0.6)) & (0.5, 0.5, (0.6, 0.7)) & (0.5, 0.5, (0.7, 0.8)) & (0.5, 0.5, (0.8, 0.9)) & (0.5, 0.5, (0.9, 1.0)) \\
\midrule
\multirow{4}{*}{50}
 & 100     & 42.02 & 31.37 & 24.49 & 20.88 & 14.96 \\
 & 200     & 40.89 & 28.81 & 23.84 & 18.42 & 14.22 \\
 & 500     & 44.98 & 31.07 & 25.17 & 19.16 & 15.11 \\
 & 1000    & 50.29 & 35.17 & 27.04 & 19.92 & 15.75 \\
\midrule
\multirow{4}{*}{100}
 & 100     & 93.85 & 57.33 & 37.80 & 25.92 & 18.86 \\
 & 200     & 95.90 & 58.66 & 37.14 & 24.96 & 19.20 \\
 & 500     & 87.81 & 53.98 & 33.63 & 23.40 & 17.89 \\
 & 1000    & 93.88 & 53.43 & 36.56 & 23.96 & 17.88 \\
\midrule
\multirow{4}{*}{200}
 & 100     & 143.60 & 77.44 & 42.78 & 29.35 & 21.12 \\
 & 200     & 176.25 & 80.68 & 49.89 & 29.57 & 20.53 \\
 & 500     & 169.63 & 86.74 & 48.55 & 30.40 & 20.49 \\
 & 1000    & 165.31 & 82.53 & 46.96 & 30.16 & 20.13 \\
\midrule
\multirow{4}{*}{500}
 & 100     & 343.22 & 135.97 & 62.27 & 35.27 & 23.63 \\
 & 200     & 383.81 & 127.56 & 69.09 & 38.85 & 23.20 \\
 & 500     & 355.31 & 154.68 & 64.80 & 38.40 & 24.17 \\
 & 1000    & 347.54 & 137.11 & 65.54 & 38.95 & 23.85 \\
\bottomrule
\end{tabular}
\caption{Average detection delay results for Scenario \ref{scenario: deterioration} with known hedge ratio.}
\label{tab:D_delay_known}
\end{table}

\begin{table}[h!]
\centering
\tiny
\begin{tabular}{ccrrrrr}
\toprule
\multirow{2}{*}{$\gamma$} & 
\multirow{2}{*}{Historical Data ($\nu$)} & 
\multicolumn{5}{c}{($\phi_0$, $\kappa$, $\phi_1$)} \\
\cmidrule(lr){3-7}
& & (0.5, 0.5, (0.4, 0.5)) & (0.5, 0.5, (0.3, 0.4)) & (0.5, 0.5, (0.2, 0.3)) & (0.5, 0.5, (0.1, 0.2)) & (0.5, 0.5, (0.0, 0.1)) \\
\midrule
\multirow{4}{*}{50}
 & 100     & 51.70 & 42.12 & 30.91 & 28.19 & 22.75 \\
 & 200     & 55.05 & 44.16 & 35.84 & 28.81 & 25.25 \\
 & 500     & 58.09 & 46.45 & 36.63 & 31.11 & 25.27 \\
 & 1000    & 58.67 & 43.67 & 33.54 & 26.45 & 23.57 \\
\midrule
\multirow{4}{*}{100}
 & 100     & 128.88 & 82.63 & 62.30 & 45.20 & 35.39 \\
 & 200     & 107.04 & 70.05 & 55.97 & 42.03 & 32.49 \\
 & 500     & 119.92 & 85.84 & 64.47 & 50.11 & 38.15 \\
 & 1000    & 117.37 & 76.02 & 53.64 & 41.20 & 33.40 \\
\midrule
\multirow{4}{*}{200}
 & 100     & 198.59 & 123.84 & 83.30 & 60.32 & 42.89 \\
 & 200     & 214.29 & 129.77 & 85.24 & 61.29 & 48.14 \\
 & 500     & 219.78 & 131.72 & 86.56 & 62.82 & 47.14 \\
 & 1000    & 264.37 & 160.87 & 97.83 & 68.09 & 48.03 \\
\midrule
\multirow{4}{*}{500}
 & 100     & 540.06 & 292.62 & 154.16 & 89.28 & 63.25 \\
 & 200     & 592.71 & 270.96 & 166.83 & 97.37 & 64.35 \\
 & 500     & 506.88 & 249.78 & 157.31 & 95.27 & 66.64 \\
 & 1000    & 561.01 & 290.38 & 155.65 & 95.49 & 71.76 \\
\bottomrule
\end{tabular}
\caption{Average detection delay results for Scenario \ref{scenario: emergence} with known hedge ratio.}
\label{tab:E_delay_known}
\end{table}

\subsection{Simulation with unknown hedge ratio}

\subsubsection{Studies under the null}

We generate the spread process \(Z_t\) as an AR(1) process with both constant and time-varying coefficients, where the innovations are drawn from a standard normal distribution. The process \(X_t\) is simulated as a random walk with standard normal innovations, and the hedge ratio is fixed at \(1\). We conduct sequential tests under the setting the same as the known hedge ratio case. 

We apply the proposed stopping rules (\ref{equation: stopping times with unknown hedge ratio}) to data generated under these configurations.  Table~\ref{tab:arl_combined_unknown} reports the empirical ARLs for each target \(\gamma\). As expected, the ARLs closely match \(\gamma\) when \(\phi_t = \kappa\) (D1, E1), and exceed \(\gamma\) when \(\phi_t\) deviates from \(\kappa\) (D2, D3, E2, E3), consistent with our calibration objective.

\subsubsection{Studies under the alternative}

We simulate the spread process \(Z_t\) as an AR(1) process with a constant coefficient before the change point, while \(X_t\) and \(Y_t\) are generated as in the null case. After the change point, the AR(1) coefficients become time-varying, drawn independently from a uniform distribution at each time step. Performance is measured by the average detection delay.

Table~\ref{tab:D_delay_unknown} shows results for Scenario~\ref{scenario: deterioration} with \(\kappa = 0.5\) and pre-change coefficient \(0.5\). The post-change coefficient \(\phi_1\) is drawn from progressively larger uniform intervals, from \(U(0.5, 0.6)\) to \(U(0.9, 1.0)\), creating stronger deviations from \(\kappa\). As expected, detection delay decreases as \(\phi_1\) increases for a fixed target ARL \(\gamma\), and is largely robust to the amount of historical data used for hedge ratio estimation, especially under strong signals.

Table~\ref{tab:E_delay_unknown} presents analogous results for Scenario~\ref{scenario: emergence}, where \(\phi_1\) is drawn from progressively smaller intervals, from \(U(0.4, 0.5)\) down to \(U(0.0, 0.1)\), again yielding larger deviations from \(\kappa\). The findings mirror the deterioration case and confirm the same theoretical patterns.

\begin{table}[h!]
\centering
\tiny
\begin{tabular}{cccccccc}
\toprule
 & \multicolumn{7}{c}{Average Run Length} \\
\cmidrule(l){2-8}
\multirow{2}{*}{ARL ($\gamma$)} & 
\multirow{2}{*}{Historical Data ($\nu$)} & 
\multicolumn{3}{c}{Scenario \ref{scenario: deterioration}} & \multicolumn{3}{c}{Scenario \ref{scenario: emergence}} \\
\cmidrule(lr){3-5} \cmidrule(lr){6-8}
 & & \multicolumn{3}{c}{\{$\phi_0$, $\kappa$\}} & \multicolumn{3}{c}{($\phi_0$, $\kappa$)} \\
\cmidrule(lr){3-5} \cmidrule(lr){6-8}
 & & (0.5, 0.5) & ((0.1, 0.5), 0.5) & (0.3, 0.5) & (0.5, 0.5) & ((0.5, 0.9), 0.5) & (0.7, 0.5) \\
\midrule
\multirow{4}{*}{50}
 & 100 & 50.82 & 81.83 & 78.46 & 50.56 & 84.17 & 74.34 \\
 & 200 & 53.27 & 86.58 & 86.06 & 51.08 & 85.45 & 81.13 \\
 & 500 & 50.10 & 91.75 & 90.42 & 51.46 & 88.59 & 86.41 \\
 & 1000& 50.10 & 118.25 & 114.14 & 51.67 & 91.47 & 84.44 \\
\midrule
\multirow{4}{*}{100}
 & 100 & 103.14 & 236.73 & 218.80 & 103.90 & 218.39 & 209.53 \\
 & 200 & 109.93 & 238.47 & 214.22 & 103.14 & 155.25 & 145.89 \\
 & 500 & 100.42 & 299.98 & 308.92 & 104.62 & 240.70 & 217.84 \\
 & 1000& 100.30 & 219.80 & 207.88 & 103.31 & 249.02 & 236.48 \\
\midrule
\multirow{4}{*}{200}
 & 100 & 219.54 & 498.48 & 462.40 & 201.43 & 707.77 & 638.60 \\
 & 200 & 204.49 & 391.46 & 385.50 & 208.30 & 803.63 & 716.97 \\
 & 500 & 207.11 & 468.66 & 422.48 & 205.37 & 435.26 & 422.84 \\
 & 1000& 201.97 & 531.52 & 460.48 & 204.64 & 491.00 & 430.25 \\
\midrule
\multirow{4}{*}{500}
 & 100 & 504.68 & 1171.28 & 912.03 & 500.67 & 1288.72 & 1221.34 \\
 & 200 & 518.33 & 1385.08 & 1277.87 & 505.72 & 1516.36 & 1473.05 \\
 & 500 & 502.81 & 1695.05 & 1541.09 & 501.82 & 876.67 & 740.25 \\
 & 1000& 517.01 & 1579.92 & 1391.99 & 502.03 & 1101.85 & 952.55 \\
\bottomrule
\end{tabular}
\caption{Average run length results for Scenario \ref{scenario: deterioration} and \ref{scenario: emergence} with unknown hedge ratio.}
\label{tab:arl_combined_unknown}
\end{table}

\begin{table}[h!]
\centering
\tiny
\begin{tabular}{crrrrrr}
\toprule
\multirow{2}{*}{$\gamma$} & 
\multirow{2}{*}{Historical Data ($\nu$)} & 
\multicolumn{5}{c}{($\phi_0$, $\kappa$, $\phi_1$)} \\
\cmidrule(lr){3-7}
& & (0.5, 0.5, (0.5, 0.6)) & (0.5, 0.5, (0.6, 0.7)) & (0.5, 0.5, (0.7, 0.8)) & (0.5, 0.5, (0.8, 0.9)) & (0.5, 0.5, (0.9, 1.0)) \\
\midrule
\multirow{4}{*}{50}
 & 100     & 34.79 & 27.18 & 23.26 & 17.83 & 14.91 \\
 & 200     & 38.83 & 28.85 & 23.46 & 19.00 & 15.14 \\
 & 500     & 39.65 & 29.60 & 24.37 & 19.55 & 15.17 \\
 & 1000    & 43.58 & 34.76 & 24.46 & 19.73 & 15.36 \\
\midrule
\multirow{4}{*}{100}
 & 100     & 98.22 & 56.00 & 40.94 & 28.57 & 18.45 \\
 & 200     & 77.53 & 52.34 & 33.53 & 24.41 & 17.57 \\
 & 500     & 92.88 & 56.16 & 37.57 & 26.50 & 18.49 \\
 & 1000    & 79.68 & 46.80 & 31.20 & 22.91 & 17.09 \\
\midrule
\multirow{4}{*}{200}
 & 100     & 147.68 & 73.63 & 46.94 & 29.50 & 20.36 \\
 & 200     & 109.82 & 67.11 & 41.90 & 28.22 & 19.37 \\
 & 500     & 118.31 & 69.73 & 42.26 & 29.02 & 19.93 \\
 & 1000    & 131.20 & 71.20 & 42.63 & 27.17 & 20.72 \\
\midrule
\multirow{4}{*}{500}
 & 100     & 356.53 & 155.44 & 76.47 & 43.97 & 26.53 \\
 & 200     & 260.44 & 125.92 & 58.99 & 36.34 & 23.46 \\
 & 500     & 279.69 & 130.49 & 61.71 & 37.19 & 22.99 \\
 & 1000    & 289.70 & 111.05 & 60.35 & 38.09 & 23.66 \\
\bottomrule
\end{tabular}
\caption{Average detection delay results for Scenario \ref{scenario: deterioration} with unknown hedge ratio.}
\label{tab:D_delay_unknown}
\end{table}

\begin{table}[h!]
\centering
\tiny
\begin{tabular}{ccrrrrr}
\toprule
\multirow{2}{*}{$\gamma$} & 
\multirow{2}{*}{Historical Data ($\nu$)} & 
\multicolumn{5}{c}{($\phi_0$, $\kappa$, $\phi_1$)} \\
\cmidrule(lr){3-7}
& & (0.5, 0.5, (0.4, 0.5)) & (0.5, 0.5, (0.3, 0.4)) & (0.5, 0.5, (0.2, 0.3)) & (0.5, 0.5, (0.1, 0.2)) & (0.5, 0.5, (0.0, 0.1)) \\
\midrule
\multirow{4}{*}{50}
 & 100     & 45.81 & 35.39 & 31.26 & 25.68 & 22.26 \\
 & 200     & 53.79 & 40.12 & 30.51 & 26.39 & 21.78 \\
 & 500     & 53.62 & 43.21 & 33.23 & 29.51 & 23.62 \\
 & 1000    & 53.74 & 40.39 & 33.68 & 27.05 & 23.75 \\
\midrule
\multirow{4}{*}{100}
 & 100     & 83.81 & 62.46 & 50.63 & 36.02 & 31.19 \\
 & 200     & 87.01 & 59.40 & 48.28 & 37.08 & 31.13 \\
 & 500     & 115.37 & 77.66 & 54.83 & 44.65 & 33.71 \\
 & 1000    & 117.86 & 87.65 & 60.34 & 45.75 & 36.44 \\
\midrule
\multirow{4}{*}{200}
 & 100     & 197.09 & 135.73 & 96.38 & 68.50 & 53.18 \\
 & 200     & 296.78 & 181.68 & 115.91 & 75.41 & 54.21 \\
 & 500     & 206.97 & 126.09 & 84.04 & 54.98 & 45.07 \\
 & 1000    & 198.72 & 141.48 & 96.62 & 60.63 & 46.42 \\
\midrule
\multirow{4}{*}{500}
 & 100     & 276.36 & 152.13 & 112.41 & 78.68 & 54.87 \\
 & 200     & 430.62 & 257.23 & 144.10 & 88.46 & 61.55 \\
 & 500     & 337.53 & 180.28 & 120.90 & 80.61 & 58.22 \\
 & 1000    & 421.96 & 247.88 & 138.34 & 83.40 & 61.71 \\
\bottomrule
\end{tabular}
\caption{Average detection delay results for Scenario \ref{scenario: emergence} with unknown hedge ratio.}
\label{tab:E_delay_unknown}
\end{table}

\section{Proofs}

This section presents proof of the main results in Section~\ref{section: theoretical guarantees}. We present external and auxiliary results, which will be helpful in proving the main results, in Sections~\ref{section: external results} and~\ref{section: auxiliary} respectively. Proofs of the main results are therefore given in Section~\ref{section: proofs of main results}. 

\subsection{External results} \label{section: external results}

In this section we collect external results which will be useful for the proofs of the main results in Section~\ref{section: theoretical guarantees}. These results consist of an exponential concentration for ratios of sub-Gaussian martingales (Corollary~\ref{corollary: martingale ratio bound}) whose proof follows straightforwardly from the proof of a similar result in \cite{de1999general}, and an exponential inequality for the error in approximating a partial sum of centered and scaled random variables with partial sums of i.i.d. standard Gaussian (Theorem~\ref{theorem: KMT}) which is due to \cite{komlos1975approximation}. 

\begin{theorem}[Bernstein inequality for strong mixing sequences; \cite{merlevede2009bernstein}]
Recall that a sequence of random variables $(X_t )_{t \in \mathbb{N}}$ is called strong mixing if $\alpha (n) \coloneq \sup_{k > 0} \alpha (\mathcal{F}_{-\infty}^{k}, \mathcal{F}_{k+n}^{\infty}) \rightarrow 0$ as $n \rightarrow \infty$, where $\mathcal{F}_{j}^{k} = \sigma (X_t \mid j \leq t \leq k)$ denotes the natural filtration generated by $X$'s indexed between $j$ and $k$, and 
\begin{equation*}
    \alpha \left ( \mathcal{A}, \mathcal{B} \right ) = \sup_{A \in \mathcal{A}, B \in \mathcal{B}} \left | \mathbb{P} (A \cap B ) - \mathbb{P} (A) \mathbb{P} (B) \right |. 
\end{equation*}
Let $(X_t )_{t \in \mathbb{N}}$ be a zero mean stochastic sequence satisfying $\sup_t |X_t| \leq M$ for some absolute $M > 0$, and with mixing coefficient satisfying $\alpha(n) \leq \exp (- 2 c n)$ for some absolute $c > 0$. For each $n \in \mathbb{N}$ put $S_n = \sum_{t=1}^n X_t$. There are absolute constants $C_1, C_2 > 0$ such that for every $n \geq 2$ it holds that
\begin{equation*}
\mathbb{P} \left ( |S_n| \geq x \right ) \leq \exp \left ( - \frac{C_1 x^2}{C_2 n + M^2 + xM \log^2(n)} \right ). 
\end{equation*}
\label{theorem: strong mixing Bernstein bound}
\end{theorem}

\begin{theorem}[Generic minimax lower bound on detection delays]
Let $(Z_t)_{t \in \mathbb{N}}$ be a sequence of random variables with marginal density $f_0$ when $t < \eta$ and $f_1$ else. Put $W_t = \log f_1 (Z_t \mid Z_1, \dots, Z_{t-1}) - \log f_0 (Z_t \mid Z_1, \dots, Z_{t-1})$. If there exists a constant $I > 0$ such that for any $\delta > 0$
\begin{equation}
\lim_{n \rightarrow \infty} \sup_{\eta \geq 1} \mathbb{P}_\eta \left ( \max_{m \leq n} \sum_{t=\eta}^{\eta + m} W_t \geq I (1 + \delta) n \right ) = 0
\label{equation: Lai LLN}
\end{equation}
then as $\gamma \rightarrow \infty$ it holds that
\begin{equation*}
    \inf_{\hat{N}} \sup_{\eta \geq 1} \mathbb{E}_\eta [(\hat{N} - \eta)_+ ] \geq (I^{-1} + o(1)) \log (\gamma)
\end{equation*}
where the infimum is taken over all stopping times with average run length bounded from below by $\gamma$. 
\label{theorem: generic minimax bound}
\end{theorem}

\begin{proof}
The proof is essentially identical to the proof of Theorem 1 in \cite{lai98}. Replacing equation (6) in the aforementioned paper with equation \eqref{equation: Lai LLN} and replacing the conditional probabilities in equations (10) and (11) with their aforementioned counterparts gives the stated result. 
\end{proof}

\begin{corollary}[Exponential concentration for ratios of sub-Gaussian martingales]
Let $(M_n)_{n \geq 0}$ be a locally square integrable martingale adapted to the filtration $\left ( \mathcal{F}_n \right )_{n \geq 0}$ with predictable quadratic variation $\left < M \right >_n = \sum_{k=1}^n \mathbb{E} \left [ (\Delta M_k)^2 \mid \mathcal{F}_{k-1} \right ]$, where $\Delta M_n := M_n - M_{n-1}$. Moreover, putting $\sigma_k^2 := \mathbb{E} \left [ \Delta M_k^2 \mid \mathcal{F}_{k-1} \right ] $ assume for all $\theta > 0$ that 
\begin{equation}
\mathbb{E} \left [ e^{\theta \Delta M_k} \mid \mathcal{F}_{k-1} \right ] \leq e^{\theta^2 \sigma_k^2 / 2}, 
\label{equation: gauss tails}
\end{equation}
Then for all $x,y > 0$ it holds that $\mathbb{P} \left ( M_n \geq x, \left < M \right >_n \leq y \text{ for some } n \right ) \leq e^{-x^2 / 2y}$. 
\label{corollary: martingale ratio bound}
\end{corollary}

\begin{proof}
The proof is essentially identical to the proof of Theorem 1.2A in \cite{de1999general}. Simply replacing the tail bound from the Bernstein condition $\mathbb{E} \left [ \left | \Delta M_k \right |^p \mid \mathcal{F}_{k-1} \right ] \leq (p!/2) \sigma_k^2 c^{p-2} $ for all $p > 2$ and some $c > 0$ with the Gaussian tail bound (\ref{equation: gauss tails}) in equation (4.2) of the aforementioned paper yields the desired result. 
\end{proof}

\begin{theorem}[Komlós–Major–Tusnády approximation for partial sums; \cite{komlos1975approximation}]
Let $X_1, X_2, \dots, X_n$ be i.i.d. and real valued with mean equal to $0$, variance equal to $1$, and common distribution function $F_X (\cdot)$. Assume there is a $t_0 > 0$ for which 
\begin{enumerate}[(i)]
    \item $M_X(t) = \int_\mathbb{R} e^{tx} \mathrm{d} F_X (x) < \infty$ for all $|t| < t_0$.
    \item $\int_\mathbb{R} |M_X(t+iu)|^p \mathrm{d}u < \infty$ for some $p \geq 1$ and all $t$ with $|t| < t_0$, where $M_X(z) = \int_\mathbb{R} e^{zx} \mathrm{d}F(x)$ for complex $z$ with $|\operatorname{Re}(z)| \leq t_0$. 
\end{enumerate}
There is sequence of i.i.d. standard Gaussian $Y_1, \dots, Y_n$ for which, putting $S_k = \sum_{j=1}^k X_k$ and $T_k = \sum_{j=1}^k Y_k$, it holds that for all $x > 0$
\begin{equation*}
\mathbb{P} \left ( \sup_{1 \leq k \leq n} \left | S_k - T_k \right | > C_1 \log (n) + x \right ) \leq C_2 e^{-C_3 x}, 
\end{equation*}
where in particular $C_1, C_2, C_3$ are positive constants which depend only on $F_X (\cdot)$. 
\label{theorem: KMT}
\end{theorem}

\subsection{Auxiliary results} \label{section: auxiliary}

In this section we collect external results which will be useful for the proving the main results in Section~\ref{section: theoretical guarantees}. These results include a result of the finite sample concentration of the least squares estimator for the cointegration parameter between two scalar $I(1)$ processes (Theorem~\ref{theorem: hedge ratio bound}) which we could not find in the literature, and which is potentially of independent interest. 

\begin{corollary}[Lower bound on sum of squares of sub-Gaussians]
Let $\varepsilon_1, \varepsilon_2, \dots$ be a sequence of zero mean independently distributed sub-Gaussian random variables each with variance proxy $\sigma > 0$. For $n \in \mathbb{N}$ put $\left [ E \right ]_n = \sum_{t=1}^n \left ( \varepsilon_t / \sigma \right ) ^2$. Then for any $x$ with $0 < x < n$ it holds that
\begin{equation*}
\mathbb{P} \left ( \left [ E \right ]_n - n < -x \right ) \leq \exp \left ( - \frac{x^2}{4n} \right ). 
\end{equation*}
\label{clry: quasi-chi bound}
\end{corollary}

\begin{proof}
The proof is similar to the proof of Theorem 2 in \cite{ghosh2021exponential}. According to Theorem 2.6 in \cite{wainwright2019high} the sub-Gaussianity of the $\varepsilon$'s implies that for any $\theta \in [0,1)$ and any $t$
\begin{equation}
\mathbb{E} \left [ \exp \left ( \theta \varepsilon_t^2 / 2 \sigma^2 \right ) \right ] \leq \frac{1}{\sqrt{1-\theta}}. 
\end{equation}
Therefore we have that
\begin{align*}
\mathbb{P} \left ( \left [ E \right ]_n - n < -x \right ) & \leq \inf_{\theta \in [-1/2,0)} e^{-\theta (n-x)} \prod_{t=1}^n \mathbb{E} \left [ e^{-(2 \theta) \varepsilon_t^2 / 2 \sigma^2} \right ] \\
& \leq \inf_{\theta \in [-1/2,0)} e^{-\theta (n-x)} \left ( 1 - 2 \theta \right ) ^ {-\frac{n}{2}} \\
& \leq \exp \left ( \frac{n}{2} \left \{ \frac{x}{n} + \log \left ( 1 - \frac{x}{n} \right ) \right \} \right ). 
\end{align*}
Therefore applying the inequality $u + \log \left ( 1 - u \right ) \leq -u^2 / 2$ for all $u \geq 0$ we obtain the desired result. 
\end{proof}

\begin{proposition}[Likelihood ratio statistic for a AR(1) coefficient]
Given observations $Z_1, \dots, Z_n$ form the auto-regressive process $Z_t = \phi Z_{t-1} + \varepsilon_t$ with $\varepsilon_t \sim \mathcal{N} \left ( 0, \sigma^2 \right )$ and $Z_1 \sim \mathcal{N} \left ( 0, \tau^2 \right )$ for some $\tau > 0$, the Likelihood Ratio statistic for testing apart the hypotheses 
\begin{align*}
& H_0: \phi \leq \kappa \quad \text{versus} \quad H_1: \phi > \kappa
\end{align*}
is given by
\begin{equation*}
R_{n} = \frac{1}{\sigma^2} \sum_{t=2}^{n} Z_{t-1}^2 \left ( \hat{\phi} - \kappa \right ) ^ 2 \left ( 1 - 2 \mathbf{1}_{\left \{ \hat{\phi} \leq \kappa \right \}} \right ), 
\end{equation*}
where $\hat{\phi} = \sum_{t=2}^n Z_t Z_{t-1} / \sum_{t=2}^n Z_{t-1}^2$. 
\label{clry: LR stat}
\end{proposition}

\begin{proof}
Introduce the quantities
\begin{equation*}
\hat{\phi}_0 = \min ( \hat{\phi}, \kappa ), \quad \text{and} \quad \hat{\phi}_1 = \max (\hat{\phi}, \kappa). 
\end{equation*}
The Likelihood Ratio statistic for testing $H_1$ against $H_0$ is given by
\begin{align*}
R_{n} & = 2 \log \left ( \sup_{\phi > \kappa} f_{Z_1} \left ( Z_1 \right ) \prod_{t=2}^n f_{Z_t \mid Z_{t-1}} \left ( Z_t ; \phi \right ) \right ) - 2 \log \left ( \sup_{\phi \leq \kappa} f_{Z_1} \left ( Z_1 \right ) \prod_{t=2}^n f_{Z_t \mid Z_{t-1}} \left ( Z_t ; \phi \right ) \right ) \\
& = 2 \log \left ( \sup_{\phi > \kappa} e^{-\frac{1}{2\sigma^2} \sum_{t=2}^n \left ( Z_t - \phi Z_{t-1} \right ) ^2} \right ) - 2 \log \left ( \sup_{\phi \leq \kappa} e^{-\frac{1}{2\sigma^2} \sum_{t=2}^n \left ( Z_t - \phi Z_{t-1} \right ) ^2} \right ) \\
& = \frac{1}{\sigma^2} \sum_{t=2}^n \left [ \left ( Z_t - \hat{\phi}_0 Z_{t-1} \right )^2 - \left ( Z_t - \hat{\phi}_1 Z_{t-1} \right )^2 \right ] \\
& = \frac{1}{\sigma^2} \sum_{t=2}^n Z_{t-1}^2 \left ( \hat{\phi}_0 - \hat{\phi}_1 \right ) \left ( \hat{\phi}_0 + \hat{\phi}_1 - 2 \hat{\phi} \right ). 
\end{align*}
Applying the equality $\max (\hat{\phi}, \kappa) + \min(\hat{\phi}, \kappa) = \hat{\phi} + \kappa$ to the second term in parentheses, and the equality $\max (\hat{\phi}, \kappa) - \min (\hat{\phi}, \kappa) = \hat{\phi} - \kappa$ if $\hat{\phi} > \kappa$ and $- ( \hat{\phi} - \kappa )$ otherwise to the first term in parentheses yields the desired result. 
\end{proof}

\begin{proposition}[Scaled partial sums of $Z$ are sub-Gaussian]
Grand Assumption~\ref{assumption: epsilon sub gaussian} holds. The random variable $\nu^{-1/2}\sum_{t=-\nu+1}^0 Z_t$ is sub Gaussian with variance proxy no larger than $2 \varsigma_\varepsilon / (1 - \kappa )$. 
\label{proposition: Z partial sub-Gaus}
\end{proposition}

\begin{proof}
By Assumption~\ref{assumption: epsilon sub gaussian} the noise driving the $Z$'s is independent and sub Gaussian with variance proxy $\varsigma_\varepsilon^2$, and consequently we have that
\begin{align*}
&\mathbb{E} \left [ e^{\theta 2^{-j/2} \sum_{t = n - 2^j + 1}^{n} Z_t} \right ] \\ 
& = \mathbb{E} \left [ e^{\theta 2^{-j/2} \left \{ \varepsilon_{n} + \sum_{k=1}^{2^j} \left [ 1 + \sum_{l=0}^{k-1} \prod_{m=0}^l \phi_{n-k+m} \right] + \sum_{k=0}^\infty \varepsilon_{n-2^j+1-k} \left [ \sum_{l=0}^{2^j}  \prod_{m=0}^{k+l} \phi_{n-2^j-k+m} \right ] \right \}} \right ] \\ 
& = \mathbb{E} \left [ e ^{\theta 2^{-j/2} \varepsilon_n} \right ] \prod_{k=1}^{2^j -1} \mathbb{E} \left [ e^{\theta 2^{-j/2} \varepsilon_{n-k} \left [ 1 + \sum_{l=0}^{k-1} \prod_{m=0}^l \phi_{n-k+m} \right ]} \right ] \prod_{k=0}^\infty \mathbb{E} \left [ e^{\theta 2^{-j/2} \varepsilon_{n-2^j-k} \left [ \sum_{l=1}^{2^j} \prod_{m=0}^{k+l} \phi_{n-2^j-k+m} \right ]} \right ] \\
& \leq \mathbb{E} \left [ e^{-\theta 2^{-j/2} \varepsilon_n} \right ] \prod_{k=1}^{2^j-1} \mathbb{E} \left [ e^{\theta 2^{-j/2} \varepsilon_{n-k} \left [ \sum_{l=0}^k \varphi^k \right ]} \right ] \prod_{k=0}^\infty \left [ e^{\theta 2^{-j/2} \varepsilon_{n-2^j-k} \left [ \varphi^{k+1} \sum_{l=0}^{2^j-1} \varphi^l \right ]} \right ] \\ 
& \leq e^{2 \theta^2\sigma_\varepsilon^2 / \left ( 1 - \varphi \right )^2}. 
\end{align*}
This completes the proof.
\end{proof}

\begin{theorem}[Exponential concentration of $\hat{\beta}_\nu$]
There are absolute constants $C_1, C_2 > 0$ depending only on the the constants stated in Assumptions~\ref{assumption: U indep Z} and~\ref{assumption: U weak convergence} such that for any $x > 0$ it holds that
\begin{equation*}
\mathbb{P} \left ( \nu  ( \hat{\beta}_\nu - \beta_0 ) > x^2 \right ) \leq C_1 \exp \left ( - C_2 x \right ). 
\end{equation*}
\label{theorem: hedge ratio bound}
\end{theorem}

\begin{proof}
In the sequel we will write $\tilde{X}_t = X_t - X_{-\nu}$ for $t > - \nu$. Putting $\boldsymbol{v}_t = \left ( Z_t, U_t \right )'$ and $\boldsymbol{w}_t = \boldsymbol{w}_{t-1} + \boldsymbol{v}_t$. Let $\left [ \boldsymbol{M} \right ]_{i,j}$ denote the $(i,j)$-th entry of a given matrix $\boldsymbol{M}$. Following the derivation in \cite{pd86} we have that
\begin{align*}
\nu^{-1} \sum_{t=-\nu+1}^0 Z_t \tilde{X}_t &= \nu^{-1}\sum_{t=-\nu+1}^0 Z_t \left ( \sum_{s=-\nu+1}^t U_s \right ) \\ 
& = \left [ \nu^{-1}\sum_{t=-\nu+1}^0 \boldsymbol{v}_t \boldsymbol{w}_t' \right ]_{1,2} \\
& = \left [ \nu^{-1}\sum_{t=-\nu+1}^0 \boldsymbol{v}_t \boldsymbol{w}_{t-1}' + \nu^{-1}\sum_{t=-\nu+1}^0 \boldsymbol{v}_t \boldsymbol{v}_t' \right ]_{1,2} \\ 
& = \frac{1}{2} \left ( \nu^{-1/2}\sum_{t=-\nu+1}^0 U_t \times \nu^{-1/2}\sum_{t=-\nu+1}^0 Z_s \right ) + \frac{1}{2} \left ( \nu^{-1}\sum_{t=-\nu+1}^n Z_t U_t \right ), 
\end{align*}
and consequently
\begin{align}
\nu^{-1} \sum_{t=-\nu+1}^0 Z_t X_t & = \nu^{-1} \sum_{t=-\nu+1}^0 Z_t \tilde{X}_t + \nu^{-1/2} X_{-\nu} \left ( \nu^{-1/2} \sum_{t= - \nu + 1}^0 Z_t \right ) \nonumber \\
& = \frac{1}{2} \left ( \nu^{-1/2}\sum_{t=-\nu+1}^0 U_t \times \nu^{-1/2}\sum_{t=-\nu+1}^0 Z_s \right ) + \frac{1}{2} \left ( \nu^{-1}\sum_{t=-\nu+1}^n Z_t U_t \right ) \nonumber \\
& \quad \quad + \nu^{-1/2} X_{-\nu} \left ( \nu^{-1/2} \sum_{t= - \nu + 1}^0 Z_t \right ). \label{equation: beta hat numerator}
\end{align}
For $x \in \mathbb{R}$ let $[x]$ denote the integer part of $x$ and introduce the path-valued process
\begin{equation*}
\mathbb{X}_\nu  \left ( r \right ) = \frac{1}{\sqrt{\nu}} \sum_{t=-\nu + 1}^{- \nu + 1 + \left [ r \left ( \nu - 1 \right) \right ]} \left ( U_t / \sigma_U \right ) , \hspace{2em} 0 \leq r \leq 1. 
\end{equation*}
We therefore have that
\begin{equation}
\nu^{-2} \sum_{t=-\nu+1}^0 \left ( X_t / \sigma_U \right )^2 = \int_0^1 \left | X_
\nu (r) \right |^2 \mathrm{d} r + 2 \frac{X_{-\nu}}{\sigma_U \sqrt{\nu}} \int_0^1 X_{-\nu} (r) \mathrm{d}r + \frac{X_{-\nu}^2}{\sigma^2_U \nu}. 
\label{equation: beta hat denominator}
\end{equation}
Using \eqref{equation: beta hat numerator} and \eqref{equation: beta hat denominator} together with the fact that
\begin{equation*}
\nu ( \hat{\beta}  - \beta_0 ) = \frac{\nu^{-1} \sum_{t=-\nu+1}^0 Z_t X_t}{\nu^{-2} \sum_{t=-\nu+1}^0 X_t^2}
\end{equation*}
we have that
\begin{subequations}
\begin{align*}
\mathbb{P} \left ( \nu  ( \hat{\beta}_\nu - \beta_0 ) > x^2 \right ) & \leq  \mathbb{P} \left ( \eqref{equation: beta hat numerator} > x \right ) + \mathbb{P} \left ( \eqref{equation: beta hat denominator} \leq x^{-1} \right ).  
\end{align*}
\end{subequations}
We proceed to bound each of the probabilities in turn. For the first term we have that
\begin{align*}
\mathbb{P} \left ( \eqref{equation: beta hat numerator} > x \right ) & \leq \mathbb{P} \left ( | \nu^{-1/2}\sum_{t=-\nu+1}^0 U_t | > \sqrt{\frac{2x}{3}} \right ) + \mathbb{P} \left ( | \nu^{-1/2}\sum_{t=-\nu+1}^0 Z_s | > \sqrt{\frac{2x}{3}} \right ) \\
& \quad \quad + \mathbb{P} \left ( | \nu^{-1/2} \sum_{t=-\nu+1}^n Z_t U_t | > \frac{3 x \sqrt{\nu}}{2}  \right ) + \mathbb{P} \left ( | X_{-\nu} | > \sqrt{\frac{x \sqrt{\nu}}{3}} \right ) \\
& \quad \quad + \mathbb{P} \left ( | \nu^{-1/2} \sum_{t= - \nu + 1}^0 Z_t | > \sqrt{\frac{x \sqrt{\nu}}{3}} \right ). 
\end{align*}

For the second term observe that 
\begin{align}
\mathbb{P} \left ( \eqref{equation: beta hat denominator} \leq x^{-1} \right ) & \leq \mathbb{P} \left ( 2\left | \frac{X_{-\nu}}{\sqrt{\nu}} \int_0^1 X_{-\nu} (r) \mathrm{d}r \right | + \frac{X_{-\nu}^2}{\nu} > \int_0^1 \left | X_
\nu (r) \right |^2 \mathrm{d} r - \frac{1}{x} \right ) \nonumber \\
& \leq \mathbb{P} \left ( \int_0^1 \left | X_
\nu (r) \right |^2 \mathrm{d} r \leq \frac{2}{x} \right ) \label{equation: beta hat denominator bound i} \\
& \quad \quad + \mathbb{P} \left ( 2\left | \frac{X_{-\nu}}{\sqrt{\nu}} \int_0^1 \mathbb{X}_\nu  (r) \mathrm{d}r \right | + \frac{X_{-\nu}^2}{\nu} > \frac{1}{x} \right ). \label{equation: beta hat denominator bound ii}
\end{align}
We again bound each of the terms in turn. Starting with \eqref{equation: beta hat denominator bound i}, let $\{ B(r) \mid 0 \leq r \leq 1 \}$ be a standard Weiner process constructed on a probability space containing the natural filtration generated by $\{ U_{-\nu}, \dots, U_{-1} \}$. Observe that
\begin{align*}
\int_0^1 \left | \mathbb{X}_\nu  (r) \right |^2 \mathrm{d}r & \geq \int_0^1 \left | B(r) \right |^2 \mathrm{d}r - 2 \int_0^1 \left | B(r) \right | \left | \mathbb{X}_\nu  (r) - B(r) \right |  \mathrm{d} r \\
& \geq \int_0^1 \left | B(r) \right |^2 \mathrm{d}r - 2 \sqrt{\int_0^1 \left | B(r) \right |^2 \mathrm{d}r} \sqrt{\int_0^1 \left | \mathbb{X}_\nu  (r) - B(r) \right |^2  \mathrm{d} r} \\
& \geq \int_0^1 \left | B(r) \right |^2 \mathrm{d}r - 2 \sup_{0 \leq r \leq 1} \left | \mathbb{X}_\nu  (r) - B(r) \right | \sqrt{\int_0^1 \left | B(r) \right |^2 \mathrm{d}r}. 
\end{align*}
Let $x' = x / 2$ and introduce the events
\begin{align*}
& \Omega^{(1)} = \left \{ \frac{1}{2} \int_0^1 \left | B(r) \right |^2 \mathrm{d} r > \frac{1}{x'} \right \} \\
& \Omega^{(2)} = \left \{ 2 \sup_{0 \leq r \leq 1} \left | \mathbb{X}_\nu  (r) - B(r) \right | \leq \frac{1}{4} \sqrt{\int_0^1 \left | B(r) \right |^2 \mathrm{d}r} \right \} \\
& \Omega^{(3)} = \left \{ \sup_{0 \leq r \leq 1} \left | \mathbb{X}_\nu  (r) - B(r) \right | \leq \sqrt{\frac{1}{8 x'}} \right \}; 
\end{align*}
in the sequel we will indicate logical negation by $\neg$. We have that
\begin{equation*}
\left \{ \int_0^1 | \mathbb{X}_\nu  (r) |^2 \mathrm{d}r > \frac{1}{x'} \right \} \subseteq \{ \Omega^{(1)} \cap \Omega^{(2)} \},
\end{equation*}
and consequently
\begin{align}
\eqref{equation: beta hat denominator bound i} & \leq \mathbb{P} \left ( \neg \Omega^{(1)} \cup \neg \Omega^{(2)} \right ) = \mathbb{P} \left ( \neg \Omega^{(1)} \right ) + \mathbb{P} \left ( \neg \Omega^{(1)} \cup \neg \Omega^{(2)} \mid \Omega^{(1)} \right ) \mathbb{P} \left ( \Omega^{(1)} \right ) \nonumber \\
& \quad \quad \leq \mathbb{P} \left ( \neg \Omega^{(1)} \right ) + \mathbb{P} \left ( \neg \Omega^{(3)} \mid \Omega^{(1)} \right ) \mathbb{P} \left ( \Omega^{(1)} \right ) \nonumber \\
& \quad \quad \leq \mathbb{P} \left ( \neg \Omega^{(1)} \right ) + \mathbb{P} \left ( \neg \Omega^{(3)} \right ). \label{equation: total probability trick}
\end{align}
We again bound each of the probabilities in turn. \cite{borodin2015handbook} provide the distribution function of the integral of a squared Wiener process on the interval $[0,1]$ in formula 1.9.4(1) as follows:
\begin{equation*}
\mathbb{P} \left ( \int_0^1 \left |  B \left ( r \right ) \right |^2 \mathrm{d} r < y \right ) = \sqrt{\frac{2}{\pi}} \sum_{k=0}^\infty \frac{(-1)^k \Gamma \left ( k + 1/2 \right )}{k!} \text{Erfc} \left ( \frac{\left ( 4k + 1 \right )}{2 \sqrt{2y}} \right )
\end{equation*}
where in particular $\text{Erfc} \left ( x \right ) = \frac{2}{\sqrt{\pi}} \int_x^\infty e^{-v^2} \mathrm{d}v$. Using the above and putting $\Bar{\Phi} \left ( \cdot \right )$ for the tail function of a standard Gaussian we obtain the following
\begin{align*}
\mathbb{P} \left ( \int_0^1 \left | B \left ( r \right ) \right |^2 \mathrm{d} r < \frac{1}{8x'} \right ) & = \sqrt{\frac{2}{\pi}} \sum_{k=0}^\infty (-1)^k \frac{\Gamma (k+1/2)}{k!} \text{Erfc} \left ( \sqrt{x'} \left (4k + 1 \right ) \right ) \\ 
& = \sqrt{2} \sum_{k=0}^\infty (-1)^k \frac{ \Gamma (k+1/2)}{k!} \Bar{\Phi} \left ( \sqrt{2x'} \left ( 4k + 1 \right ) \right ) \\ 
& \leq \sqrt{2} \Gamma \left ( 1/2 \right ) e^{-x'}. 
\end{align*}
The final inequality above holds because for $k \geq 1$ both $k \mapsto \Bar{\Phi} \left ( \sqrt{2x} \left ( 4k + 1 \right ) \right )$ and $k \mapsto \Gamma \left ( k + 1 / 2 \right ) / k !$ are monotone decreasing, and so we must have that 
\begin{equation}
\sum_{k=1}^\infty \frac{(-1)^k \Gamma (k+1/2)}{k!} \Bar{\Phi} \left ( \sqrt{2x} \left ( 4k + 1 \right ) \right ) \leq 0; 
\end{equation}
keeping the first term in the sum and applying the bound $\Bar{\Phi} \left ( Z > x \right ) \leq e^{-x^2/2}$ therefore gives the desired bound. Consequently, recalling the definition of $x'$, we have that $\mathbb{P} ( \neg \Omega^{(1)} ) \leq \sqrt{2} \Gamma (1/2) \exp e^{-x/32}$. Combining Assumption~\ref{assumption: U weak convergence} with Theorem~\ref{theorem: KMT} we obtain that $\mathbb{P} ( \neg \Omega^{(2)} ) \leq K_1 e^{-K_2 x}$ for some absolute constants $K_1$ and $K_2$ depending only on $F_U$. In light of \eqref{equation: total probability trick} we therefore have that
\begin{equation}
    \eqref{equation: beta hat denominator bound i} \leq (K_1 + \sqrt{2} \Gamma(1/2)) e^{-x \min(K_1, 1/32)} \coloneq K_3 e^{-K_4 x}. 
\end{equation}
Turning to \eqref{equation: beta hat denominator bound ii} we have that 
\begin{align}
\eqref{equation: beta hat denominator bound ii} & \leq \mathbb{P} \left ( 2 | X_{-\nu} \int_0^1 \mathbb{X}_\nu  (r) \mathrm{d}r | + X_{-\nu}^2 > \frac{\sqrt{\nu}}{x} \right ) \\
& \leq \mathbb{P} \left ( | X_{-\nu} \int_0^1 \mathbb{X}_\nu  (r) \mathrm{d}r | > x \right ) + \mathbb{P} \left ( | X_{-\nu} | > \sqrt{x / 2} \right ) \\
& \leq \mathbb{P} \left ( | \int_0^1 \mathbb{X}_\nu  (r) \mathrm{d}r | > \sqrt{x} \right ) + 2 \mathbb{P} \left ( | X_{-\nu} | > \sqrt{x/2} \right ) \\
& \leq 6 e^{-K_5 x}
\end{align}
for some absolute $K_5$ depending on the variance proxy of $X_{-\nu}$ and the variance proxy of the $U$'s. In passing to the final line we have used the fact that $\int_0^1 \mathbb{X}_\nu  (r) \mathrm{d}r$ is sub-Gaussian with variance proxy independent of $\nu$. 
\end{proof}

\subsection{Proof of Corollary \ref{corollary: minimax lower bound}}

\begin{proof}
Let $P_\eta^*$ denote the joint distribution of the random variables $(Z_t^*)_{t = - \infty}^{\infty}$, where $Z_t^* = \phi_t Z_{t-1}^* + \varepsilon_t$ with the $\varepsilon$'s being independent $\mathcal{N}(0, \zeta^2_\varepsilon)$ random variables and $\phi_t = \kappa + \Delta_\kappa \cdot \boldsymbol{1}_{t > \eta}$. Clearly
\begin{equation}
\inf_{\hat{N}} \sup_{\eta \geq 1} \sup_{P \in \mathcal{Q}_\eta} \mathbb{E}_P [(\hat{N} - \eta)^+ ] \geq \inf_{\hat{N}} \sup_{\eta \geq 1} \mathbb{E}_{P_\eta^*} [(\hat{N} - \eta)^+ ]. 
\label{equation: minimax bound}
\end{equation}
With $f_0$ being the marginal density of the $Z$'s when $t < \eta$ and $f_1$ being the marginal density after introduce the random variables 
\begin{equation*}
    W_t = \log \left ( \frac{ f_1 (Z_t \mid Z_{t-1})}{f_0(Z_t \mid Z_{t-1})} \right ) =  \frac{\Delta_\kappa^2 Z_{t-1}^2 + 2 \Delta_\kappa Z_{t-1} \varepsilon_t}{2 \zeta_\varepsilon^{2}}, \quad t \geq \eta. 
\end{equation*}
Note also that 
\begin{equation*}
\mathbb{E}[W_t] \leq \frac{\Delta_\kappa^2}{2 (1 - \kappa^2 - \Delta_\kappa^2 - 2 \kappa \Delta_\kappa)} \coloneqq I,
\end{equation*}
with equality holding in the limit as $t \rightarrow \infty$. In light of \eqref{equation: minimax bound} and Theorem~\ref{theorem: generic minimax bound} to prove the desired result it suffices to verify condition \eqref{equation: Lai LLN} for the previously defined $W$'s. To that end for any strictly positive integers $n$ and $\eta$ we have that 
\begin{align*}
\mathbb{P}_\eta \left ( \max_{m \leq n} \sum_{t=\eta}^{\eta + m} W_t \geq I (1 + \delta) n \right ) & \leq \sum_{m \leq n} \mathbb{P}_\eta \left ( \frac{1}{\sqrt{m}} \sum_{t=\eta}^{\eta + m} ( W_t - \mathbb{E}[W_t] ) \geq I \delta \sqrt{n} \right ) \\
& \leq n \times \exp \left ( - \sqrt{n} \min \left \{ C_1 (I \delta), C_2 \sqrt{n} (I \delta)^2 \right \} \right ). 
\end{align*}
The last line follows from the Sub-exponentiality of the of the $W$'s, with $C_1$ and $C_2$ being absolute constants which depend on $\kappa$ and $\Delta_\kappa$. The last displayed equation is free from $\eta$ and converges to $0$ as $n \rightarrow \infty$, therefore verifying condition \eqref{equation: Lai LLN}. 
\end{proof}

\subsection{Proof of Theorem \ref{theorem: N_D guarantees - hedge known}}

We will only prove part (i) pertaining to Scenario \ref{scenario: deterioration}, since the proof of part (ii) is identical. 

\begin{proof}[Proof (average run length bound)]
By the tail integral formula for expectations we have that
\begin{align}
\mathbb{E}_0 \left [ N_D \right ] & = \int_{0}^\infty \mathbb{P}_0 \left ( N_D \geq z \right ) \mathrm{d} z \geq \sum_{z=1}^{2\gamma} \left [ 1 - \mathbb{P}_0 \left ( N_D < z \right ) \right ]. 
\label{eqn: TE bound}
\end{align}
For ease of reading introduce the following notation: 
\begin{align}
& M_{m,j} = \sum_{k=m-2^j+2}^m Z_{k-1} \varepsilon_k, \nonumber \\
& \left < M \right >_{m,j} = \sum_{k=m-2^j+2}^m Z_{k-1}^2 \varsigma_{\epsilon}^2, \nonumber \\
& R_{m,j,\kappa} = \sum_{k=m-2^j+2}^m Z_{k-1}^2 \left ( \kappa - \phi_t \right ) / \sqrt{\sum_{k=m-2^j+2}^m Z_{k-1}^2 }. 
\label{eqn: martingales}
\end{align}
Consequently putting $\lambda = \varsigma_{\epsilon} \sqrt{2 \log (2 \gamma + 1)}$ for each $z \geq 2$ we have that 
\begin{align}
& \mathbb{P}_\infty \left ( N_D \leq z \right ) \nonumber \\
& \quad = \mathbb{P}_\infty \left ( \cup_{m=2}^{z} \cup_{j=1}^{\log_2(m)} \varsigma_{\epsilon} \left < M \right >_{m, j}^{-1/2} M_{m, j} - R_{m,j,\kappa} > \lambda \right ) \nonumber \\
& \quad \leq \sum_{l=2}^{z} \mathbb{P} \left ( \cup_{m=2}^{z} \cup_{j=1}^{\log_2 (m)} \cup_{m-2^j+2 = l} \varsigma_{\epsilon} \left < M \right >_{m, j}^{-1/2} M_{m, j} > \lambda \right ) \nonumber \\ 
& \quad \leq \sum_{l=2}^{z} \sup_{\substack{(x,y) \in \mathbb{R}^2 \\  x/ y = \lambda / \varsigma_{\epsilon}}} \mathbb{P} \left ( \cup_{m=2}^{z} \cup_{j=1}^{\log_2 (m)} \cup_{m-2^j+2 = l} \left \{ M_{m, j} \geq x, \left < M \right >_{m, j}^{1/2} \leq y \right \} \right ) \nonumber \\ 
& \quad \leq z e^{-\frac{1}{2} ( \lambda / \varsigma_{\epsilon} )^2}
\label{eqn: H0 union}
\end{align}
where in particular final inequality is due to Corollary \ref{corollary: martingale ratio bound}. Notice that the same bound holds trivially for $z = 1$ since $\mathbb{P}_\infty ( N_D \leq 1 ) = 0$. Therefore, plugging (\ref{eqn: H0 union}) into (\ref{eqn: TE bound}) we obtain that 
\begin{equation*}
\mathbb{E}_\infty \left [ N_D \right ] \geq \sum_{z=1}^{2 \gamma} \left [ 1 - z e^{-\frac{1}{2} ( \lambda / \varsigma_{\epsilon} )^2} \right ] = \gamma \left [ 2 - \left ( 2\gamma + 1 \right ) e^{-\frac{1}{2} ( \lambda / \varsigma_{\epsilon} )^2} \right ] = \gamma, 
\end{equation*}
therefore establishing the desired result. 
\end{proof}

\begin{proof}[Proof (expected detection delay bound)]
For ease of reading introduce the following notation: 
\begin{align*}
\left [ E \right ]_{m,j} = \sum_{k=m-2^j+2}^m \left( \varepsilon_{k-1} / \varsigma_{\epsilon} \right )^2. 
\end{align*}
For a given $\eta \in \mathbb{N}$ for each $u \in \mathbb{R}$ put $m^*_u = \eta + u$ and $j^*_u = \sup \left \{ j \in \mathbb{N} \mid 2^j + 1 \leq u \right \}$. Write also
\begin{equation}
n_0 = \min \left \{ n \in \mathbb{N} \mid \sqrt{n/16} \Delta_D \geq \lambda / \varsigma_{\epsilon}  \right \}, 
\label{eqn: n_0}
\end{equation}
where $\lambda$ defined as in the proof of part (a). For any fixed $\eta \in \mathbb{N}$ we therefore have that
\begin{align*}
\mathbb{E}_\eta \left [ \left ( N_D - \eta \right ) ^ + \right ] & \leq n_0 + \int_{n_0}^\infty \mathbb{P}_\eta \left ( N_D > \eta + u \right ) \mathrm{d} u \\ 
& = n_0 + \int_{n_0}^\infty \mathbb{P}_\eta \left ( \cup_{m=2}^{\eta + u} \cup_{j=2}^{\log_2 (m)} T_{m,j}^{(D)} \leq \lambda \right ) \mathrm{d} u \\ 
& \leq n_0 + \int_{n_0}^\infty \mathbb{P}_\eta \left ( \varsigma_{\epsilon} \left < M \right >_{m^*_u, j^*_u}^{-1/2} M_{m^*_u, j^*_u} + \varsigma_{\epsilon}^{-1} \left < M \right >_{m^*_u, j^*_u}^{1/2} \varsigma_{\epsilon} \Delta_D \leq \lambda \right ) \mathrm{d} u. 
\end{align*}
Since for all $m,j$ we have that $\varsigma_{\epsilon}^{-1} \left < M \right >_{m,j}$ stochastically dominates $ \left [ E \right ]_{m,j}$ we have that
\begin{align*}
& \mathbb{E}_\eta \left [ \left ( N - \eta \right ) ^ + \right ] \\
& \leq n_0 + \int_{n_0}^\infty \mathbb{P}_\eta \left ( \varsigma_{\epsilon} \left < M \right >_{m^*_u, j^*_u}^{-1/2} M_{m^*_u, j^*_u} + \left [ E \right ]_{m^*_u, j^*_u}^{1/2} \varsigma_{\epsilon} \Delta_D \leq \lambda \right ) \mathrm{d} u \\ 
& \leq n_0 + \int_{n_0}^\infty \left \{ \mathbb{P}_\eta \left ( \varsigma_{\epsilon} \left < M \right >_{m^*_u, j^*_u}^{-1/2} M_{m^*_u, j^*_u} + \left [ E \right ]_{m^*_u, j^*_u}^{1/2} \varsigma_{\epsilon} \Delta_D \leq \lambda \mid \left [ E \right ]_{m^*_u, j^*_u}^{1/2} > \sqrt{2^{j^*_u-1}} \right ) \right . \nonumber  \\ 
& \hspace{4em} \left . \times \mathbb{P} \left ( \left [ E \right ]_{m^*_u, j^*_u}^{1/2} > \sqrt{2^{j^*_u-1}} \right ) + \mathbb{P} \left ( \left [ E \right ]_{m^*_u, j^*_u}^{1/2} \leq \sqrt{2^{j^*_u-1}} \right ) \right \} \mathrm{d}u \\
& \leq n_0 + \int_{n_0}^\infty \mathbb{P}_\eta \left ( \varsigma_{\epsilon} \left < M \right >_{m^*_u, j^*_u}^{-1/2} M_{m^*_u, j^*_u} + \sqrt{2^{j^*_u-1}} \varsigma_{\epsilon} \Delta_D \leq \lambda \right ) + \mathbb{P} \left ( \left [ E \right ]_{m^*_u, j^*_u}^{1/2} \leq \sqrt{2^{j^*_u-1}} \right ) \mathrm{d} u \\
& = n_0 + \int_{n_0}^\infty \mathbb{P}_\eta \left ( \varsigma_{\epsilon} \left < M \right >_{m^*_u, j^*_u}^{-1/2} M_{m^*_u, j^*_u} > \sqrt{2^{j^*_u-1}} \varsigma_{\epsilon} \Delta_D - \lambda \right ) + \mathbb{P} \left ( \left [ E \right ]_{m^*_u, j^*_u}^{1/2} \leq \sqrt{2^{j^*_u-1}} \right ) \mathrm{d} u
\end{align*}
By Corollary \ref{clry: quasi-chi bound} it holds that for all $m,j$
\begin{equation}
\mathbb{P} ( \left [ E \right ]_{m,j}^{1/2} \leq \sqrt{2^{j-1}} ) \leq e^{-2^{j} / 16}. 
\label{eqn: Chi-bound}
\end{equation}
For each $u \in \mathbb{R}$ it holds that $2^{j^*_u} \geq u / 2$, and moreover by (\ref{eqn: n_0}) it holds that $\sqrt{u / 4} \varsigma_{\epsilon} \Delta_D - \lambda \geq \sqrt{u / 16} \varsigma_{\epsilon} \Delta_D$ for all $u \geq n_0$. With these results we finally have that 
\begin{align*}
& \mathbb{E}_\eta \left [ \left ( N - \eta \right ) ^ + \right ] \\
& \leq n_0 + \int_{n_0}^\infty \mathbb{P}_\eta \left ( \varsigma_{\epsilon} \left < M \right >_{m^*_u, j^*_u}^{-1/2} M_{m^*_u, j^*_u} > 
 \sqrt{u/16} \varsigma_{\epsilon} \Delta_D \right ) + \mathbb{P} \left ( \left [ E \right ]_{m^*_u, j^*_u}^{1/2} \leq \sqrt{2^{j^*_u - 1}} \right ) \mathrm{d} u \\
& \leq n_0 + \int_{n_0}^\infty \exp \left ( - \frac{u \Delta_D^2}{32} \right ) + \exp \left ( -\frac{u}{32} \right ) \mathrm{d} u \\ 
& \leq 3 n_0 \leq \frac{96 \log (2 \gamma + 1)}{\Delta_D^2}. 
\end{align*}
Finally, since at least two values must be observed in order to compute the stopping time gives that the expected detection delay must be bounded by the maximum of $2$ and $3 n_0$ gives the desired result. This completes the proof.  
\end{proof}

\subsection{Proof of Theorem~\ref{theorem: N_D guarantees - hedge unknown}} \label{section: proofs of main results}

We will only prove part (i) pertaining to Scenario \ref{scenario: deterioration}, since the proof of part (ii) is identical.

\begin{proof}[Proof (average run length bound)]
Observe that we may write
\begin{align*}
\hat{Z}_t & = Y_t - \hat{\beta}_\nu X_t \\ 
& = Z_t - X_t  ( \hat{\beta}_\nu - \beta_0 ) \\ 
& = \phi_t Z_{t-1} + \varepsilon_t - X_t  ( \hat{\beta}_\nu - \beta_0 ) \\
& = \phi_t \hat{Z}_t + \varepsilon_t + \left ( \hat{\beta}_\nu - \beta_0 \right ) \phi_t X_{t-1} - \left ( \hat{\beta}_\nu - \beta_0 \right ) X_t 
\end{align*}
and therefore 
\begin{align}
\left ( \hat{\phi}_{n,j} - \kappa \right ) & = \frac{\sum_{t=n-2^j+1}^n \hat{Z}_{t-1}^2 \left ( \phi_t - \kappa \right )}{\sum_{t=n-2^j+1}^n \hat{Z}_{t-1}^2} + \frac{\sum_{t=n-2^j+1}^n \varepsilon_t \hat{Z}_{t-1}}{\sum_{t=n-2^j+1}^n \hat{Z}_{t-1}^2} \nonumber \\ 
& \quad + \frac{\sum_{t=n-2^j+1}^n \phi_t X_{t-1} \hat{Z}_{t-1} (\hat{\beta}_\nu - \beta_0)}{\sum_{t=n-2^j+1}^n \hat{Z}_{t-1}^2} - \frac{\sum_{t=n-2^j+1}^n X_{t} (\hat{\beta}_\nu - \beta_0) \hat{Z}_{t-1}}{\sum_{t=n-2^j+1}^n \hat{Z}_{t-1}^2}. \label{equation: signal decomposition} 
\end{align}
Using triangle inequality along with the fact that $\phi_t \leq \kappa$ for all $t \leq n$ whenever $n < \eta$, it holds that
\begin{subequations}
\begin{align}
\hat{T}_{n,j}^{(D)} & \leq \frac{\sum_{t=n-2^j+1}^n \varepsilon_t \hat{Z}_{t-1}}{\sqrt{\sum_{t=n-2^j+1}^n \hat{Z}_{t-1}^2}} \label{equation: T decomposition i} \\ 
& \quad + \left | \hat{\beta}_\nu - \beta_0 \right | \frac{\sum_{t=n-2^j+1}^n \left | X_{t-1} \right | | \hat{Z}_{t-1} |}{\sqrt{\sum_{t=n-2^j+1}^n \hat{Z}_{t-1}^2}} \label{equation: T decomposition ii} \\ 
& \quad + \left | \hat{\beta}_\nu - \beta_0 \right | \frac{\sum_{t=n-2^j+1}^n \left | X_t \right | |\hat{Z}_{t-1}^2|}{\sqrt{\sum_{t=n-2^j+1}^n \hat{Z}_{t-1}^2}}.  \label{equation: T decomposition iii}
\end{align}
\end{subequations}
Next, via the Cauchy-Schwartz inequality and the condition $\gamma \leq C_1 \nu$ stated at the start of Theorem~\ref{theorem: N_D guarantees - hedge unknown}, whenever $n \leq 2 \gamma$ and it holds that
\begin{align}
\eqref{equation: T decomposition ii} + \eqref{equation: T decomposition iii} & \leq \nu \left | \hat{\beta}_\nu - \beta_0 \right | \left \{ \left ( \frac{2^j}{\nu} \cdot \frac{1}{2^j} \sum_{t=n-2^j+1}^n \frac{t + \nu - 1}{\nu} \left ( \frac{X_{t-1}}{\sqrt{t+\nu-1}} \right )^2  \right )^{\frac{1}{2}} \right. \nonumber \\
& \quad \quad \left . + \left ( \frac{2^j}{\nu} \cdot \frac{1}{2^j} \sum_{t=n-2^j+1}^n \frac{t+\nu}{\nu} \left ( \frac{X_t}{\sqrt{t+\nu}} \right )^2 \right )^{\frac{1}{2}} \right \} \nonumber \\
& \leq C_2 \nu \left | \hat{\beta}_\nu - \beta_0 \right | \max_{0 < t \leq n} \left | \frac{X_t}{\sqrt{t + \nu}} \right |, 
\label{equation: T^D bound}
\end{align}
where we have put $C_2 = \sqrt{2 C_1 (1 + 2 C_2)}$, and the passage to the final line holds by taking the supremum over the scaled $X$'s in each the sums, together with the inequalities
\begin{align*}
    \frac{2^j}{\nu} \leq \frac{n}{\nu} \leq \frac{2 \gamma}{\nu} \leq 2 C_1, \quad \text{and} \quad \frac{t + \nu}{\nu} \leq 1 + \frac{n}{\nu} \leq 1 + 2 C_1. 
\end{align*}
Then, by the law of total expectation we have the rough bound
\begin{align}
\mathbb{E}_\infty \left [ \hat{N}_D \right ] & = \mathbb{E}_\infty \left [ \hat{N}_D \mid \hat{N}_D \leq 2 \gamma \right ] \mathbb{P}_\infty \left ( \hat{N}_D \leq 2 \gamma \right ) + \mathbb{E}_\infty \left [ \hat{N}_D \mid \hat{N}_D > 2 \gamma \right ] \mathbb{P}_\infty \left ( \hat{N}_D > 2 \gamma \right ) \nonumber \\ 
& \geq 2 \gamma \left [ 1 - \mathbb{P}_\infty \left ( \hat{N}_D \leq 2 \gamma \right ) \right ], \label{equation: E[N] total probability bound}
\end{align}
and by the above bounds on $\hat{T}_{n,j}^{(D)}$ we obtain 
\begin{align}
\mathbb{P}_\infty \left ( \hat{N}_D \leq 2 \gamma \right ) & = \mathbb{P}_\infty \left ( \cup_{n=2}^{2 \gamma} \cup_{j=1}^{\log_2(n)} \left \{ \hat{T}_{n,j}^{(D)} > \lambda \right \} \right ) \nonumber \\
& \leq \mathbb{P} \left ( \bigcup_{n=2}^{2 \gamma} \bigcup_{j=1}^{\log_2(n)} \left \{ \frac{\sum_{t=n-2^j+1}^n \varepsilon_t \hat{Z}_{t-1}}{\sqrt{\sum_{t=n-2^j+1}^n \hat{Z}_{t-1}^2}} + C_2 \nu \left | \hat{\beta}_\nu - \beta_0 \right | \max_{0 < t \leq n} \left | \frac{X_t}{\sqrt{t + \nu}} \right | > \lambda \right \} \right ). \label{equation: any of 2 gamma tests prob}
\end{align}
Introduce the quantities
\begin{align*}
    & \lambda_1 = C_3 \sqrt{2 C_2 \left (\log (12 \gamma) + \log(\log_2 (2 \gamma)) \right )} \\
    & \lambda_2 = C_4 \sqrt{2 C_2 \log (6)} \\
    & \lambda_3 = \sqrt{C_2} \left \{ \frac{1}{C_5} \log \left ( \frac{12}{C_6} \right ) \right \}^{2}
\end{align*}
For $\lambda_1$ the constant $C_3$ is chosen so that for all $t > 0$ the quantity $C_3 \varepsilon_t \hat{Z}_{t-1} \mid \mathcal{F}_{t-1}^Z$, with $\mathcal{F}_{t-1}^{Z}$ being the sigma field generated by $\{ (\varepsilon_{t-1} \hat{Z}_{t-1}), (\varepsilon_{t-2} \hat{Z}_{t-2}), \dots \}$, is sub-Gaussian with variance proxy bounded from above by $\hat{Z}_{t-1}^2$. Note that the sub-Gaussianity of $\varepsilon_t \hat{Z}_{t-1} \mid \mathcal{F}_{t-1}$, without requirements on the variance proxy, is guaranteed by Assumption~\ref{assumption: epsilon sub gaussian}. For $\lambda_2$ the constant $C_4$ is chosen so that for all $t > 0$ the quantity $C_4 U_t \mid \mathcal{F}_{t-1}^U$, with $\mathcal{F}_{t-1}^{U}$ being the sigma field generated by $\{ U_{t-1}, U_{t-2} \dots \}$, is sub-Gaussian with variance proxy bounded from above by $1$. Put $\lambda = \lambda_1 + \lambda_2 + \lambda_3$. Consequently introduce the events 
\begin{align*}
& \Omega_1 = \left \{ \max_{2 \leq n \leq 2 \gamma} \max_{1 \leq j \leq \log_2 (n)} \frac{\sum_{t=n-2^j+1}^n \varepsilon_t \hat{Z}_{t-1}}{\sqrt{\sum_{t=n-2^j+1}^n \hat{Z}_{t-1}^2}} \leq \lambda_1 \right \} \\
& \Omega_2 = \left \{ \sqrt{C_2} \max_{0 < t \leq n} \left | \frac{X_t}{\sqrt{t + \nu}} \right | \leq \lambda_2 \right \} \\
& \Omega_3 = \left \{ \sqrt{C_2} \nu \left | \hat{\beta}_\nu - \beta_0 \right | \leq \lambda_3 \right \} . 
\end{align*}
Observe that 
\begin{equation*}
\bigcap_{n=2}^{2\gamma}\bigcap_{j=1}^{\log_2(n)} \left \{ \frac{\sum_{t=n-2^j+1}^n \varepsilon_t \hat{Z}_{t-1}}{\sqrt{\sum_{t=n-2^j+1}^n \hat{Z}_{t-1}^2}} + C_2 \nu \left | \hat{\beta}_\nu - \beta_0 \right | \max_{0 < t \leq n} \left | \frac{X_t}{\sqrt{t + \nu}} \right | \leq \lambda \right \} \supseteq \left \{ \Omega_1 \cap \Omega_2 \cap \Omega_3 \right \}. 
\end{equation*}
By Corollary \ref{corollary: martingale ratio bound} we have that 
\begin{equation*}
\mathbb{P} \left ( \neg \Omega_1 \right ) \leq \sum_{n=2}^{2\gamma} \sum_{j=1}^{\log_2 (n)} \sup_{(x,y) : \frac{x}{\sqrt{y}} = \lambda_1 } \mathbb{P} \left ( \sum_{t=n-2^j+1}^n \varepsilon_t \hat{Z}_{t-1} > x,  \sum_{t=n-2^j+1}^n \hat{Z}_{t-1}^2 \leq y \right ) \leq \frac{1}{6}
\end{equation*}
  and $\mathbb{P} \left ( \neg \Omega_2 \right ) \leq \frac{1}{6}$, and by Lemma \ref{theorem: hedge ratio bound} we have that
\begin{equation*}
\mathbb{P} \left ( \neg \Omega_3 \right ) \leq 2 \mathbb{P} \left ( \nu \left ( \hat{\beta}_\nu - \beta_0 \right ) > \lambda_3  \right ) \leq \frac{1}{6}. 
\end{equation*}
Consequently we have that $\eqref{equation: any of 2 gamma tests prob} \leq \frac{1}{2}$ which implies that $\eqref{equation: E[N] total probability bound} \geq \gamma$. This completes the proof. 
\end{proof}

\begin{proof}[Proof (expected detection delay bound)]
For $\eta \geq \gamma$ it is immediate that $\mathbb{E}[(\hat{N}_D \wedge\gamma - \eta)_+] = 0$, therefore we focus on the setting where $\eta < \gamma$. Introduce the quantities
\begin{subequations}
\begin{align}
    & n_0 = \min \left \{ x \in \mathbb{N} \mid \sqrt{n} \Delta_D > C_1 \log^{5/4} (\gamma) \text{ and } \sqrt{n} \geq C_2 \log^{5/4} (\gamma) \right \} \label{equation: n_0 definition} \\
    & j^*_x = \max \left \{ j \in \mathbb{N} \mid 2^j \leq x \right \} \quad n \in \mathbb{N}, \label{equation: j^*_x definition} 
\end{align}
\end{subequations}
where $C_1$ and $C_2$ are absolute constants which will be made explicit in the sequel. Then: 
\begin{subequations}
\begin{align}
\mathbb{E} \left [ \left ( \hat{N}_D \wedge \gamma - \eta \right )_+ \right ] & = \sum_{x=0}^\infty \mathbb{P} \left ( \hat{N}_D \wedge \gamma > \eta + x \right ) \nonumber \\
& \leq n_0 + \sum_{x=n_0 + 1}^\infty \mathbb{P} \left ( \hat{N}_D \wedge \gamma > \eta + x \right ) \label{equation: n_0 condition} \\
& \leq n_0 +  \sum_{x=n_0+1}^{\gamma - \eta} \mathbb{P} \left ( \cap_{n=2}^{\eta + x} \cap_{j=0}^{\left \lfloor \log_2 (\eta + x) \right \rfloor} \left \{ \hat{T}_{n,j}^{(D)} \leq \lambda \right \} \right) \nonumber \\ 
& \leq n_0 + \sum_{x=n_0+1}^{\gamma - \eta} \mathbb{P} \left (  \hat{T}_{\eta + x,j^*_{x}}^{(D)} \leq \lambda \right). \label{equation: EDD n0 bound}
\end{align}
\end{subequations}
Notice that by \eqref{equation: n_0 condition} if $\eta \geq n_0 - \gamma$ we immediately have that $\mathbb{E}[(N\wedge\gamma - \eta)_+] \leq n_0$. We therefore focus on the case $\eta < n_0 - \gamma$. Arguing as in \eqref{equation: T^D bound} for any $(n,j)$ pair for which $n \leq 2 \gamma$ and $n-2^j \geq \eta$ we have that
\begin{align*}
\hat{T}_{n,j}^{(D)} & \geq \frac{\sum_{t=n-2^j+1}^{n} \varepsilon_t \hat{Z}_{t-1}}{\sqrt{\sum_{t=n-2^{j}+1}^{n} \hat{Z}_{t-1}^2}} + \frac{\sum_{t=n-2^{j^*_{x}}+1}^{\eta + x} \hat{Z}_{t-1}^2 \left ( \phi_t - \kappa \right )}{\sqrt{\sum_{t=\eta + x-2^{j^*_{x}}+1}^{\eta + x} \hat{Z}_{t-1}^2}} - C_3 \nu \left | \hat{\beta}_\nu - \beta_0 \right | \max_{0 < t \leq n} \left | \frac{X_t}{\sqrt{t + \nu}} \right | \\
& \geq \frac{\sum_{t=n-2^j+1}^{n} \varepsilon_t \hat{Z}_{t-1}}{\sqrt{\sum_{t=n-2^{j}+1}^{n} \hat{Z}_{t-1}^2}} + \sqrt{\sum_{t=n-2^{j}+1}^{n} \hat{Z}_{t-1}^2} \Delta_{D} - C_3 \nu \left | \hat{\beta}_\nu - \beta_0 \right | \max_{0 < t \leq n} \left | \frac{X_t}{\sqrt{t + \nu}} \right |,
\end{align*}
where $C_3$ can be identified with the constant $C_2$ in equation \eqref{equation: T^D bound}. Moreover, for any $(n,j)$ pair satisfying the same conditions we also have that 
\begin{align}
    \sum_{t=n-2^{j}+1}^{n} \hat{Z}_{t-1}^2 &\geq \sum_{t=n-2^{j}+1}^{n} Z_{t-1}^2 - 2 \left | \hat{\beta}_{\nu} - \beta_0 \right | \left | \sum_{t=n-2^{j}+1}^{n} X_{t-2} Z_{t-2} \right | \nonumber \\
    & \geq \sum_{t=n-2^{j}+1}^{n} Z_{t-1}^2 - 2 \nu \left | \hat{\beta}_\nu - \beta_0 \right | \max_{n - 2^j < t \leq n} \left | \frac{X_{t-2}}{\sqrt{\nu + t - 2}} \right | \max_{n - 2^j < t \leq n} \left | Z_{t-2} \right | \left [ \frac{1}{\nu} \sum_{t=n-2^{j}+1}^{n} \sqrt{\nu + t - 2} \right ] \nonumber \\
    & \geq \sum_{t=n-2^{j}+1}^{n} Z_{t-1}^2 - 2 \nu \left | \hat{\beta}_\nu - \beta_0 \right | \max_{0 < t \leq \gamma} \left | \frac{X_{t}}{\sqrt{\nu + t}} \right | \max_{0 < t \leq \gamma} \left | Z_{t} \right | \left [ \frac{n}{\sqrt{\nu}} + \frac{1}{\nu} \sum_{t = n - 2^j + 1}^n \sqrt{t} \right ] \nonumber \\
    & \geq \sum_{t=n-2^{j}+1}^{n} Z_{t-1}^2 - C_4 \nu \left | \hat{\beta}_\nu - \beta_0 \right | \max_{0 < t \leq \gamma} \left | \frac{X_{t}}{\sqrt{\nu + t}} \right | \max_{0 < t \leq \gamma} \left | Z_{t} \right | \sqrt{2^j}, \label{equation: Z hat partial sum bound}
\end{align}
for some absolute constant $C_4$. With the above inequalities in mind, introduce the events
\begin{align*}
    & \Omega_{n,j}^{(1)} = \left \{ \sum_{t=n-2^{j}+1}^{n} Z_{t-1}^2 \leq \frac{1}{2} \sum_{t=n-2^{j}+1}^{n} \mathbb{E} \left [ Z_{t-1}^2 \right ] \right \}; \quad n \in \mathbb{N} \text{ and } j \leq \log_2 (n), \\
    & \Omega^{(2)} = \left \{ \nu \left | \hat{\beta}_\nu - \beta_0 \right | >  \left ( C_5 \log (\gamma) \right )^2 \right \}, \\
    & \Omega^{(3)} = \left \{ \max_{0 < t \leq \gamma} \left | \frac{X_{t}}{\sqrt{\nu + t}} \right | > C_6 \sqrt{\log (\gamma)} \right \},  \\
    & \Omega^{(4)} = \left \{ \max_{0 < t \leq \gamma} \left | Z_{t} \right | > C_7 \sqrt{\log (\gamma)} \right \}. 
\end{align*}
For the event $\Omega^{(2)}$ the constant $C_5$ is equal to $2 / C_2$ with $C_2$ as in Theorem~\ref{theorem: hedge ratio bound}. For ease of reading introduce also the notation
\begin{equation*}
    M_{n,j} = \frac{\sum_{t=n-2^j+1}^{n} \varepsilon_t \hat{Z}_{t-1}}{\sqrt{\sum_{t=n-2^{j}+1}^{n} \hat{Z}_{t-1}^2}}; \quad n \in \mathbb{N} \text{ and } j \leq \log_2 (n). 
\end{equation*}
Observe that for $x \geq n_0$ and $j^*_x$ chosen as in \eqref{equation: j^*_x definition}, on the complements of the events $\Omega^{(1)}_{n,j}$, $\Omega^{(2)}$, $\Omega^{(3)}$ and $\Omega^{(4)}$ we will have that
\begin{align*}
\sum_{t=\eta + x - 2^{j^*_x}+1}^{\eta + x} \hat{Z}_{t-1}^2 & \geq \frac{1}{2} \sum_{t=\eta + x - 2^{j^*_x}+1}^{\eta + x} \mathbb{E} \left [ Z_{t-1} \right ] - C_8 \log^{5/2} (\gamma) \sqrt{2^{j^*_x}} \\
& \geq \frac{1}{4} \inf_t \{  \mathbb{V} [\varepsilon_t ] \} x - C_9 \log^{5/2} (\gamma) \sqrt{x} \geq C_{10} x
\end{align*}
where $C_8$ is the product of the constant $C_4$ in equation \eqref{equation: Z hat partial sum bound} and the constants $C_5$ - $C_7$ in the aforementioned events, the second inequality holds because $x/ 2 \leq 2^{j^*_x} \leq x$, and the final inequality holds by the second part of Assumption~\ref{assumption: epsilon sub gaussian} which guarantees the $\varepsilon$'s have strictly positive variance provided $C_2$ in equation \eqref{equation: n_0 definition} is chosen appropriately large. Consequently, arguing as in \eqref{equation: total probability trick} we have that 
\begin{align*}
& \mathbb{P} \left ( \hat{T}_{\eta + x, j^*_x}^{(D)} \leq \lambda \right ) \\
& \leq \mathbb{P} \left ( M_{\eta + x, j^*_x} + C_{11} \sqrt{x} \Delta_D - C_{12} \log^{5/2} (\gamma) x^{1/4} \leq \lambda \right ) + \mathbb{P} \left ( \Omega_{\eta + x, j^*_x}^{(n)} \right ) + \mathbb{P} \left ( \Omega^{(2)} \right ) + \mathbb{P} \left ( \Omega^{(3)} \right ) + \mathbb{P} \left ( \Omega^{(4)} \right ) \\
& \leq \mathbb{P} \left ( - M_{\eta + x, j^*_x} > C_{13} \sqrt{x} \Delta_D \right ) + \mathbb{P} \left ( \Omega_{\eta + x, j^*_x}^{(n)} \right ) + \mathbb{P} \left ( \Omega^{(2)} \right ) + \mathbb{P} \left ( \Omega^{(3)} \right ) + \mathbb{P} \left ( \Omega^{(4)} \right ). 
\end{align*}
We therefore bound each of the probabilities in turn. For the event $\Omega_{n,j^*_n}^{(1)}$, since all of the $\phi$'s are bounded away from $1$ the $Z$'s must be geometrically strong mixing, and the mixing properties are inherited by the squares of the $Z$'s, therefore appealing to Theorem~\ref{theorem: strong mixing Bernstein bound} we have that
\begin{equation*}
\mathbb{P} \left ( \Omega_{\eta + x, j^*_x}^{(1)} \right ) \leq \exp \left ( -C_{14}\frac{2^{j^*_x}}{\log^{5/2} (\gamma)} \right ) + \mathbb{P} \left ( \Omega^{(4)} \right )
\end{equation*}
for some absolute $C_{14} > 0$. By Theorem~\ref{theorem: hedge ratio bound} we immediately have that $\mathbb{P} ( \Omega^{(2)} ) \leq C_{15} \gamma^{-2}$, where $C_{15}$ corresponds to the constant $C_1$ in Theorem~\ref{theorem: hedge ratio bound}. By Corollary~\ref{corollary: martingale ratio bound} and the sub-Gaussianity of the $U$'s driving the $X$'s we have that $\mathbb{P} \left ( \Omega^{(3)} \right ) \leq \gamma^{-2}$ with $C_6$ chosen appropriately. Finally, for the event $\Omega^{(4)}$ for any arbitrary $\theta > 0$ we have that 
\begin{align*}
\mathbb{P} \left ( \Omega^{(4)} \right ) & \leq \exp \left ( - \theta C_7 \sqrt{\log (\gamma)} \right ) \sum_{t = 0}^{\gamma} \mathbb{E} \left [ \exp \left ( - \theta Z_t \right ) \right ] \\
& = \exp \left ( - \theta C_7 \sqrt{\log (\gamma)} \right )  \sum_{t = 0}^{\gamma} \mathbb{E} \left [ \exp \left ( \theta \varepsilon_{t} \right ) \right ] \prod_{s = t - 1}^{-\nu} \mathbb{E} \left [ \exp \left ( \theta \phi_{s+1} \varepsilon_{s} \right ) \right ] \\
& \leq \gamma \exp \left ( - \theta C_7 \sqrt{\log (\gamma)} + C_{16} \theta^2 \right ),
\end{align*}
where the final inequality holds due to the fact that the $\varepsilon$'s are sub Gaussian, together with the fact that the $\phi$'s are square summable since $\sup_t |\phi_t| < 1$ by assumption. Therefore setting $\theta = C_{17} \sqrt{\log (\gamma)}$ with $C_{17}$ sufficiently large we obtain that $\mathbb{P} \left ( \Omega^{(4)} \right ) \leq \gamma^{-2}$. Finally, by Corollary~\ref{corollary: martingale ratio bound} and the sub-Gaussianity of the $\varepsilon$'s we obtain that
\begin{equation*}
\mathbb{P} \left ( - M_{n,j^*_n} > C_{13} \sqrt{x} \Delta_D \right ) \leq \exp \left ( -C_{18} x \Delta_D^2 \right )
\end{equation*}
Plugging the above bounds into \eqref{equation: EDD n0 bound} we obtain that 
\begin{align}
    \mathbb{E} \left [ \left ( N_D \wedge \gamma - \eta \right )_+ \right ] & \leq  n_0 + \sum_{x=n_0+1}^{\gamma - \eta} \left \{ \exp \left ( -C_{18} x \Delta_D^2 \right ) + \exp \left ( -C_{14}\frac{x}{2 \log^{5/2} (\gamma)} \right ) + \frac{C_{15}}{\gamma^2} + \frac{3}{\gamma^2} \right \} \nonumber \\
    & \leq n_0 + \frac{C_{19}}{\gamma} + \int_{n_0}^\infty \exp \left ( -C_{18} x \Delta_D^2 \right ) + \exp \left ( -C_{14}\frac{x}{2 \log^{5/2} (\gamma)} \right ) \mathrm{d} x \nonumber \\
    & \leq n_0 + \frac{C_{19}}{\gamma} + \frac{1}{C_{18} \Delta^2} + \frac{2 \log^{5/2} (\gamma)}{C_{14}} \nonumber \\
    & \leq C_{20} \frac{\log^{5/2} (\gamma)}{\Delta_D^2}, \label{equation: stopping time EDD bound} 
\end{align}
where the final inequality holds for some absolute $C_{20} > 0$ because
\begin{align*}
\frac{1}{\gamma} < \log^{5/2}(\gamma) < \frac{\log^{5/2}(\gamma)}{\Delta_D^2}
\end{align*}
since $\Delta_D \in (0, 1)$, and moreover by \eqref{equation: n_0 definition} $n_0$ is no larger than $\Delta_D^{-2} \log^{5/2} (\gamma)$ up to constant. Finally, since at least two values must be observed in order to compute the stopping time gives that the expected detection delay must be bounded by the maximum of $2$ and \eqref{equation: stopping time EDD bound} gives the desired result. This completes the proof. 
\end{proof}

\end{document}